\documentclass[11pt,a4paper]{article}

\usepackage{jheppub}                 
\usepackage[T1]{fontenc}
\usepackage[utf8]{inputenc}

\usepackage{amsmath,amssymb,amsfonts}
\usepackage{graphicx}
\usepackage{xcolor}
\usepackage{booktabs}
\usepackage{caption}
\usepackage{subcaption}
\usepackage{placeins}

\newcommand{\MG}{\textsc{MadGraph5\_aMC@NLO}}
\usepackage[normalem]{ulem}

\title{Revisiting the LHC limits on doubly charged scalar masses in the realistic Type-II seesaw model}

\author[a,b]{Kirtiman Ghosh,}
\author[a,b]{Debabrata Sahoo,}
\author[a,b]{Sahin Taufika}

\affiliation[a]{Institute of Physics, Bhubaneswar,\\
  Sachivalaya Marg, Sainik School Post, Bhubaneswar 751005, India}
\affiliation[b]{Homi Bhabha National Institute,\\
  Training School Complex, Anushakti Nagar, Mumbai 400094, India}

\emailAdd{kirtiman.ghosh@iopb.res.in}
\emailAdd{debabrata.s@iopb.res.in}
\emailAdd{sahin.taufika@iopb.res.in}

\abstract{In the Type-II seesaw model with a small triplet vacuum expectation
value, the doubly charged scalar decays into same-sign lepton pairs with
branching ratios fixed by the neutrino mass matrix, i.e.\ by the mass
ordering, the lightest neutrino mass and the CP phases.  We reinterpret the ATLAS and CMS multilepton searches
(about $140~{\rm fb}^{-1}$ at $\sqrt{s}=13$~TeV) with these branching
ratios, for pair and associated $H^{\pm\pm}H^\mp$ production.  The strongest
existing bound, from ATLAS with democratic branching ratios and pair
production, is about
$1010$~GeV for the Type-II triplet.  Under the same
assumptions we find an expected exclusion limit weaker by almost 100~GeV. Depending on the leptonic branching fractions predicted by the model, the corresponding mass limit ranges from
$800$--$920$~GeV, which is around $200$~GeV weaker than the
existing bound in the $\tau$-rich regions.  Including associated production in the signal model strengthens the mass bounds by around 100~GeV. The CMS search, which uses hadronically
decaying $\tau$ leptons, is almost insensitive to the flavour structure. So both searches are complementary, and their combination raises mostly the weakest ATLAS bound by up to 80 GeV. Combining both searches and production modes gives an expected lower bound
$m_{H^{\pm\pm}}>970$~GeV for both mass orderings, lightest
neutrino mass up to $0.1$~eV and all Majorana phases.
}

\begin{document}
\maketitle
\flushbottom

\section{Introduction}
\label{sec:intro}

Neutrino oscillation experiments have established that at least two of
the three neutrinos are massive and that lepton flavours
mix~\cite{Super-Kamiokande:1998kpq,SNO:2002tuh,KamLAND:2002uet}.  In the
Type-II seesaw mechanism~\cite{Magg:1980ut,Cheng:1980qt,Schechter:1980gr,
Lazarides:1980nt,Mohapatra:1980yp} the scalar sector of the Standard Model
(SM) is extended by an $SU(2)_L$ triplet $\Delta$ with hypercharge $Y=2$.
The Yukawa coupling of the triplet to the lepton doublets generates a
Majorana mass matrix $M_\nu=\sqrt{2}\,Y^\nu v_\Delta$ once the neutral
component of $\Delta$ acquires a vacuum expectation value (vev)
$v_\Delta$.  Besides the SM-like Higgs boson $h$, the physical spectrum
contains a doubly charged scalar $H^{\pm\pm}$, a singly charged scalar
$H^\pm$, and the neutral CP-even and CP-odd scalars $H^0$ and $A^0$ respectively, which
are almost pure triplet states for $v_\Delta\ll v$.  The doubly charged
scalar couples to pairs of same-sign charged leptons through $Y^\nu$, and
its decay $H^{\pm\pm}\to\ell^\pm\ell^{\prime\pm}$ violates lepton number by
two units.  The collider phenomenology of the triplet scalars has been
studied in detail in the
literature~\cite{Perez:2008ha,FileviezPerez:2008jbu,Melfo:2011nx,
Arhrib:2011uy,Aoki:2011pz,Dev:2013ff,Ashanujjaman:2021txz}.

The decays of $H^{\pm\pm}$ are controlled by $v_\Delta$.  For
$v_\Delta\lesssim10^{-4}$~GeV, with the precise value depending on
$m_{H^{\pm\pm}}$ and the neutrino masses (Sec.~\ref{sec:decays}),
$H^{\pm\pm}$ decays into same-sign lepton pairs, while for larger
$v_\Delta$ the decay into $W^\pm W^\pm$
dominates~\cite{Perez:2008ha,Melfo:2011nx,Ashanujjaman:2021txz}.  In the
leptonic regime, the branching ratios into the six flavour combinations
are not free parameters; they are fixed by the elements of the neutrino
mass matrix, $\mathcal{B}(H^{\pm\pm}\to\ell_i^\pm\ell_j^\pm)\propto
|(M_\nu)_{ij}|^2$ (Eq.~\eqref{eq:BRflavour}), and therefore depend on the
neutrino masses, the three mixing angles, the Dirac phase
$\delta_{\rm CP}$ and the two Majorana phases $\alpha_{21}$ and
$\alpha_{31}$~\cite{Garayoa:2007fw,Kadastik:2007yd,Akeroyd:2007zv,
FileviezPerez:2008jbu}.  Oscillation data determine the mixing angles and
the two mass-squared differences~\cite{Esteban:2024eli}, but not the
lightest neutrino mass, the mass ordering, normal (NO) or inverted (IO),
or the Majorana phases, and
$\delta_{\rm CP}$ only weakly.  A whole family of flavour patterns is
therefore compatible with the present data.  In particular, there are
regions of the allowed parameter space in which decays into
$\tau$-containing final states dominate; for NO with a
vanishing lightest neutrino mass this is the case for all values of the
Majorana phases (Sec.~\ref{sec:decays}).

Final states with $\tau$ leptons are selected with a much lower
efficiency than those with prompt electrons and muons.  A $\tau$ lepton
gives an electron or a muon in only about $35\%$ of its
decays~\cite{ParticleDataGroup:2024cfk}, with a softer momentum spectrum,
so that fewer events pass the high transverse-momentum and high
invariant-mass requirements of the searches. Hadronic $\tau$ decays, where
they are used, are reconstructed with a lower efficiency and suffer from
larger backgrounds from misidentified jets.  We therefore expect the
bounds on $m_{H^{\pm\pm}}$ to be considerably weaker in the $\tau$-rich
regions than the benchmark values quoted by the experimental
collaborations, which assume either a $100\%$ branching ratio into a single
light-lepton channel or equal branching ratios into all six channels.

At the LHC the triplet scalars are produced through Drell--Yan processes.
Two of them lead to final states with a pair of same-charge leptons: pair
production, $pp\to\gamma^*/Z^*\to H^{++}H^{--}$, and associated
production, $pp\to W^{\pm*}\to H^{\pm\pm}H^\mp$, whose cross-section is
larger than that of pair production for a degenerate
triplet~\cite{Ashanujjaman:2021txz}.  In the leptonic regime the singly
charged scalar decays as $H^\pm\to\ell^\pm\nu$, with branching ratios that
are also fixed by the neutrino mass matrix but do not depend on the
Majorana phases (Sec.~\ref{sec:decays}).  The other Drell--Yan processes do
not contribute to same-charge or three-lepton signal regions. For a degenerate triplet, $H^0$ and $A^0$ decay invisibly
into neutrino pairs, so that $H^0A^0$ production gives no charged lepton,
$H^\pm H^0/A^0$ production gives one, and $H^+H^-$ production gives an
opposite-sign lepton pair, none of which enters the same-charge or
three-lepton signal regions of the searches considered here.  The ATLAS
searches for $H^{\pm\pm}\to\ell^\pm\ell^{\prime\pm}$ use pair production
alone as the signal hypothesis~\cite{ATLAS:2012hi,ATLAS:2014kca,ATLAS:2017xqs,ATLAS:2022pbd},
whereas the CMS searches at $\sqrt{s}=7$ and $13$~TeV also include
associated production~\cite{CMS:2012fgz,CMS:2017pet}.  The existing
searches are reviewed in Sec.~\ref{sec:searches}.

In this work we reinterpret the two most sensitive multilepton searches
with the full Run-2 data set, the ATLAS search with
$139~{\rm fb}^{-1}$~\cite{ATLAS:2022pbd} and the CMS inclusive multilepton
search with $138~{\rm fb}^{-1}$~\cite{CMS:2022multilep}, in the minimal
Type-II seesaw.  Instead of fixed benchmark branching ratios, we compute
the branching ratios of $H^{\pm\pm}$ and $H^\pm$ from the NuFIT~6.0
oscillation parameters~\cite{Esteban:2024eli} and study the bounds on
$m_{H^{\pm\pm}}$ as functions of the lightest neutrino mass, the mass
ordering, the Majorana phases and the CP phases.  This shows how strongly the bounds depend on the unknown neutrino parameters, and in particular how much they are
weakened in the $\tau$-rich regions.  Two further ingredients act in the
opposite direction.  First, we add associated $H^{\pm\pm}H^\mp$
production to pair production, as required by the model; since its
cross-section is larger than that of pair production, we expect it to
strengthen the bounds.  Second, the CMS search includes channels with
hadronically decaying $\tau$ leptons, which are not used in the ATLAS
search; CMS did not interpret this search in terms of doubly charged
scalars~\cite{CMS:2022multilep}.  We expect it to recover part of the
sensitivity in the $\tau$-rich regions, and we combine it with the ATLAS
search to obtain bounds that hold over the whole neutrino parameter space
considered.  To the best of our knowledge, this is the first
reinterpretation of the full Run-2 multilepton searches in which the
flavour structure of the $H^{\pm\pm}$ and $H^\pm$ decays is fixed by
neutrino data, including its dependence on the Majorana phases.  A recent
reinterpretation of the ATLAS $139~{\rm fb}^{-1}$ dilepton and diboson
searches~\cite{Chiang:2026wwx} addresses a different question, the
cascade decay $H^{\pm\pm}\to H^\pm W^{\pm*}$ near the crossover value of
$v_\Delta$, and uses only the flavour-summed leptonic width.

The remainder of the paper is organised as follows.
Section~\ref{sec:model} describes the minimal Type-II seesaw model, its
scalar spectrum, the relation between the triplet Yukawa couplings and the neutrino mass matrix, and the constraints on $v_\Delta$.
Section~\ref{sec:decays} discusses the decays of the triplet-like scalars
and, in the leptonic regime, the dependence of the $H^{\pm\pm}$ and
$H^\pm$ branching ratios on the lightest neutrino mass, the mass ordering
and the CP phases, and defines two benchmark points.
Section~\ref{sec:searches} summarises the existing LHC searches for
$H^{\pm\pm}$.  Section~\ref{sec:signal} describes the signal and the
statistical procedure common to the reinterpretation of the two searches.
In Secs.~\ref{sec:results} and \ref{sec:cms} we reinterpret the ATLAS and
CMS multilepton searches, respectively, for pair, associated and combined
production, and in Sec.~\ref{sec:comb} we combine the two searches.  We
summarise in Sec.~\ref{sec:summary}.  The details of the ATLAS and CMS
searches and of their reinterpretation are given in
Appendices~\ref{app:atlas} and \ref{app:cms}.

\section{The Type-II seesaw model}
\label{sec:model}

The scalar sector of the minimal Type-II seesaw model consists of the
SM Higgs doublet $\Phi$ and an $SU(2)_L$ triplet $\Delta$ with
hypercharge $Y=2$~\cite{Magg:1980ut,Cheng:1980qt,Schechter:1980gr,
Lazarides:1980nt,Mohapatra:1980yp},
\begin{equation}
\Delta=\begin{pmatrix}\Delta^{+}/\sqrt{2} & \Delta^{++}\\
\Delta^{0} & -\Delta^{+}/\sqrt{2}\end{pmatrix},\qquad
\Phi=\begin{pmatrix}\Phi^{+}\\ \Phi^{0}\end{pmatrix}.
\end{equation}
We follow the notation and conventions of
Refs.~\cite{Arhrib:2011uy,Aoki:2011pz,Ashanujjaman:2021txz}.  The most
general renormalisable scalar potential invariant under
$SU(3)_C\times SU(2)_L\times U(1)_Y$ is
\begin{eqnarray}
V(\Phi,\Delta)&=&-m_{\Phi}^{2}\Phi^{\dagger}\Phi+\frac{\lambda}{4}
(\Phi^{\dagger}\Phi)^{2}+m_{\Delta}^{2}{\rm Tr}(\Delta^{\dagger}\Delta)
\nonumber\\
&&+\left[\mu\,(\Phi^{T}i\sigma_{2}\Delta^{\dagger}\Phi)+{\rm h.c.}\right]
+\lambda_{1}(\Phi^{\dagger}\Phi){\rm Tr}(\Delta^{\dagger}\Delta)
\nonumber\\
&&+\lambda_{2}\left[{\rm Tr}(\Delta^{\dagger}\Delta)\right]^{2}
+\lambda_{3}{\rm Tr}\left[(\Delta^{\dagger}\Delta)^{2}\right]
\nonumber\\
&&+\lambda_{4}\,\Phi^{\dagger}\Delta\Delta^{\dagger}\Phi ,
\end{eqnarray}
where $m_\Phi^2$, $m_\Delta^2$ and $\mu$ are mass parameters and
$\lambda,\lambda_{1,\dots,4}$ are dimensionless
couplings~\cite{Arhrib:2011uy,Ashanujjaman:2021txz}.  After electroweak
symmetry breaking the neutral components acquire vevs,
$\langle\Phi^0\rangle=v_d/\sqrt{2}$ and $\langle\Delta^0\rangle=
v_\Delta/\sqrt{2}$, with $\sqrt{v_d^2+2v_\Delta^2}\equiv v=246$~GeV.
For $v_d^2\gg v_\Delta^2$ the minimisation condition for the triplet
gives~\cite{Ashanujjaman:2021txz}
\begin{equation}
v_\Delta\simeq\frac{\mu\,v_d^{2}}{\sqrt{2}\,m_\Delta^{2}} ,
\label{eq:vdelta}
\end{equation}
so that a small $v_\Delta$ follows from a small $\mu$, while the triplet mass
scale $m_\Delta$ can be at the TeV scale~\cite{Ashanujjaman:2021txz}.

The mixing of the doublet and triplet components yields, besides the
would-be Goldstone bosons, the physical states $H^{\pm\pm}$, $H^\pm$, the
CP-even $h$ and $H^0$, and the CP-odd $A^0$.  The mixing angles in the
singly charged, CP-even and CP-odd sectors, $\beta_\pm$, $\alpha$ and
$\beta_0$, satisfy $\sqrt{2}\tan\beta_\pm=\tan\beta_0=2v_\Delta/v_d$, while
$\tan2\alpha\approx (4v_\Delta/v_d)\,(1-m_{h}^2/m_{H^0}^2)^{-1}$ for
$v_\Delta\ll v_d$~\cite{Arhrib:2011uy,Ashanujjaman:2021txz}; all of them
are of order $v_\Delta/v_d$ and are negligible for the values of
$v_\Delta$ considered here.  We identify $h$ with the observed $125$~GeV
boson~\cite{ATLAS:2012yve,CMS:2012qbp}.  For $v_\Delta\ll v_d$ the masses
of the triplet-like states obey~\cite{Ashanujjaman:2021txz}
\begin{equation}
|m^2_{H^{\pm\pm}}-m^2_{H^{\pm}}|\approx|m^2_{H^{\pm}}-m^2_{H^0/A^0}|
\approx\frac{|\lambda_4|}{4}v_d^2 ,
\label{eq:masssplit}
\end{equation}
so that the spectrum is fixed by $m_{H^{\pm\pm}}$ and the mass splitting
$\Delta m\equiv m_{H^{\pm\pm}}-m_{H^\pm}$.  For $\lambda_4=0$ the triplet
is degenerate at tree level; electroweak loop corrections then split the
masses by less than a GeV; for instance, with $\lambda_4=0$ at the scale $m_{H^{\pm\pm}}$, $m_{H^{\pm\pm}}-m_{H^\pm}\simeq0.77$--$0.84$~GeV
for $m_{H^{\pm\pm}}=0.2$--$1$~TeV~\cite{Chiang:2026wwx}.  We neglect these corrections and
consider the degenerate spectrum, $\Delta m=0$, throughout this work.

The triplet vev contributes to the $W$ and $Z$ masses at tree level,
$\rho=(v_d^2+2v_\Delta^2)/(v_d^2+4v_\Delta^2)$, and the measured value of
$\rho$ implies an upper bound of $\mathcal{O}(1)$~GeV on
$v_\Delta$~\cite{Ashanujjaman:2021txz,ParticleDataGroup:2024cfk}.  The oblique
parameters constrain the mass splitting to
$|\Delta m|\lesssim40$~GeV~\cite{Chun:2012jw,Das:2016bir,
Primulando:2019evu,Aoki:2012jj}.

The Yukawa interaction of the triplet with the lepton doublets $L_i$ is
\begin{equation}
-\mathcal{L}_Y=Y^{\nu}_{ij}\,L_i^{T}C\,i\sigma_2\,\Delta\,L_j+{\rm h.c.},
\end{equation}
which generates, once $\Delta^0$ acquires its vev, the Majorana mass
matrix $M_\nu=\sqrt{2}\,Y^\nu v_\Delta$.  It
is diagonalised by the Pontecorvo--Maki--Nakagawa--Sakata (PMNS) matrix,
$U^{T}M_\nu U={\rm diag}(m_1,m_2,m_3)$, for which we use the standard
parametrisation~\cite{ParticleDataGroup:2024cfk}
\begin{equation}
U=\begin{pmatrix}
c_{12}c_{13} & s_{12}c_{13} & s_{13}e^{-i\delta_{\rm CP}}\\
-s_{12}c_{23}-c_{12}s_{23}s_{13}e^{i\delta_{\rm CP}} &
c_{12}c_{23}-s_{12}s_{23}s_{13}e^{i\delta_{\rm CP}} & s_{23}c_{13}\\
s_{12}s_{23}-c_{12}c_{23}s_{13}e^{i\delta_{\rm CP}} &
-c_{12}s_{23}-s_{12}c_{23}s_{13}e^{i\delta_{\rm CP}} & c_{23}c_{13}
\end{pmatrix}
{\rm diag}\!\left(1,e^{i\alpha_{21}/2},e^{i\alpha_{31}/2}\right),
\label{eq:pmns}
\end{equation}
with $c_{ij}(s_{ij})=\cos\theta_{ij}(\sin\theta_{ij})$, the Dirac phase
$\delta_{\rm CP}$ and the Majorana phases $\alpha_{21}$ and $\alpha_{31}$.
The Yukawa matrix is therefore fixed by the low-energy neutrino
observables up to the overall factor $1/v_\Delta$:
\begin{equation}
Y^{\nu}=\frac{1}{\sqrt{2}\,v_\Delta}\,U^{*}\,{\rm diag}(m_1,m_2,m_3)\,
U^{\dagger}.
\label{eq:yukawa}
\end{equation}
For NO, $m_2=\sqrt{\Delta m^2_{21}+m_1^2}$ and
$m_3=\sqrt{\Delta m^2_{31}+m_1^2}$, with $m_1$ the lightest mass; for IO,
$m_2=\sqrt{m_3^2-\Delta m^2_{32}}$ and
$m_1=\sqrt{m_3^2-\Delta m^2_{32}-\Delta m^2_{21}}$, with $m_3$ the lightest
mass and $\Delta m^2_{32}<0$.  We use the NuFIT~6.0 best-fit values
obtained with the Super-Kamiokande atmospheric data~\cite{Esteban:2024eli},
listed in Table~\ref{tab:nufit}.  The Dirac phase is fixed to $\delta_{\rm CP}=3\pi/2$, a value that lies inside the NuFIT~6.0
$3\sigma$ ranges ($124^\circ$--$364^\circ$ for NO and
$201^\circ$--$335^\circ$ for IO~\cite{Esteban:2024eli}), and the Majorana
phases and the lightest neutrino mass, $m_{\rm lightest}$ ($m_1$ for NO
and $m_3$ for IO, also written $m_{1(3)}$), are treated as free
parameters. 

\begin{table}[tbp]
\centering

\begin{tabular}{lcc}
 & NO & IO\\
\hline
$\sin^2\theta_{12}$ & $0.308$ & $0.308$\\
$\sin^2\theta_{23}$ & $0.470$ & $0.550$\\
$\sin^2\theta_{13}$ & $0.02215$ & $0.02231$\\
$\Delta m^2_{21}~[10^{-5}~{\rm eV}^2]$ & $7.49$ & $7.49$\\
$\Delta m^2_{3\ell}~[10^{-3}~{\rm eV}^2]$ & $+2.513$ & $-2.484$\\
$\delta_{\rm CP}$ (best fit) & $212^\circ$ & $274^\circ$\\
\end{tabular}
\caption{Neutrino oscillation parameters used in this work: NuFIT~6.0
best fits with Super-Kamiokande atmospheric data~\cite{Esteban:2024eli}.
$\Delta m^2_{3\ell}=\Delta m^2_{31}$ for NO and $\Delta m^2_{32}$ for
IO.  The best-fit values of $\delta_{\rm CP}$ are given for reference
only; we use $\delta_{\rm CP}=3\pi/2$.}
\label{tab:nufit}
\end{table}

\begin{figure}[t]
\centering
\includegraphics[width=\columnwidth]{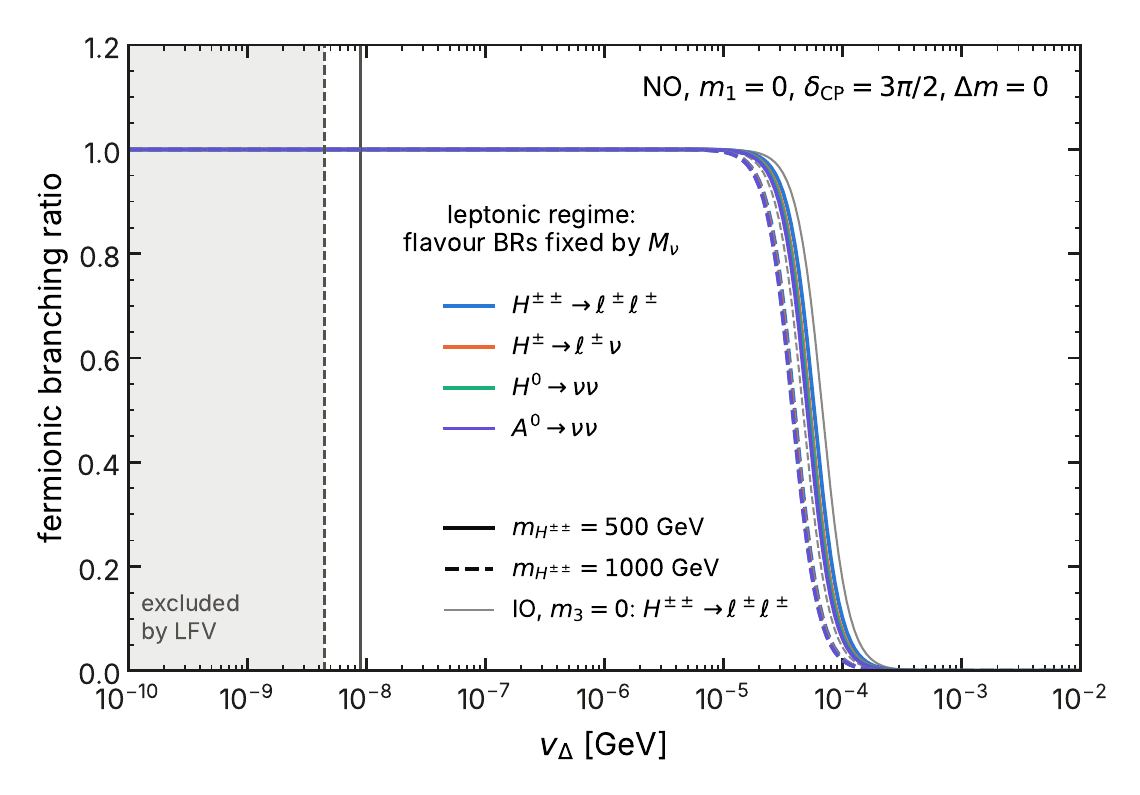}
\caption{Fermionic branching ratios of $H^{\pm\pm}\to\ell^\pm\ell^\pm$,
$H^\pm\to\ell^\pm\nu$, $H^0\to\nu\nu$ and $A^0\to\nu\nu$ as functions of
$v_\Delta$ for $\Delta m=0$, $\delta_{\rm CP}=3\pi/2$, NO with $m_1=0$ and
$m_{H^{\pm\pm}}=500$ (solid) and $1000$~GeV (dashed).  The thin grey lines
show $H^{\pm\pm}\to\ell^\pm\ell^\pm$ for IO with $m_3=0$.  The shaded
region and the vertical lines indicate the lower bound on $v_\Delta$ from
$\mu\to e\gamma$ and $\mu\to3e$, Eq.~\eqref{eq:lfv}, maximised over the
Majorana phases and the mass ordering.}
\label{fig:roi}
\end{figure}

The absolute neutrino mass scale is not known.  The most direct bound
comes from the kinematics of tritium $\beta$ decay. KATRIN gives
$m_\beta<0.45$~eV at 90\% CL~\cite{KATRIN:2024cdt}, where
$m_\beta^2=\sum_i|U_{ei}|^2m_i^2$.  Cosmological bounds on $\sum_im_i$ are
stronger but depend on the cosmological model. Planck combined with baryon
acoustic oscillation (BAO) data gives $\sum_im_i<0.12$~eV~\cite{Planck:2018vyg},
and DESI DR2 BAO data combined with the cosmic microwave background give
$\sum_im_i<0.064$~eV (95\% CL) in $\Lambda$CDM and $\sum_im_i<0.16$~eV for
a time-varying dark-energy equation of state ($w_0w_a$)~\cite{DESI:2025zgx}.
Beyond the standard cosmological model, the bounds can be much weaker; for
instance, decays of neutrinos into lighter dark-sector states can relax
them up to $\sum_im_i\sim1$~eV~\cite{Escudero:2020ped}, and the
cosmological data can also be accommodated by other non-standard neutrino
properties, such as decay, cooling or time-dependent
masses~\cite{Craig:2024tky}.  Since our aim is to map out the collider
phenomenology over the range allowed by laboratory data, we consider three
benchmark values of the lightest neutrino mass: $m_{1(3)}=0$
(hierarchical), $m_{1(3)}=0.03$~eV (intermediate) and $m_{1(3)}=0.1$~eV
(quasi-degenerate).  They correspond to $\sum_im_i=0.059$,
$0.120$ and $0.312$~eV for NO and $0.099$, $0.146$
and $0.323$~eV for IO.  The quasi-degenerate benchmark, with
$m_\beta=0.10$~eV (NO) and $0.11$~eV (IO), is well within the KATRIN
bound; it exceeds the cosmological bounds obtained in standard cosmology,
but is compatible with the non-standard scenarios mentioned above.

The same Yukawa couplings induce $\ell_\alpha\to\ell_\beta\gamma$ at one
loop and $\ell_\alpha\to\ell_\beta\ell_\gamma\ell_\delta$ at tree
level, with branching fractions that depend on $Y^\nu$~\cite{Kakizaki:2003jk,Akeroyd:2009nu,Dinh:2012bp}.
Since $Y^\nu\propto1/v_\Delta$, the upper limits on $\mathcal{B}(\mu\to e\gamma)<1.5\times10^{-13}$~\cite{MEGII:2025gzr} and $\mathcal{B}(\mu\to3e)<1.0\times10^{-12}$~\cite{SINDRUM:1987nra} at $90\%$~CL translate into a lower bound on $v_\Delta$. For $\delta_{\rm CP}=3\pi/2$ and
the degenerate spectrum, $\mu\to e\gamma$, which does not depend on the Majorana phases or on the
lightest neutrino mass, gives
$v_\Delta\gtrsim0.9\times10^{-9}~{\rm GeV}\times(1~{\rm TeV}/m_{H^{\pm\pm}})$.
The bound from $\mu\to3e$ depends on the Majorana phases and can be about
ten times stronger.  Maximised over the Majorana phases, the two mass orderings and
$m_{\rm lightest}\le0.1$~eV, we find
\begin{equation}
v_\Delta\gtrsim1.1\times10^{-8}~{\rm GeV}\times\frac{1~{\rm TeV}}{m_{H^{\pm\pm}}} .
\label{eq:lfv}
\end{equation}

At the LHC, the triplet-like scalars are produced mainly through the
Drell--Yan processes $q\bar q\to\gamma^*/Z^*\to H^{++}H^{--},H^+H^-,
H^0A^0$ and $q\bar q'\to W^{\pm*}\to H^{\pm\pm}H^\mp,H^\pm H^0/A^0$.  Their
cross-sections have been discussed in
Refs.~\cite{Muhlleitner:2003me,Akeroyd:2005gt,Han:2007bk,Fuks:2019clu,
Ashanujjaman:2021txz}; the QCD corrections to pair production were
computed in Refs.~\cite{Muhlleitner:2003me,Fuks:2019clu}. For pair
production we use the next-to-leading-order (NLO) cross-sections
$\sigma(pp\to H^{++}H^{--})$ of Ref.~\cite{Fuks:2019clu}, as tabulated by
ATLAS for $\sqrt{s}=13$~TeV together with the corresponding $K$-factors,
$\sigma_{\rm NLO}/\sigma_{\rm LO}=1.07$--$1.36$ for
$m_{H^{\pm\pm}}=400$--$1300$~GeV~\cite{ATLAS:2022pbd,ATLAS:2022hepdata}.  For
associated production we use the NLO pair-production cross-section
multiplied by the ratio $\sigma(pp\to H^{\pm\pm}H^\mp)/\sigma(pp\to
H^{++}H^{--})$ at NLO of Ref.~\cite{Fuks:2019clu}, $1.81$ at
$m_{H^{\pm\pm}}=550$~GeV and $1.85$ at $1$~TeV for $\sqrt{s}=14$~TeV,
which we interpolate linearly in the mass and apply at $13$~TeV.  It is larger than the
pair-production cross-section at all the masses considered here.

\section{Decays of the triplet-like scalars}
\label{sec:decays}

\begin{figure*}[t]
\centering
\includegraphics[width=0.95\textwidth]{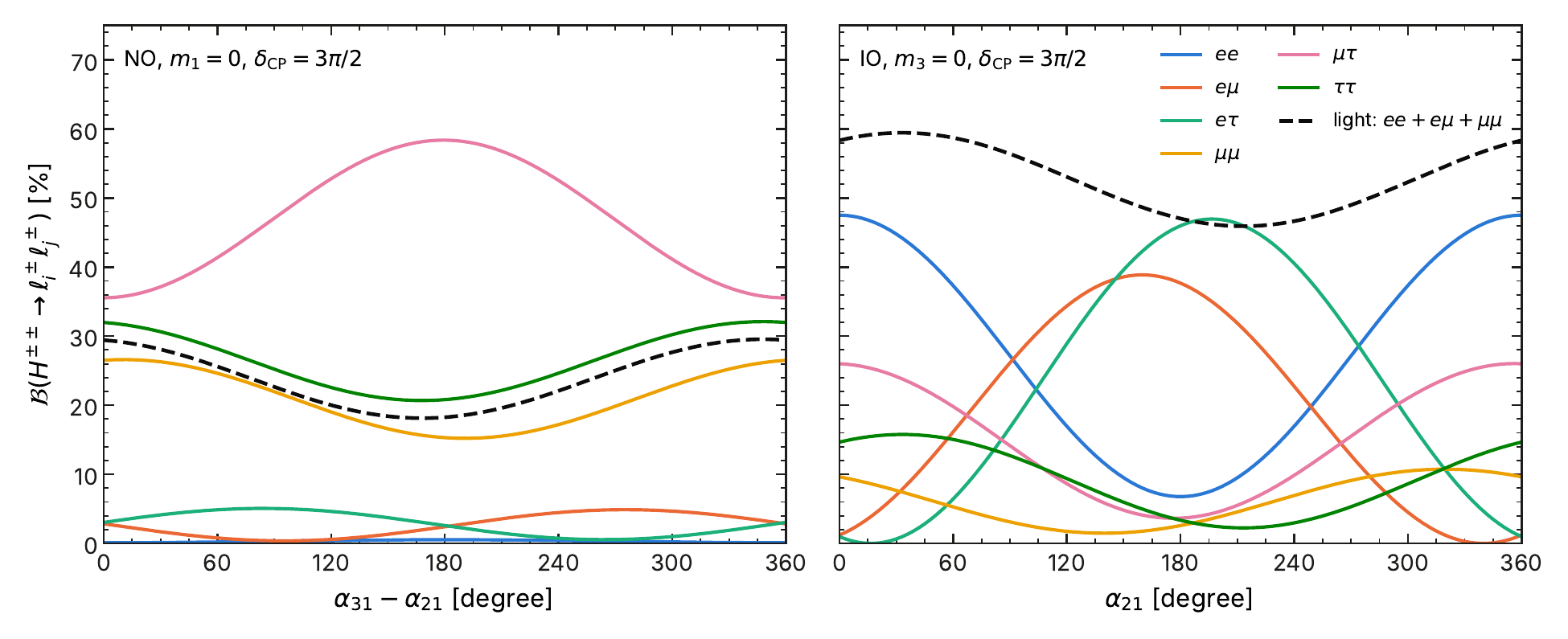}
\caption{Branching ratios of $H^{\pm\pm}\to\ell^\pm_i\ell^\pm_j$ in the
leptonic regime for NO with $m_1=0$ (left, as a function of
$\alpha_{31}-\alpha_{21}$) and IO with $m_3=0$ (right, as a function of
$\alpha_{21}$), for $\delta_{\rm CP}=3\pi/2$.  The dashed line shows the
light-lepton fraction $\mathcal{B}_{ee}+\mathcal{B}_{e\mu}+
\mathcal{B}_{\mu\mu}$.}
\label{fig:brm0}
\end{figure*}

The doubly charged scalar has three types of decay
modes~\cite{Ashanujjaman:2021txz}: (i) leptonic,
$H^{\pm\pm}\to\ell^\pm\ell^\pm$; (ii) gauge boson,
$H^{\pm\pm}\to W^\pm W^\pm$; and (iii) cascade,
$H^{\pm\pm}\to H^\pm W^{\pm(*)}$, which is open only for $\Delta m>0$.
For $m^2_{H^{\pm\pm}}\gg m_W^2$ their relative rates can be estimated
as~\cite{Ashanujjaman:2021txz}
\begin{equation}
\frac{1}{4}\left(\frac{m_\nu}{m_{H^{\pm\pm}}}\right)^2
\left(\frac{v_d}{v_\Delta}\right)^2:
\left(\frac{v_\Delta}{v_d}\right)^2:
\frac{12}{5\pi^2}\frac{{\rm max}(\Delta m,0)^5}{v_d^2m^3_{H^{\pm\pm}}} .
\end{equation}
Thus, for $|\Delta m|\lesssim\mathcal{O}(1)$~GeV, $H^{\pm\pm}$ decays
into leptons for $v_\Delta\lesssim10^{-4}$~GeV and into $W^\pm W^\pm$ for
larger $v_\Delta$, while the cascade dominates for sufficiently large
$\Delta m$ and intermediate $v_\Delta$~\cite{FileviezPerez:2008jbu,
Aoki:2011pz,Melfo:2011nx,Ashanujjaman:2021txz}. Similarly, $H^\pm$ decays
into $\ell^\pm\nu$, $t\bar b$, $W^\pm Z$ and $W^\pm h$, or through
cascades, and the CP-even (CP-odd) neutral scalar decays into $\nu\nu$,
$q\bar q$, $W^+W^-$, $ZZ$ and $hh$ ($hZ$), or through the cascade
$H^\pm W^{\mp*}$~\cite{Aoki:2011pz,Ashanujjaman:2021txz}.  The decay
phase diagrams in the $v_\Delta$--$\Delta m$ plane are shown in
Fig.~2 of Ref.~\cite{Ashanujjaman:2021txz}.

\subsection{The leptonic regime}
\label{sec:leptonic-regime}

\begin{figure*}[t]
\centering
\includegraphics[width=0.9\textwidth]{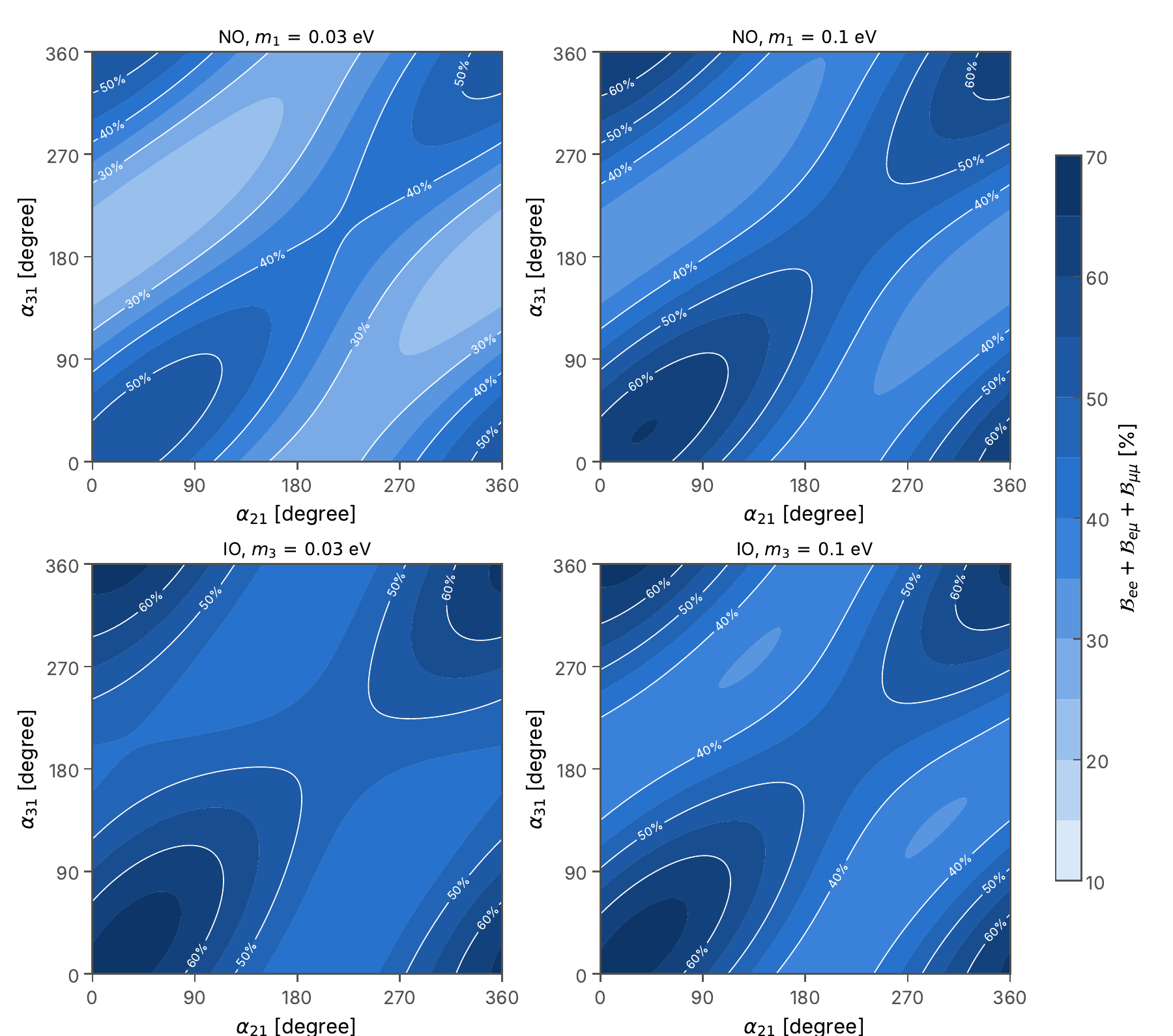}
\caption{Light-lepton fraction $\mathcal{B}_{ee}+\mathcal{B}_{e\mu}+
\mathcal{B}_{\mu\mu}$ of $H^{\pm\pm}$ decays in the
$(\alpha_{21},\alpha_{31})$ plane for $\delta_{\rm CP}=3\pi/2$: NO (top)
and IO (bottom) with lightest neutrino mass $0.03$~eV (left) and
$0.1$~eV (right).  The $\tau$ fraction is $1-\mathcal{B}_{\rm light}$.}
\label{fig:brmaps}
\end{figure*}

\begin{figure*}[t]
\centering
\includegraphics[width=0.95\textwidth]{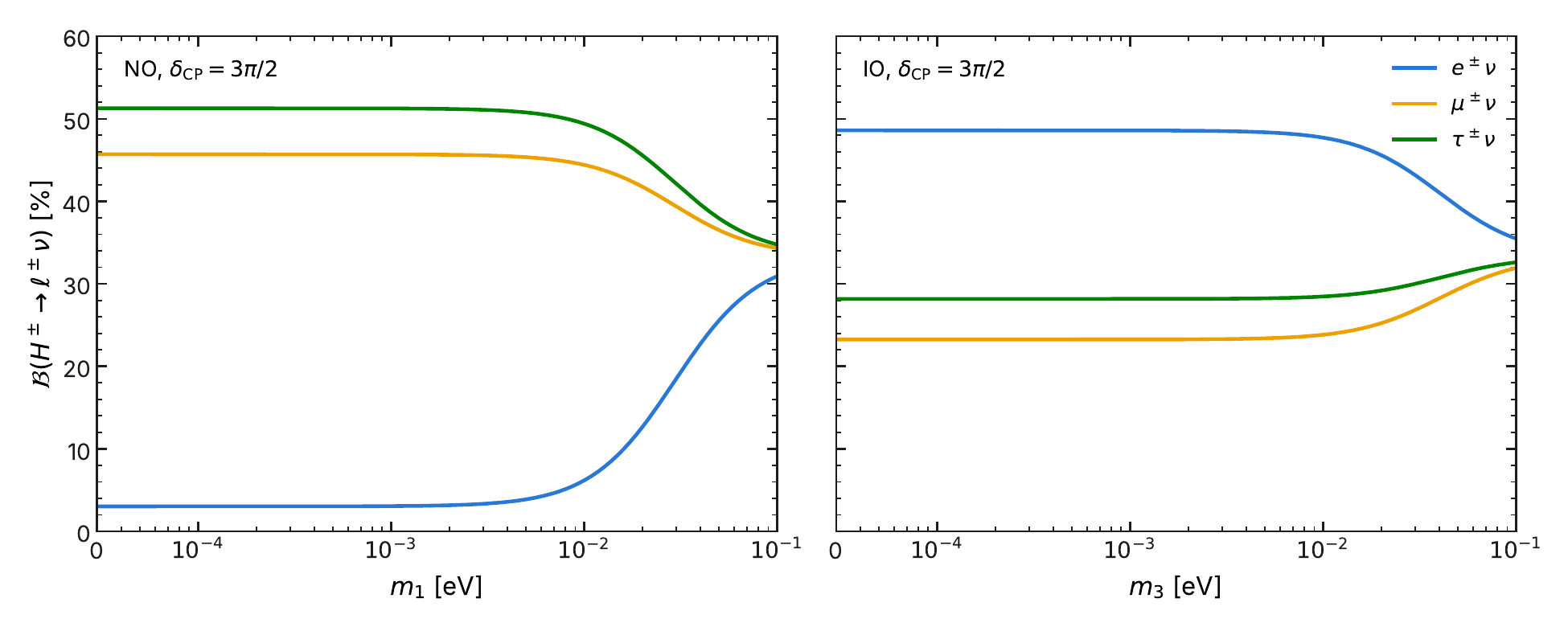}
\caption{Branching ratios of $H^\pm\to\ell^\pm\nu$ in the leptonic regime
as a function of the lightest neutrino mass for NO (left) and IO
(right), for $\delta_{\rm CP}=3\pi/2$.  They do not depend on the Majorana
phases.  The leftmost point of the horizontal axis corresponds to
$m_{1(3)}=0$.}
\label{fig:hp}
\end{figure*}

We consider the region in which the doubly charged scalar decays into a
pair of same-sign leptons, i.e.\ $\Delta m=0$ and small $v_\Delta$.  The
relevant partial widths are~\cite{Ashanujjaman:2021txz}
\begin{eqnarray}
\Gamma(H^{\pm\pm}\to\ell_i^\pm\ell_j^\pm)&=&\frac{\kappa_{ij}\,
|Y^\nu_{ij}|^2\,m_{H^{\pm\pm}}}{8\pi}
\left(1-x_i-x_j\right)\lambda^{1/2}(x_i,x_j),
\label{eq:GHppll}\\
\Gamma(H^{\pm\pm}\to W^\pm W^\pm)&=&\frac{g^4v_\Delta^2\,
m^3_{H^{\pm\pm}}}{64\pi m_W^4}\left(1-4x_W+12x_W^2\right)\beta(x_W),
\label{eq:GHppWW}\\
\Gamma(H^\pm\to\ell_i^\pm\nu)&=&\frac{m_{H^\pm}}{8\pi v_d^2}\Big(
m_{\ell_i}^2\sin^2\beta_\pm+\sum_j|Y^\nu_{ij}|^2v_d^2\cos^2\beta_\pm\Big)
(1-x_i)^2,
\label{eq:GHplnu}\\
\Gamma(H^0/A^0\to\nu\nu)&=&\frac{m_{H^0/A^0}\,c^2}{8\pi}\,
{\rm Tr}\big(Y^{\nu}Y^{\nu\dagger}\big),
\label{eq:GH0nunu}
\end{eqnarray}
where $g$ is the $SU(2)_L$ gauge coupling, $m_W$ the $W$-boson mass, $\kappa_{ij}=2/(1+\delta_{ij})$, $x_{i}=m_{\ell_i}^2/m^2_{H}$ and
$x_W=m_W^2/m^2_{H^{\pm\pm}}$ with $m_H$ the mass of the decaying scalar,
$\lambda(x,y)=(1-x-y)^2-4xy$, $\beta(x)=\sqrt{1-4x}$, and $c=\cos\alpha$
($\cos\beta_0$) for $H^0$ ($A^0$); the widths of $H^\pm$ and $H^0/A^0$ are summed over the neutrino flavours. The competing decays of $H^\pm$
($W^\pm Z$, $W^\pm h$, $t\bar b$) and of $H^0/A^0$ (dibosons and $q\bar
q$) are all proportional to $v_\Delta^2$ and are given in
Ref.~\cite{Ashanujjaman:2021txz}.

Figure~\ref{fig:roi} shows the branching ratios of the four triplet-like
scalars into fermions, $H^{\pm\pm}\to\ell^\pm\ell^\pm$,
$H^\pm\to\ell^\pm\nu$ and $H^0/A^0\to\nu\nu$, as functions of $v_\Delta$
for $\Delta m=0$. For all four scalars the dominant decays change from fermionic to
bosonic at nearly the same value of $v_\Delta$, $(4$--$7)\times10^{-5}$~GeV for
$m_{H^{\pm\pm}}=0.5$--$1$~TeV and a vanishing lightest neutrino mass.  This
crossover value depends only mildly on the parameters: the total leptonic
widths are proportional to $\sum_km_k^2/v_\Delta^2$ (Eq.~\eqref{eq:Gtot} below)
and the bosonic widths to $v_\Delta^2$, so that it scales approximately as
$(\sum_km_k^2)^{1/4}\,m_{H^{\pm\pm}}^{-1/2}$ and changes by less than a factor of two
between $m_{\rm lightest}=0$ and $0.1$~eV. For all the benchmark
spectra of Sec.~\ref{sec:model} and $m_{H^{\pm\pm}}\le1$~TeV the fermionic
branching ratios of all four scalars exceed $99\%$ for
$v_\Delta<1.2\times10^{-5}$~GeV.  Together with the lower bound of
Eq.~\eqref{eq:lfv}, this defines a window of about three orders of
magnitude in $v_\Delta$ in which the decays of all the triplet-like
scalars are fermionic and their flavour structure, discussed below, does
not depend on $v_\Delta$.  In this window the decays are prompt: for NO
with $m_1=0$, $m_{H^{\pm\pm}}=1$~TeV and $v_\Delta=10^{-6}$~GeV,
$\Gamma_{H^{\pm\pm}}=5.1\times10^{-8}$~GeV, i.e.\ $c\tau\simeq3.8$~nm.

\subsection{Flavour structure of the leptonic decays}
\label{sec:flavour}

\begin{table}[tbp]
\centering

\begin{tabular}{lcc}
 & BP$_\tau$ & BP$_\ell$\\
\hline
ordering, $m_{\rm lightest}$ & NO, $m_1=0$ & IO, $m_3=0.03$~eV\\
$(\alpha_{21},\alpha_{31})$ & $(0^\circ,170^\circ)$ & $(30^\circ,15^\circ)$\\
\hline
$\mathcal{B}_{ee}$ & $0.5$ & $38.6$\\
$\mathcal{B}_{e\mu}$ & $2.0$ & $9.1$\\
$\mathcal{B}_{e\tau}$ & $3.0$ & $0.1$\\
$\mathcal{B}_{\mu\mu}$ & $15.6$ & $19.7$\\
$\mathcal{B}_{\mu\tau}$ & $58.2$ & $5.1$\\
$\mathcal{B}_{\tau\tau}$ & $20.7$ & $27.4$\\
\hline
$\mathcal{B}_{\rm light}$ & $18.1$ & $67.4$\\
\hline
$\mathcal{C}_e$ & $3.0$ & $43.2$\\
$\mathcal{C}_\mu$ & $45.7$ & $26.8$\\
$\mathcal{C}_\tau$ & $51.3$ & $30.0$\\
\end{tabular}
\caption{Branching ratios (in \%) of $H^{\pm\pm}$ and $H^\pm$ at the two
benchmark points, for $\delta_{\rm CP}=3\pi/2$ and the parameters of
Table~\ref{tab:nufit}.}
\label{tab:bp}
\end{table}

Inserting Eq.~\eqref{eq:yukawa} into
Eqs.~\eqref{eq:GHppll}--\eqref{eq:GH0nunu} and neglecting the
charged-lepton masses, the total leptonic widths
\begin{equation}
\sum_{i\le j}\Gamma(H^{\pm\pm}\to\ell_i^\pm\ell_j^\pm)
=\sum_i\Gamma(H^\pm\to\ell_i^\pm\nu)
=\Gamma(H^0/A^0\to\nu\nu)
=\frac{m_H}{16\pi v_\Delta^2}\sum_{k}m_k^2
\label{eq:Gtot}
\end{equation}
(with $\cos\beta_\pm,\cos\alpha,\cos\beta_0\simeq1$) depend only on the
neutrino masses and not on the mixing angles or the phases.  The flavour
branching ratios in the leptonic regime are
\begin{eqnarray}
\mathcal{B}(H^{\pm\pm}\to\ell_i^\pm\ell_j^\pm)&=&\frac{\kappa_{ij}\,
|(M_\nu)_{ij}|^2}{\sum_k m_k^2},
\label{eq:BRflavour}\\
\mathcal{B}(H^{\pm}\to\ell_i^\pm\nu)&=&
\frac{(M_\nu M_\nu^\dagger)_{ii}}{\sum_k m_k^2}=
\frac{\sum_k|U_{ik}|^2m_k^2}{\sum_k m_k^2},
\label{eq:BRHp}
\end{eqnarray}
with $(M_\nu)_{ij}=\sum_k U^*_{ik}U^*_{jk}\,m_k$; the denominator follows
from $\sum_{i\le j}\kappa_{ij}|(M_\nu)_{ij}|^2={\rm Tr}(M_\nu
M_\nu^\dagger)=\sum_km_k^2$.  In the following we write
$\mathcal{B}_a\equiv\mathcal{B}(H^{\pm\pm}\to\ell_i^\pm\ell_j^\pm)$ for
the flavour pair $a=\ell_i\ell_j\in\{ee,e\mu,e\tau,\mu\mu,\mu\tau,\tau\tau\}$
(e.g.\ $\mathcal{B}_{e\mu}$), and
$\mathcal{C}_k\equiv\mathcal{B}(H^\pm\to\ell_k^\pm\nu)$, $k=e,\mu,\tau$,
summed over the unobserved neutrino flavours.  The neutral scalars $H^0$ and $A^0$ decay
invisibly into neutrinos.  Several features follow directly.
(i) $\mathcal{C}_k$ does not depend on the Majorana
phases and depends on $\delta_{\rm CP}$ only through $|U_{\mu k}|^2$ and
$|U_{\tau k}|^2$; the variation over $\delta_{\rm CP}\in[0,2\pi)$ is at
most $0.4\%$ for the benchmarks of Sec.~\ref{sec:model},
while $\mathcal{C}_e$ does not depend on $\delta_{\rm CP}$
at all.  (ii) For $m_1=0$ (NO) the $H^{\pm\pm}$ branching ratios depend
on the Majorana phases only through $\alpha_{31}-\alpha_{21}$, and for
$m_3=0$ (IO) only through $\alpha_{21}$, since an overall phase of $M_\nu$
drops out of Eq.~\eqref{eq:BRflavour}.  (iii) A simultaneous change of
sign of all CP phases leaves Eq.~\eqref{eq:BRflavour} unchanged.
(iv) In the quasi-degenerate limit with all CP phases vanishing,
$M_\nu\propto U^*U^\dagger=\mathcal{I}$ and
$\mathcal{B}_{ee}\simeq\mathcal{B}_{\mu\mu}\simeq\mathcal{B}_{\tau\tau}
\simeq1/3$~\cite{FileviezPerez:2008jbu,Garayoa:2007fw}. The
dependence of these branching ratios on the neutrino parameters has been
studied in Refs.~\cite{Garayoa:2007fw,Kadastik:2007yd,Akeroyd:2007zv,
FileviezPerez:2008jbu}. For the discussion of the collider bounds, we group the six
$H^{\pm\pm}$ channels into the light-lepton modes,
$\mathcal{B}_{\rm light}\equiv\mathcal{B}_{ee}+\mathcal{B}_{e\mu}+
\mathcal{B}_{\mu\mu}$, and the $\tau$ modes,
$\mathcal{B}_{\tau}\equiv\mathcal{B}_{e\tau}+\mathcal{B}_{\mu\tau}+
\mathcal{B}_{\tau\tau}=1-\mathcal{B}_{\rm light}$.

Figure~\ref{fig:brm0} shows the six $H^{\pm\pm}$ branching ratios for
the hierarchical spectra, $m_1=0$ (NO) and $m_3=0$ (IO), as functions of
the single relevant Majorana phase. For NO, $M_\nu$ is dominated by the heaviest state, which has only a
small electron component.  The decays therefore go mostly into the
$\mu\tau$, $\tau\tau$ and $\mu\mu$ final states, with $\mu\tau$ the largest,
while each of the modes with an electron stays at or below about $5\%$; the
Majorana phase mainly shifts the rate between $\mu\tau$ and the
flavour-diagonal modes.  The light-lepton fraction is correspondingly
small, $\mathcal{B}_{\rm light}=18$--$30\%$.
For IO the two heavy states are nearly degenerate and both have large
electron components: $ee$ is the largest mode for $\alpha_{21}=0$, whereas
for $\alpha_{21}\simeq180^\circ$ their contributions to $(M_\nu)_{ee}$
partially cancel and the decays are dominated by $e\mu$ and $e\tau$.
Since the rate then moves between modes with an electron,
$\mathcal{B}_{\rm light}$ varies much less than the individual channels,
between $46\%$ and $59\%$.
These features agree with the earlier studies~\cite{Garayoa:2007fw,Akeroyd:2007zv,
FileviezPerez:2008jbu}.

For $m_{1(3)}\neq0$, both Majorana phases are physical.
Figure~\ref{fig:brmaps} shows $\mathcal{B}_{\rm light}$ in the
$(\alpha_{21},\alpha_{31})$ plane for the intermediate and
quasi-degenerate spectra. The Majorana phases now have a larger effect than for the hierarchical
spectra: $\mathcal{B}_{\rm light}$ ranges over $20$--$54\%$ ($31$--$65\%$)
for NO with $m_1=0.03$ ($0.1$)~eV and over $40$--$67\%$ ($35$--$67\%$) for IO
with $m_3=0.03$ ($0.1$)~eV.  Averaged over the plane at fixed
$\alpha_{31}-\alpha_{21}$, it is largest close to $\alpha_{31}=\alpha_{21}$
and smallest close to $\alpha_{31}-\alpha_{21}=180^\circ$.  A single channel
can dominate: for NO with $m_1=0.03$~eV, $\mathcal{B}_{\mu\tau}$ reaches
$74\%$.  Scanning in addition over $m_{1(3)}\in[0,0.1]$~eV and over
$\delta_{\rm CP}$, the $\tau$ modes together can account for up to $85\%$ (NO)
and $65\%$ (IO) of the $H^{\pm\pm}$ decays.

The flavour composition of the $H^\pm$ decays, Eq.~\eqref{eq:BRHp}, is
shown in Fig.~\ref{fig:hp} as a function of the lightest neutrino mass. For NO with $m_1=0$ the $H^\pm$ decays mostly into $\tau^\pm\nu$ and
$\mu^\pm\nu$, in comparable proportions, with only $3\%$ into $e^\pm\nu$; for IO
with $m_3=0$ the $e^\pm\nu$ mode is the largest, with $49\%$ of the decays, and
the rest is shared between $\tau^\pm\nu$ and $\mu^\pm\nu$, in agreement with
Ref.~\cite{FileviezPerez:2008jbu}.  For $m_{1(3)}=0.1$~eV all three
approaches one third.  The neutral scalars $H^0$ and $A^0$ decay invisibly,
with the widths of Eq.~\eqref{eq:Gtot}; for $\Delta m=0$ the processes
$pp\to H^0A^0$ and $pp\to H^\pm H^0/A^0$ therefore do not lead to
multilepton final states, as already noted in
Ref.~\cite{Ashanujjaman:2021txz}.

\subsection{Benchmark points}
\label{sec:bp}

To compare the bounds of the different searches at fixed branching
ratios, we define two benchmark points for $\delta_{\rm CP}=3\pi/2$, given
in Table~\ref{tab:bp}.  BP$_\tau$ (NO, $m_1=0$, $\alpha_{21}=0$,
$\alpha_{31}=170^\circ$) has the smallest light-lepton fraction of the
$m_1=0$ scan, $\mathcal{B}_{\rm light}=18.1\%$, with the $\mu\tau$ mode
alone accounting for $58.2\%$ of the $H^{\pm\pm}$ decays.  BP$_\ell$ (IO,
$m_3=0.03$~eV, $\alpha_{21}=30^\circ$, $\alpha_{31}=15^\circ$) has the
largest light-lepton fraction, $\mathcal{B}_{\rm light}=67.4\%$, among
the points of the $15^\circ$ grid in $(\alpha_{21},\alpha_{31})$ used in
Sec.~\ref{sec:results} for $m_{1(3)}=0.03$ and $0.1$~eV, with
$\mathcal{B}_{ee}=38.6\%$.  Both points lie on the grids for which the
bounds are computed in the following sections.  For comparison, we also
use the democratic benchmark of the experimental analyses,
$\mathcal{B}_a=1/6$, supplemented by $\mathcal{C}_k=1/3$ for $H^\pm$.

\section{Existing LHC searches}
\label{sec:searches}

\begin{figure*}[tbp]
\centering
\includegraphics[width=0.95\textwidth]{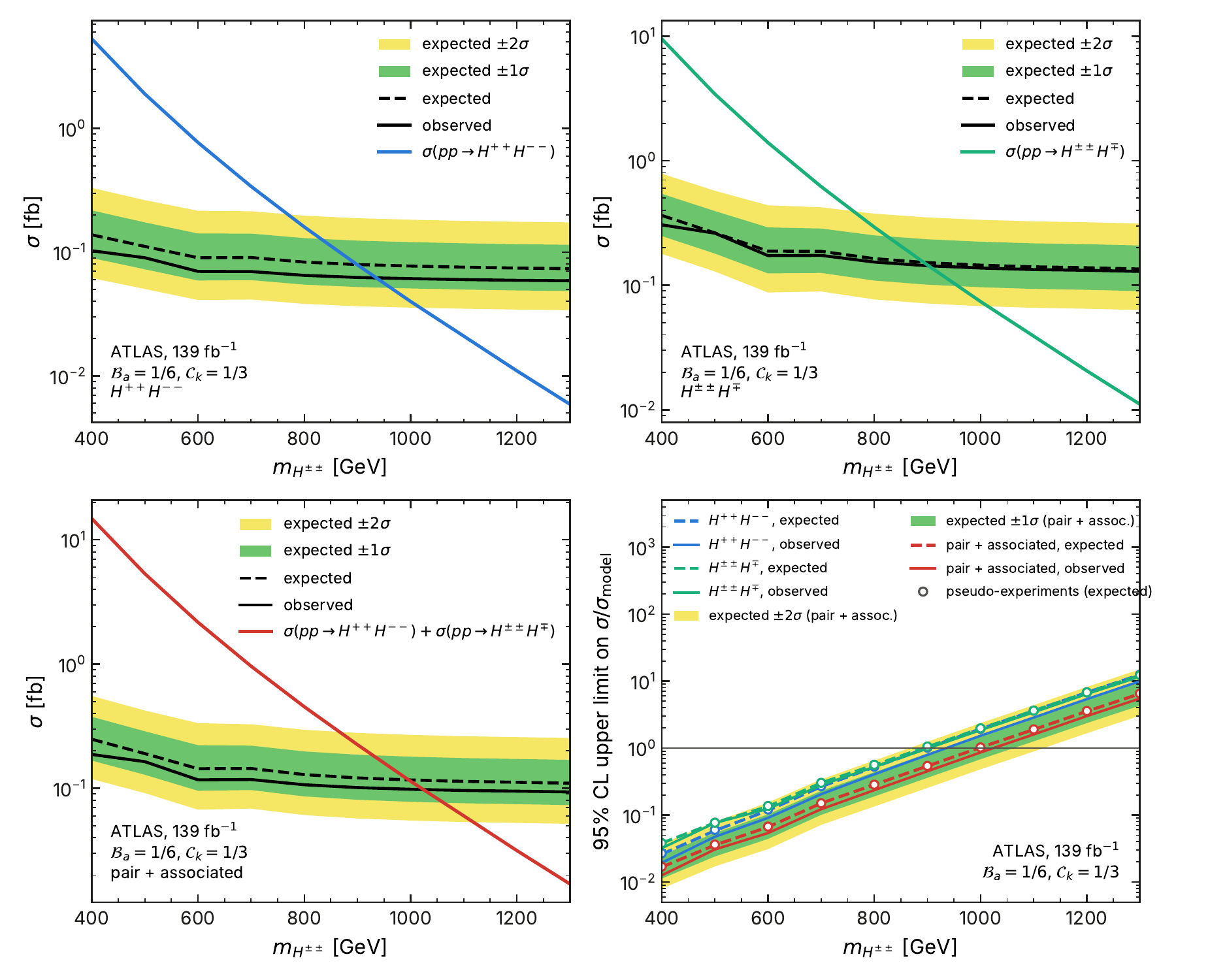}
\caption{Democratic benchmark, $\mathcal{B}_a=1/6$ and $\mathcal{C}_k=1/3$,
ATLAS search~\cite{ATLAS:2022pbd}.  Upper panels and lower left panel:
expected (dashed, with $\pm1\sigma$ and $\pm2\sigma$ bands) and observed
(solid black) $95\%$~CL upper limits on $\sigma(pp\to H^{++}H^{--})$,
$\sigma(pp\to H^{\pm\pm}H^\mp)$ and their sum, compared with the
corresponding cross-sections.  Lower right panel: expected (dashed) and
observed (solid) $95\%$~CL upper limits on $\sigma/\sigma_{\rm model}$ for
pair production (blue), associated production (green) and their sum
(red, with the bands of the expected limit); the bounds on
$m_{H^{\pm\pm}}$ are the intersections with $\sigma/\sigma_{\rm model}=1$.
Open circles: expected limits from pseudo-experiments.}
\label{fig:bench}
\end{figure*}

The ATLAS and CMS collaborations have searched for
$H^{\pm\pm}\to\ell^\pm\ell^{\prime\pm}$ in Run~1 and Run~2 of the LHC.  At
$\sqrt{s}=7$~TeV, ATLAS analysed $4.7~{\rm fb}^{-1}$ in the $ee$, $e\mu$
and $\mu\mu$ channels and, assuming pair production, coupling to
left-handed fermions and a $100\%$ branching ratio into each final state,
excluded $m_{H^{\pm\pm}}$ below $409$, $375$ and $398$~GeV,
respectively~\cite{ATLAS:2012hi}.  CMS, with $4.9~{\rm fb}^{-1}$ at the
same energy, selected events with three or more charged leptons, probed in
addition the $\tau$-containing modes ($e\tau$, $\mu\tau$, $\tau\tau$) and,
assuming degenerate $H^{\pm\pm}$ and $H^\pm$, included associated
$H^{\pm\pm}H^\mp$ production in addition to pair production.  For a
$100\%$ branching ratio into a single channel, the resulting lower bounds
range from $204$~GeV ($\tau\tau$) to $459$~GeV ($\mu\mu$); with pair
production alone they would be $169$--$395$~GeV~\cite{CMS:2012fgz}.  At
$\sqrt{s}=8$~TeV, ATLAS used $20.3~{\rm fb}^{-1}$ to raise the
$ee$, $e\mu$ and $\mu\mu$ limits on $H^{\pm\pm}_L$ to $551$, $468$ and
$516$~GeV, again with pair production only~\cite{ATLAS:2014kca}.

The first $\sqrt{s}=13$~TeV analysis by ATLAS, based on
$36.1~{\rm fb}^{-1}$, considered only the $ee$, $e\mu$ and $\mu\mu$
channels and pair production, and obtained lower limits between $770$ and
$870$~GeV on $m_{H^{\pm\pm}}$ for a total branching ratio of $100\%$ into
these light-lepton pairs~\cite{ATLAS:2017xqs}.
The CMS analysis with $12.9~{\rm fb}^{-1}$ at $\sqrt{s}=13$~TeV~\cite{CMS:2017pet} considers all six flavour combinations
with $100\%$ branching ratio into each of them, together with four Type-II seesaw benchmark
points motivated by neutrino data.  It uses the four-lepton final states
for pair production and the three-lepton final states for associated
production, and excludes $m_{H^{\pm\pm}}$ below $800$--$820$~GeV for $ee$,
$e\mu$ and $\mu\mu$, $714$~GeV for $e\tau$, $643$~GeV for $\mu\tau$ and
$535$~GeV for $\tau\tau$, and below $716$--$761$~GeV for the benchmark
points~\cite{CMS:2017pet}.

The most sensitive search to date is the ATLAS multilepton search with
the full Run-2 data set of $139~{\rm fb}^{-1}$~\cite{ATLAS:2022pbd}.  It
selects events with two, three or four light leptons, $e$ or
$\mu$\footnote{Restricting the selection to light leptons does not remove
the $\tau$-containing modes; electrons and muons from leptonic $\tau$
decays are selected like prompt ones~\cite{ATLAS:2022pbd}, so that
$e\tau$, $\mu\tau$ and $\tau\tau$ decays contribute to the signal,
although suppressed by $\mathcal{B}(\tau\to\ell\nu\bar\nu)\simeq0.35$ per
$\tau$ and by the softer lepton spectra.  Only hadronic $\tau$ decays are
not used.}, and assumes equal branching ratios, $\mathcal{B}_a=1/6$, into
each of the six flavour combinations.  It sets an observed (expected)
lower limit of $1080$ ($1065^{+30}_{-50}$)~GeV in the left-right symmetric
Type-II seesaw model, in which the doubly charged scalar of the SU(2)$_R$
triplet also contributes to the signal, and $900$ ($880^{+30}_{-40}$)~GeV in
the Zee--Babu model.  No limit is quoted for the minimal Type-II seesaw,
in which only the SU(2)$_L$ triplet is present.  The limit figure of
Ref.~\cite{ATLAS:2022pbd} also shows $\sigma(pp\to H^{++}H^{--})$ for the
SU(2)$_L$ triplet alone; from the cross-section limits and cross-sections
given in HEPData~\cite{ATLAS:2022hepdata}, its intersection with the
expected (observed) limit lies at about $1010$ ($1025$)~GeV.\footnote{The
four-lepton signal yield in the ATLAS auxiliary
cutflow~\cite{ATLAS:2022pbd_aux} is not consistent with the branching
ratios assumed in the search, as discussed in Ref.~\cite{Ghosh:2026vqx},
where this search was reanalysed.  We therefore use our own simulated
signal throughout this work.}

CMS has also searched for nonresonant new physics in final states with
three or more charged leptons, including hadronically decaying $\tau$
leptons, with $138~{\rm fb}^{-1}$ at
$\sqrt{s}=13$~TeV~\cite{CMS:2022multilep}.  This search was interpreted
in terms of Type-III seesaw heavy fermions, vector-like $\tau$ leptons and
scalar leptoquarks, but not of doubly charged scalars; we recast it in
Sec.~\ref{sec:cms}.  Finally, for large $v_\Delta$, where $H^{\pm\pm}$
decays into $W^\pm W^\pm$, ATLAS excluded $m_{H^{\pm\pm}}$ between $200$
and $220$~GeV with $36.1~{\rm fb}^{-1}$ using pair
production~\cite{ATLAS:2018ceg}, and up to $350$~GeV (pair production) and
$230$~GeV (associated production) with
$139~{\rm fb}^{-1}$~\cite{ATLAS:2021jol}.  These searches probe the
bosonic regime and are not relevant for the leptonic decays studied here.

\section{Signal and statistical procedure}
\label{sec:signal}

\begin{figure*}[tbp]
\centering
\includegraphics[width=0.95\textwidth]{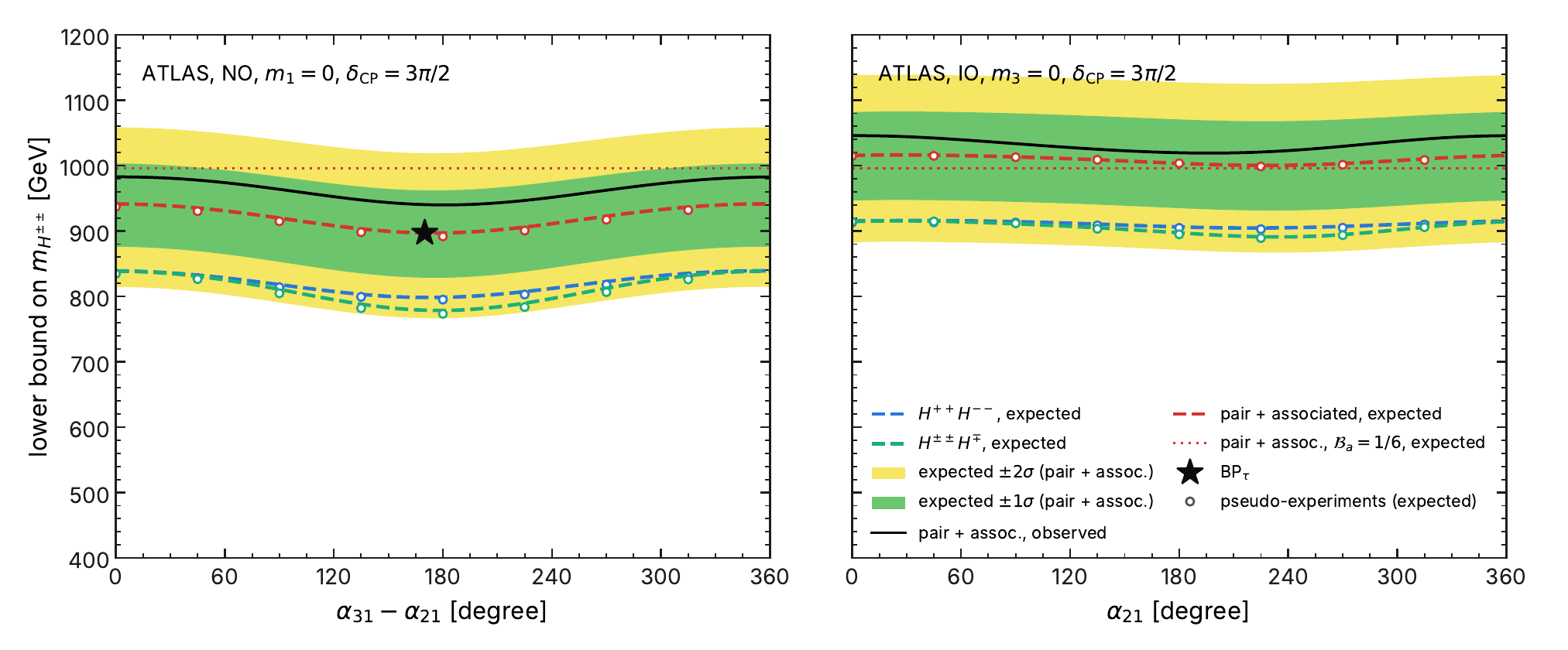}
\caption{Expected $95\%$~CL lower bound on $m_{H^{\pm\pm}}$ from the ATLAS
search for NO with $m_1=0$ (left, as a function of
$\alpha_{31}-\alpha_{21}$) and IO with $m_3=0$ (right, as a function of
$\alpha_{21}$), $\delta_{\rm CP}=3\pi/2$, $\Delta m=0$: expected bounds
from pair production (blue dashed), associated production (green dashed)
and their sum (red dashed, with $\pm1\sigma$ and $\pm2\sigma$ bands), and
observed bound from the sum (black solid).  Open circles: expected bounds
from pseudo-experiments.  Red dotted line: expected bound from the sum of
pair and associated production for the democratic benchmark.  The star
marks BP$_\tau$.}
\label{fig:bound1d}
\end{figure*}

In this section we describe the ingredients that are common to the
reinterpretation of the ATLAS and CMS searches: the composition of the
signal for given branching ratios, its normalisation, the event
simulation and the statistical procedure.  Throughout, $\Delta m=0$, the
neutrino parameters are those of Table~\ref{tab:nufit}, and $v_\Delta$
lies in the leptonic regime of Sec.~\ref{sec:leptonic-regime}, in which
the bounds do not depend on $v_\Delta$.

\subsection{Signal}
\label{sec:signal-model}

\begin{figure*}[t]
\centering
\includegraphics[width=\textwidth]{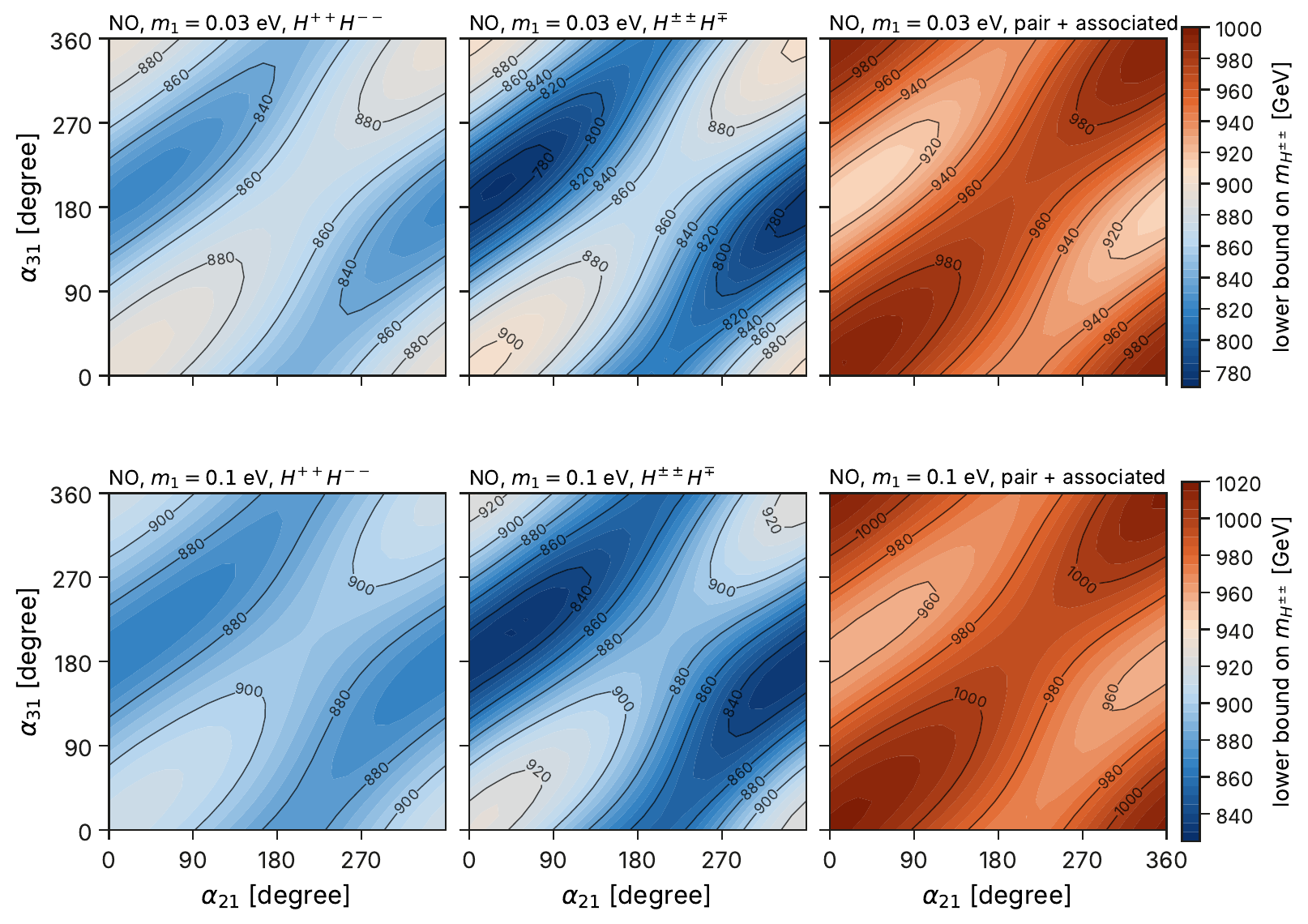}
\caption{Expected $95\%$~CL lower bound on $m_{H^{\pm\pm}}$ (in GeV)
from the ATLAS search in the $(\alpha_{21},\alpha_{31})$ plane for NO with
$m_1=0.03$~eV (top) and $m_1=0.1$~eV (bottom), $\delta_{\rm CP}=3\pi/2$,
$\Delta m=0$: pair production (left), associated production (middle) and
their sum (right).  The colour scale is common to the three panels of a
row; the contours are spaced by $20$~GeV.}
\label{fig:mapsNO}
\end{figure*}

In the leptonic regime each $H^{\pm\pm}$ decays into the flavour pair $a$
with branching ratio $\mathcal{B}_a$ of Eq.~\eqref{eq:BRflavour}.  The
pair-production signal is therefore a superposition of $21$ decay
channels, one for each unordered pair $(a,b)$ of $H^{++}$ and $H^{--}$
decay modes.  We simulate each channel separately with unit branching
ratios and obtain, in every bin of the signal regions,
\begin{equation}
S_{\rm pair}=\sum_{a\le b}w_{ab}\,S_{ab},
\label{eq:reweight}
\end{equation}
where the indices $a$ and $b$ run from $1$ to $6$ for the modes
$ee$, $e\mu$, $e\tau$, $\mu\mu$, $\mu\tau$ and $\tau\tau$,
with $w_{aa}=\mathcal{B}_a^2$ and $w_{ab}=2\,\mathcal{B}_a\mathcal{B}_b$ for
$a\neq b$, where $S_{ab}$ is the yield of channel $(a,b)$, normalised to
$\sigma(pp\to H^{++}H^{--})$ (Sec.~\ref{sec:model}).

In the same regime $H^\pm$ decays into $\ell_k^\pm\nu$ with branching ratio
$\mathcal{C}_k$ of Eq.~\eqref{eq:BRHp} (Fig.~\ref{fig:hp}).  The
associated signal consists of $18$ channels, simulated with unit
branching ratios for $m_{H^\pm}=m_{H^{\pm\pm}}$ and normalised to
$\sigma(pp\to H^{\pm\pm}H^\mp)$, and
\begin{equation}
S_{\rm assoc}=\sum_{a}\sum_{k}\mathcal{B}_a\,\mathcal{C}_k\,Y_{ak},
\label{eq:reweightassoc}
\end{equation}
where $Y_{ak}$ is the yield of the channel with $H^{\pm\pm}$ decay mode
$a$ and $H^\pm$ decay mode $k$.  Since the $\mathcal{C}_k$ do not depend
on the Majorana phases (Sec.~\ref{sec:flavour}), the Majorana phases
enter the associated signal linearly, through the $\mathcal{B}_a$,
whereas they enter the pair signal quadratically.  The hard process of
associated production gives at most three charged leptons.

Pair and associated production contribute to the same signal regions,
and in the minimal Type-II seesaw the signal in each bin is
\begin{equation}
S=S_{\rm pair}+S_{\rm assoc}.
\label{eq:comb}
\end{equation}
We quote bounds for pair production alone, as in the ATLAS
interpretation, for associated production alone, and for their sum,
which is the prediction of the model.

The signal events are generated at leading order with
\MG~\cite{Alwall:2014hca} for $m_{H^{\pm\pm}}=m_{H^\pm}=400$--$1300$~GeV
in steps of $100$~GeV and normalised to the cross-sections of
Sec.~\ref{sec:model}.  Showering and hadronisation are performed with
\textsc{Pythia}~8~\cite{Sjostrand:2014zea}.  For the ATLAS search, the
detector response is simulated with \textsc{Delphes}~3~\cite{deFavereau:2013fsa},
and the object reconstruction and event selection of
Ref.~\cite{ATLAS:2022pbd} are applied, as in our reanalysis of this
search~\cite{Ghosh:2026vqx}.  For the CMS search, the object selection and event categorisation of
Ref.~\cite{CMS:2022multilep} are applied, together with
the reconstruction and identification efficiencies of electrons, muons and
hadronically decaying $\tau$ leptons ($\tau_h$) published by CMS for this
purpose~\cite{CMS:2022hepdata}.
The signal regions, the backgrounds and our signal yields for the benchmark points are given in
Appendices~\ref{app:atlas} and \ref{app:cms}.

\subsection{Statistical procedure}
\label{sec:stat}

\begin{figure*}[tbp]
\centering
\includegraphics[width=\textwidth]{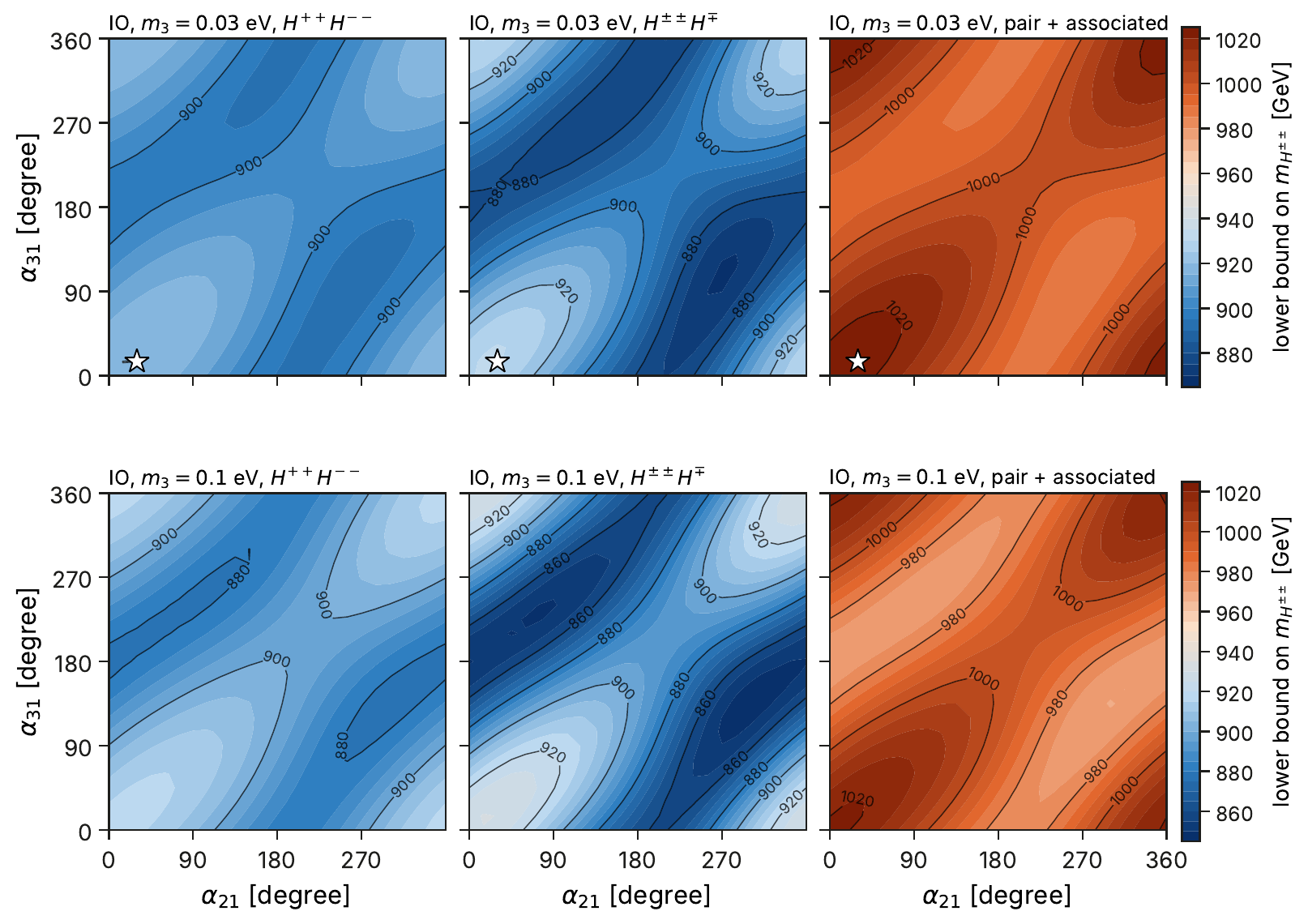}
\caption{Same as Fig.~\ref{fig:mapsNO} for IO with $m_3=0.03$~eV (top)
and $m_3=0.1$~eV (bottom).  The star marks BP$_\ell$.}
\label{fig:mapsIO}
\end{figure*}

For each search we construct a binned likelihood, the product of Poisson
terms over the bins of the signal regions,
\begin{equation}
L(\mu,\boldsymbol{\gamma})=\prod_i{\rm Pois}\left(n_i\,|\,\mu s_i+\gamma_ib_i\right)\,
{\rm Pois}\left(\tau_i\,|\,\gamma_i\tau_i\right),
\label{eq:likelihood}
\end{equation}
where $\tau_i=(b_i/\sigma_i)^2$, $s_i$ is the signal of
Eqs.~\eqref{eq:reweight}--\eqref{eq:comb}, $b_i$ and $\sigma_i$ are the
post-fit background and its uncertainty published by the
collaboration, and $\mu$ is the signal strength in units of the model
prediction.  Each bin has its own nuisance parameter $\gamma_i$ for the
background uncertainty, constrained by a Poisson auxiliary measurement;
the correlations between bins are not public and are neglected, and
uncertainties on the signal are not included.  This likelihood
corresponds to the one implemented in \textsc{pyhf}~\cite{Heinrich:2021gyp,Feickert:2022lzh}
with an uncorrelated background uncertainty in each bin; we have
checked that our numerical implementation of the likelihood and of the
limit calculation gives the same upper limits as \textsc{pyhf}.  Upper limits
$\mu_{95}$ at $95\%$~CL are obtained with the CL$_s$
method~\cite{Junk:1999kv,Read:2002hq} and the test statistic
$\tilde q_\mu$ of Ref.~\cite{Cowan:2010js}, using the asymptotic
formulae~\cite{Cowan:2010js}.  Observed limits use the observed counts
published by the collaborations~\cite{ATLAS:2022hepdata,CMS:2022hepdata};
expected limits, i.e.\ the median limits expected in the absence of a
signal, and their $\pm1\sigma$ and $\pm2\sigma$ bands are computed with
the observed counts replaced by the background.  The lower bound on
$m_{H^{\pm\pm}}$ is the mass at which $\mu_{95}=1$, obtained by
interpolating $\ln\mu_{95}$ linearly between the simulated masses.

The ATLAS collaboration determined the distributions of the test
statistic with pseudo-experiments, since several of the most sensitive
bins contain $\mathcal{O}(1)$ expected background
events~\cite{ATLAS:2022pbd}.  We have therefore repeated the calculation
of the expected ATLAS limits with pseudo-experiments, following the
\textsc{pyhf} toy calculator, for the democratic benchmark and the two
benchmark points of Sec.~\ref{sec:bp} ($4\times10^4$ pseudo-experiments),
for the hierarchical spectra in steps of $45^\circ$ and for $20$ points of
the maps of Sec.~\ref{sec:res-deg} ($2\times10^4$ pseudo-experiments).  The median
bounds from pseudo-experiments are lower than those from the asymptotic
formulae by $2$--$3$~GeV on average, with differences of at most
$6$~GeV and a point-to-point spread of $2$~GeV, while the $\pm1\sigma$ bands for the democratic benchmark are narrower by
$11$--$16$~GeV on each side.
The choice between the two methods is dictated by computing resources: pseudo-experiments are much more expensive than the asymptotic formulae and are not feasible for the scans over the neutrino parameters.
Since the differences in the median are of a few GeV, we therefore use the
asymptotic formulae for all the results, expected and observed, for
ATLAS, CMS and their combination, and show the results with
pseudo-experiments where they are available.

\section{Bounds from the ATLAS search}
\label{sec:results}

The ATLAS search with $139~{\rm fb}^{-1}$~\cite{ATLAS:2022pbd} selects
events with two, three or four light leptons and defines five signal
regions: SR2L $ee$, $e\mu$ and $\mu\mu$, SR3L and SR4L.  In SR2L and SR3L
the invariant mass of the two leading same-charge leptons is used as the
discriminating variable, with three bins in each SR2L channel and four in
SR3L, and SR4L is a single bin.  The signal regions, the backgrounds and
our signal yields in these $14$ bins are given in
Appendix~\ref{app:atlas}.  All the results of this section are $95\%$~CL
lower bounds on $m_{H^{\pm\pm}}$ for the minimal Type-II seesaw, with
$\delta_{\rm CP}=3\pi/2$.  We discuss mainly the expected bounds, which
measure the sensitivity of the search.

\subsection{Democratic benchmark}
\label{sec:res-bench}

\begin{figure*}[tbp]
\centering
\includegraphics[width=\textwidth]{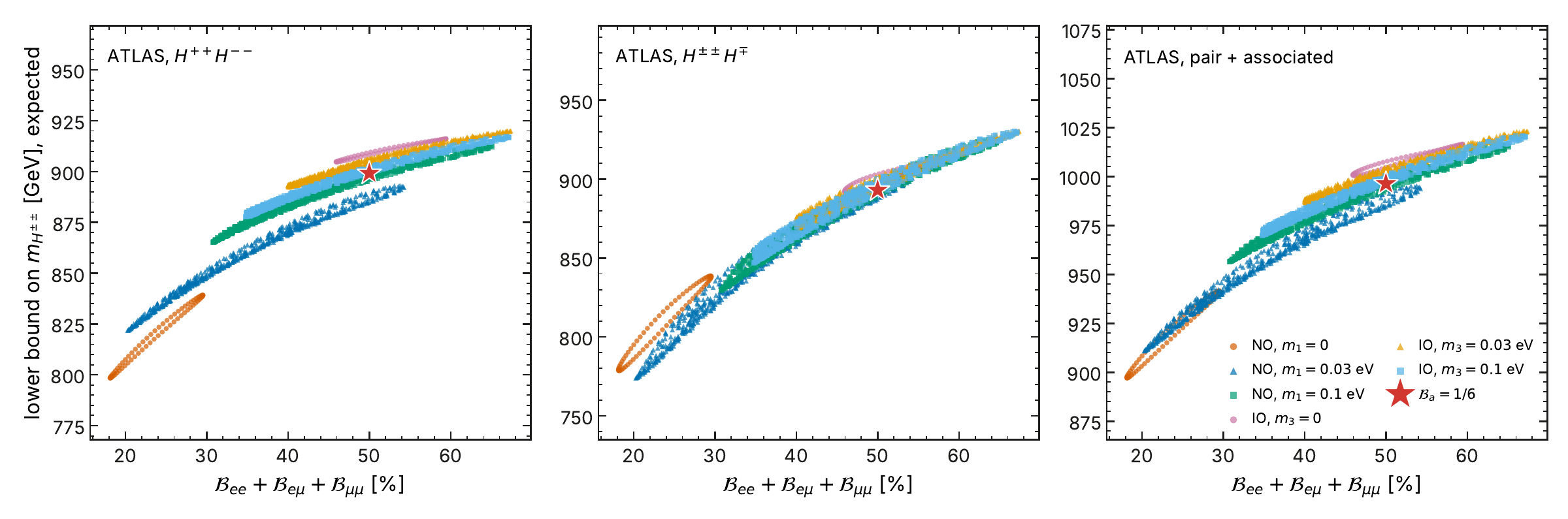}
\caption{Expected $95\%$~CL lower bound on $m_{H^{\pm\pm}}$ from the ATLAS
search versus $\mathcal{B}_{ee}+\mathcal{B}_{e\mu}+\mathcal{B}_{\mu\mu}$
for all the phase points of Figs.~\ref{fig:bound1d}--\ref{fig:mapsIO}:
pair production (left), associated production (middle) and their sum
(right).  The star marks the democratic benchmark.}
\label{fig:corr}
\end{figure*}

\begin{table}[!t]
\centering

\begin{tabular}{llccc}
 & & $H^{++}H^{--}$ & $H^{\pm\pm}H^\mp$ & sum\\
\hline
$\mathcal{B}_a=1/6$ & exp. & 900 [830--965] & 895 [825--960] & 995 [930--1060]\\
 & toys & 895 & 890 & 995\\
 & obs. & 935 & 900 & 1025\\
\hline
BP$_\tau$ & exp. & 800 [730--865] & 780 [710--845] & 895 [830--960]\\
 & toys & 795 & 775 & 895\\
 & obs. & 845 & 815 & 940\\
\hline
BP$_\ell$ & exp. & 920 [855--985] & 930 [865--995] & 1025 [955--1090]\\
 & toys & 915 & 930 & 1020\\
 & obs. & 960 & 940 & 1055\\
\end{tabular}
\caption{ATLAS: $95\%$~CL lower bounds on $m_{H^{\pm\pm}}$ (in GeV) for the
democratic benchmark and the two benchmark points of Table~\ref{tab:bp}:
expected bound with the $\pm1\sigma$ band in brackets (asymptotic
formulae), expected bound from pseudo-experiments (toys) and observed
bound (obs.).}
\label{tab:atlasbp}
\end{table}

We first take $\mathcal{B}_a=1/6$ for $H^{\pm\pm}$, as in the ATLAS
interpretation, and $\mathcal{C}_k=1/3$ for $H^\pm$.  The latter is the
limit of Eq.~\eqref{eq:BRHp} for large $m_{\rm lightest}$ and serves
only as a reference point.  Figure~\ref{fig:bench} shows the upper limits
on the cross-sections and the corresponding $\mu_{95}$, i.e.\ the upper
limit on $\sigma/\sigma_{\rm model}$, as a function of the mass.  Pair
production alone gives an expected bound of
900~GeV.
Associated production alone gives a similar bound,
895~GeV, and the sum of
the two, the prediction of the model, gives 995 GeV, about 95 GeV above
pair production alone.  The expected limits from pseudo-experiments, shown
as open circles, are within a few GeV of these values.  The observed bounds
are 935, 900 and 1025~GeV,
stronger than the expected ones because in the most sensitive bins,
SR4L and the highest-mass bin of SR3L, the observed counts lie below the
background (Table~\ref{tab:atlasbins}).

The two production modes populate the signal regions differently.  The
associated signal, with at most three charged leptons, is collected
mainly in SR3L and in the SR2L regions, whereas the pair
signal is shared between SR3L and SR4L.
Using only the bins of one signal region at a time, SR3L gives the
strongest bound for both production modes; for pair production SR4L
alone gives a bound close to that of SR3L, while the SR2L regions alone
give much weaker bounds.  In the ATLAS analysis the four-lepton channel
gives the strongest limit~\cite{ATLAS:2022pbd}; the difference reflects
the four-lepton signal yield discussed in Sec.~\ref{sec:searches}, which is
larger in the ATLAS analysis than in our simulation.

\subsection{Dependence on the neutrino parameters}
\label{sec:atlas-real}

\begin{figure*}[!t]
\centering
\includegraphics[width=0.95\textwidth]{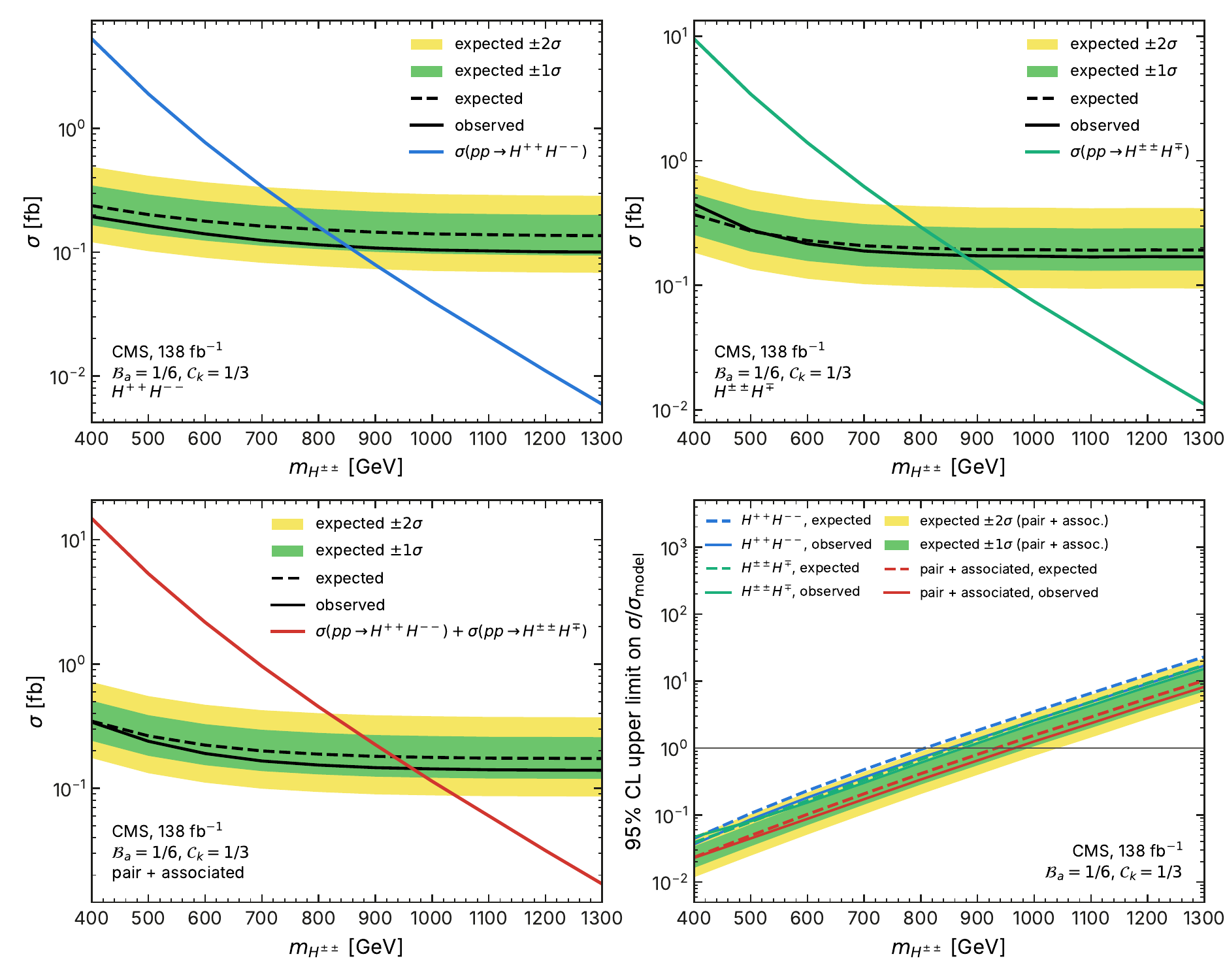}
\caption{Same as Fig.~\ref{fig:bench} for the CMS
search.}
\label{fig:cmsbench}
\end{figure*}

\subsubsection{Hierarchical neutrino spectra}
\label{sec:res-hier}

For $m_1=0$ (NO) and $m_3=0$ (IO) the $H^{\pm\pm}$ branching ratios
depend on a single combination of the Majorana phases,
$\alpha_{31}-\alpha_{21}$ and $\alpha_{21}$, respectively
(Sec.~\ref{sec:flavour}), which we scan in steps of $5^\circ$.
Figure~\ref{fig:bound1d} shows the bounds from pair production,
associated production and their sum.  For NO the bound depends strongly
on the phase.  It is weakest near $\alpha_{31}-\alpha_{21}=180^\circ$,
where $\mathcal{B}_{\rm light}$ is smallest and $\mathcal{B}_{\mu\tau}$
largest (Fig.~\ref{fig:brm0}); there pair production gives about
$800$~GeV, compared with $900$~GeV for democratic branching
ratios.  For IO the bound changes little with the phase, because
$\mathcal{B}_{\rm light}$ stays between about $45$ and $60\%$ although the
individual channels vary.  At every phase associated production alone gives a
bound weaker than pair production by up to $20$~GeV, and adding it raises the bound by about
$100$~GeV, almost independently of the phase.

For NO, the bound from associated production varies more with the phase
than that from pair production, although the Majorana phases enter the
associated signal only linearly.  In pair production, events in which
both $H^{\pm\pm}$ decay into $\tau$-containing final states still reach
SR3L through leptonic $\tau$ decays and partly compensate the loss in the
light-lepton channels.  In associated production only one $H^{\pm\pm}$ is
produced, and SR3L is populated mainly when it decays into light
leptons.

\subsubsection{Intermediate and quasi-degenerate spectra}
\label{sec:res-deg}

\begin{figure*}[!t]
\centering
\includegraphics[width=0.95\textwidth]{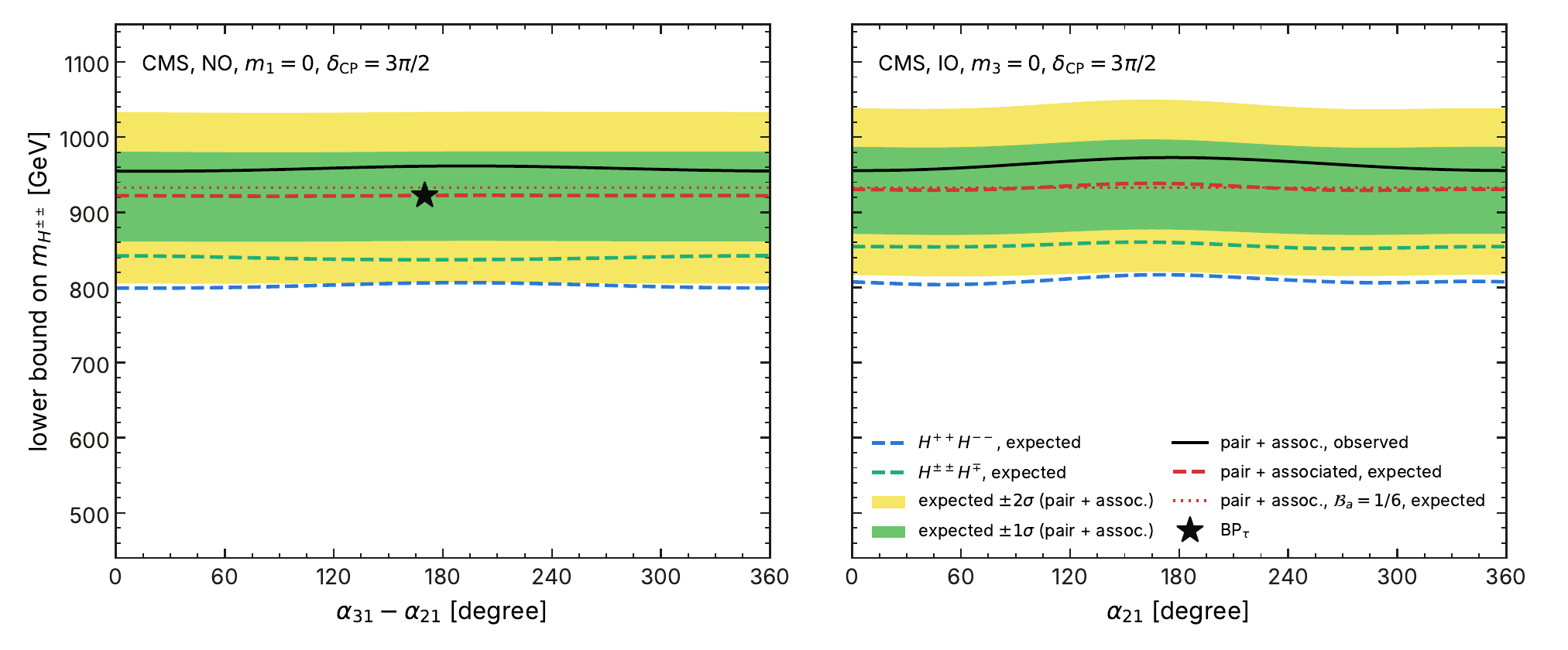}
\caption{Same as Fig.~\ref{fig:bound1d} for the CMS search (no
pseudo-experiments).}
\label{fig:cms1d}
\end{figure*}

For $m_{1(3)}\neq0$ the bounds depend on both Majorana phases.  We
compute them on a $15^\circ$ grid in $(\alpha_{21},\alpha_{31})$ for
lightest neutrino mass $0.03$ and $0.1$~eV.  Figures~\ref{fig:mapsNO} and
\ref{fig:mapsIO} show, in each row, the bounds from pair production,
associated production and their sum for normal ordering and inverted ordering, respectively.  It can be seen clearly from the figures that the pattern in the phase plane
follows that of $\mathcal{B}_{\rm light}$ (Fig.~\ref{fig:brmaps}).  The dependence on the phases is largest for NO
with $m_1=0.03$~eV, where $\mathcal{B}_{\rm light}$ reaches its smallest
values, and the bound from pair production varies between
820 and 895~GeV. The bound from associated
production shows the same pattern with a larger range, and adding it to
pair production raises the bound by 90--105~GeV.

\subsubsection{Role of the light-lepton branching fraction}
\label{sec:res-light}

Since the ATLAS signal regions use light leptons only, the bounds are
expected to be controlled mainly by $\mathcal{B}_{\rm light}$.
Figure~\ref{fig:corr} shows the bounds against $\mathcal{B}_{\rm light}$
for all the phase points that are considered in Secs.~\ref{sec:res-hier} and
\ref{sec:res-deg}. It can be seen clearly that, with an increase in $\mathcal{B}_{\rm light}$, the expected lower limit on the mass increases and vice versa for pair production, associated production and their sum.
However, $\mathcal{B}_{\rm light}$ alone does not fix the bound. At the
same $\mathcal{B}_{\rm light}$ the bound from pair production can differ by up to about
$30$~GeV between spectra, since it also depends on how
$1-\mathcal{B}_{\rm light}$ is shared among $e\tau$, $\mu\tau$ and
$\tau\tau$ (Sec.~\ref{sec:res-hier}), and the bound from associated
production depends in addition on the $\mathcal{C}_k$.

\subsubsection{Benchmark points and summary}
\label{sec:res-summary}

Table~\ref{tab:atlasbp} gives the bounds at the two benchmark points of
Sec.~\ref{sec:bp}.  BP$_\tau$ is close to the weakest and BP$_\ell$ close
to the strongest bound found for all three signals, and between the two
the bound changes by $120$--$150$~GeV.  Table~\ref{tab:summaryall} collects
the ranges of the bounds over the Majorana phases.  For pair production,
the bound ranges from 800 to 920~GeV and is
weakest for NO with small $m_1$, where the $\tau$-containing modes
dominate.  For pair plus associated production, the full prediction of
the minimal Type-II seesaw, the bound ranges from 895 to
1025~GeV.

\section{Bounds from the CMS multilepton search}
\label{sec:cms}

\begin{figure*}[!t]
\centering
\includegraphics[width=\textwidth]{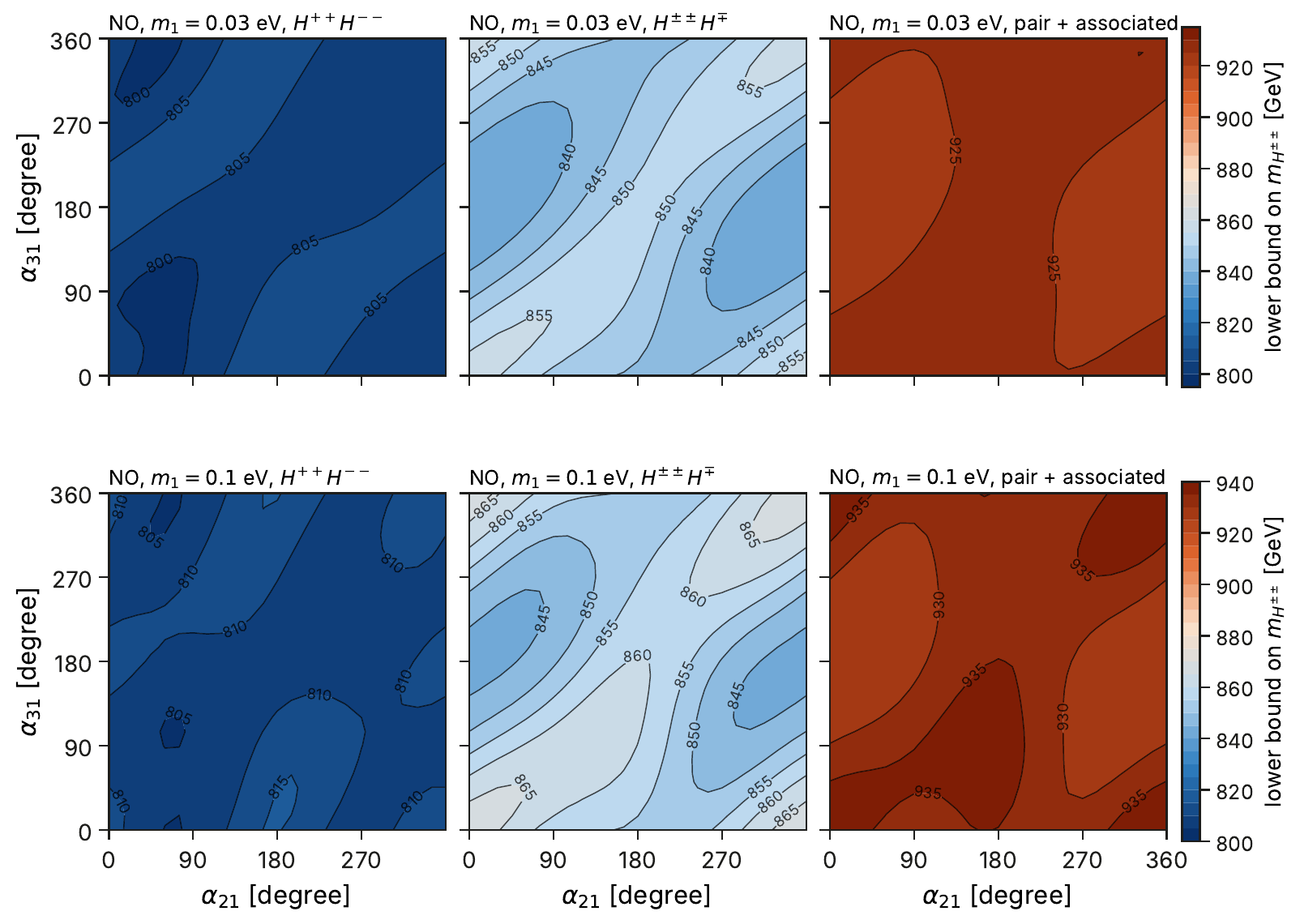}
\caption{Expected $95\%$~CL lower bound on $m_{H^{\pm\pm}}$ (in GeV)
from the CMS search in the $(\alpha_{21},\alpha_{31})$ plane for NO with
$m_1=0.03$~eV (top) and $m_1=0.1$~eV (bottom), $\delta_{\rm CP}=3\pi/2$,
$\Delta m=0$: pair production (left), associated production (middle) and
their sum (right).  The colour scale is common to the three panels of a
row; the contours are spaced by $5$~GeV.}
\label{fig:cmsmapsNO}
\end{figure*}

The CMS search with $138~{\rm fb}^{-1}$~\cite{CMS:2022multilep} selects
events with at least three charged leptons, counting electrons, muons and
hadronically decaying $\tau$ leptons ($\tau_h$), and classifies them into
seven channels by the numbers of light leptons and $\tau_h$: 3L, 2L1T,
1L2T, 4L, 3L1T, 2L2T and 1L3T.\footnote{The naming convention for the channels is as follows: for exactly 3 light leptons and no $\tau_h$ it is 3L, if exactly 2 light leptons and exactly 1 $\tau_h$ then 2L1T, if exactly 1 light lepton and exactly 2 $\tau_h$ then 1L2T, if $\ge$ 4 light leptons and any number of $\tau_h$ then 4L, if exactly 3 light leptons and $\ge 1 \tau_h$ then 3L1T, if exactly 2 light leptons and $\ge 2 \tau_h$ then 2L2T and if exactly 1 light lepton and $\ge 3 \tau_h$ then 1L3T.} The events are further divided into $43$ categories according to
the number of opposite-sign same-flavour lepton pairs and the invariant
masses of these pairs relative to the $Z$-boson mass, and each category
is binned in $L_T+p_T^{\rm miss}$, the scalar sum of the transverse momenta
of the leptons and of the missing transverse momentum, in bins of
$200$~GeV.  For the combined 2016--2018 data set, HEPData provides the
observed number of events and the post-fit background with its total
uncertainty in the resulting $156$ bins~\cite{CMS:2022hepdata}, which we
use in the likelihood of Eq.~\eqref{eq:likelihood}.  The search and its
reinterpretation are described in more detail in Appendix~\ref{app:cms}.

Unlike the ATLAS search, the CMS search uses $\tau_h$, and its channels
with one or more $\tau_h$ collect a large part of the signal from the
$\tau$-containing decays of $H^{\pm\pm}$ and $H^\pm$. This is an advantage for the CMS search compared to the ATLAS search.  On the other hand,
the backgrounds are larger, and the $L_T+p_T^{\rm miss}$ bins are less
specific to a same-charge resonance than the invariant mass of the
same-charge lepton pair used by ATLAS.  As a check of our statistical
model, the Type-III seesaw signal of the search gives upper limits on its
cross-section that agree with the corresponding CMS limits to within
about $1\%$ (Appendix~\ref{app:cms}); we have also checked that, in the bins that determine the limit, our own simulation of this signal agrees with the CMS simulation within a few percent.  
\subsection{Democratic benchmark}
\label{sec:cms-bench}

\begin{figure*}[tbp]
\centering
\includegraphics[width=\textwidth]{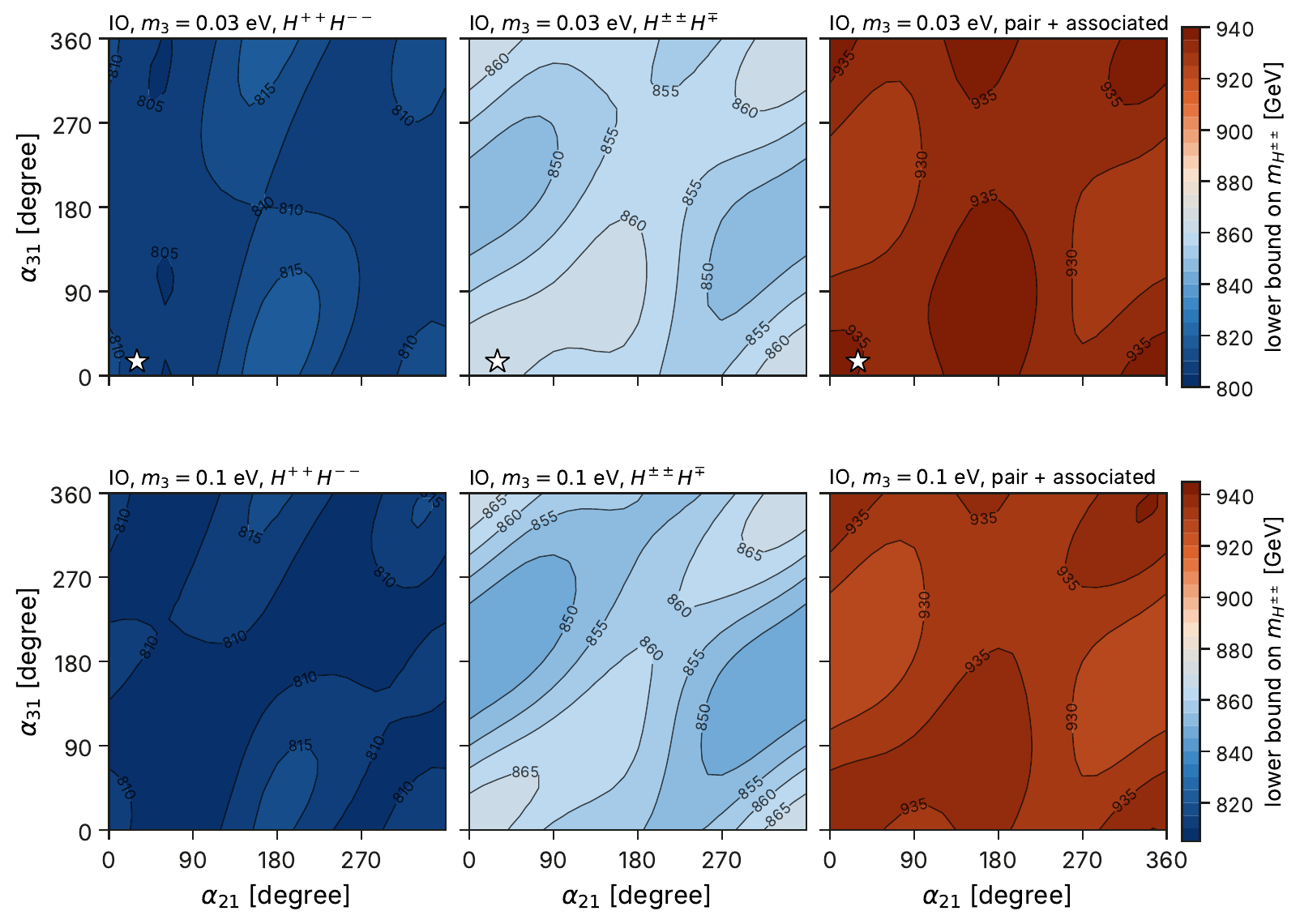}
\caption{Same as Fig.~\ref{fig:cmsmapsNO} for IO with $m_3=0.03$~eV (top)
and $m_3=0.1$~eV (bottom).  The star marks BP$_\ell$.}
\label{fig:cmsmapsIO}
\end{figure*}

\begin{figure*}[tbp]
\centering
\includegraphics[width=\textwidth]{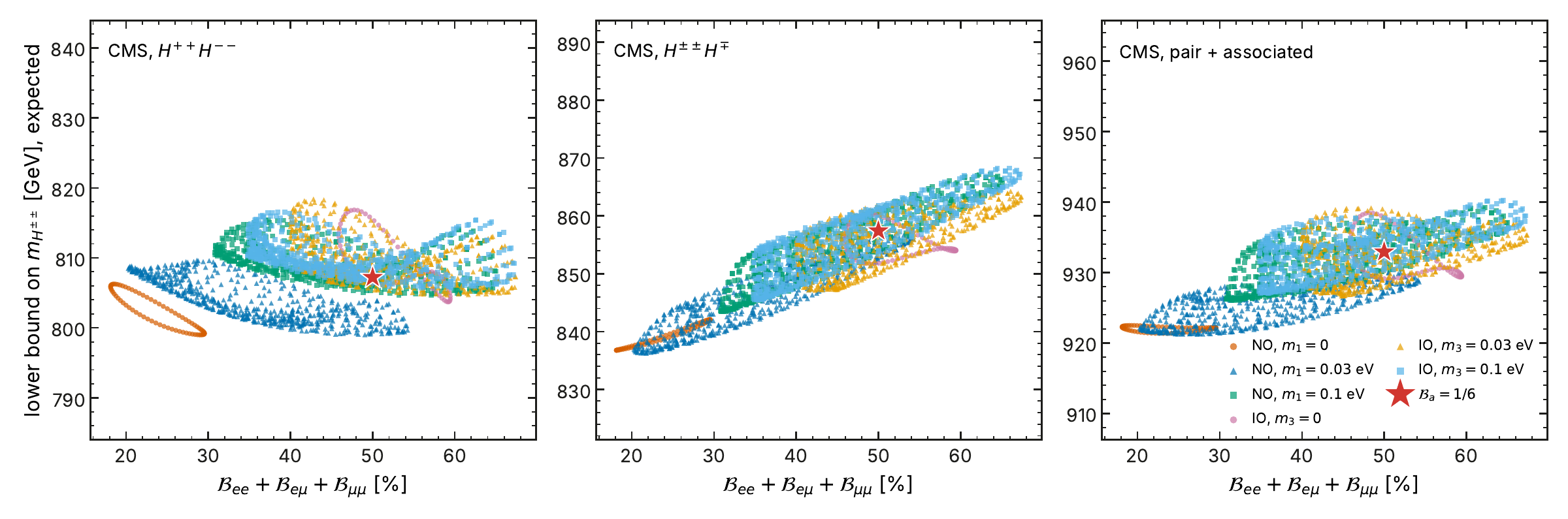}
\caption{Expected lower bound on $m_{H^{\pm\pm}}$ from the CMS
search versus $\mathcal{B}_{ee}+\mathcal{B}_{e\mu}+\mathcal{B}_{\mu\mu}$
for all the phase points of Figs.~\ref{fig:cms1d}--\ref{fig:cmsmapsIO}:
pair production (left), associated production (middle) and their sum
(right).  The star marks the democratic benchmark.  Note the different
vertical scales.}
\label{fig:cmscorr}
\end{figure*}

Figure~\ref{fig:cmsbench} shows the CMS limits for $\mathcal{B}_a=1/6$
and $\mathcal{C}_k=1/3$.  The expected bound is about 805~GeV for
pair production,
855~GeV for associated production and about 935~GeV
for their sum; the
corresponding observed bounds are about 850, 875 and 965~GeV.  For democratic branching ratios, CMS is thus
less sensitive than ATLAS, by about $90$~GeV for pair production and
$65$~GeV for the sum.  Compared with ATLAS results, associated production matters more for CMS than for ATLAS, because adding it to pair production raises the bound by about $125$~GeV.
The observed bounds are stronger than the expected ones because in the
most sensitive bins the observed counts lie at or below the background.

\subsection{Dependence on the neutrino parameters}
\label{sec:cms-real}

Figure~\ref{fig:cms1d} shows the CMS bounds for the hierarchical
spectra.  Unlike the ATLAS bounds, they depend very little on the
Majorana phase.  The reason is that the events lost by the light-lepton channels
when the $\tau$-containing modes grow are recovered in the channels with
$\tau_h$, so that the total signal in the search stays almost constant.

For $m_{1(3)}=0.03$ and $0.1$~eV, the CMS bounds are given in Figs.~\ref{fig:cmsmapsNO} and
\ref{fig:cmsmapsIO}. The lower bounds on the mass vary by at most $25$~GeV over the
Majorana phases.  Figure~\ref{fig:cmscorr} shows the bounds against
$\mathcal{B}_{\rm light}$ for all the phase points. The lower limit on the mass of the doubly charged scalar exhibits a comparatively smaller variation in the CMS search than in the ATLAS search. For pair production, the CMS bound is essentially uncorrelated with $\mathcal{B}_{\rm light}$ as it remains mostly flat. For associated production, it increases mildly with $\mathcal{B}_{\rm light}$ as its
signal populates only 3L, 2L1T and 1L2T, and the loss in 3L is not fully
recovered in the other two channels.  For the sum, the bound stays within
920--940~GeV.
Table~\ref{tab:summaryall} summarises the CMS bounds.

\section{Combination of the ATLAS and CMS searches}
\label{sec:comb}

\begin{figure}[t]
\centering
\includegraphics[width=\columnwidth]{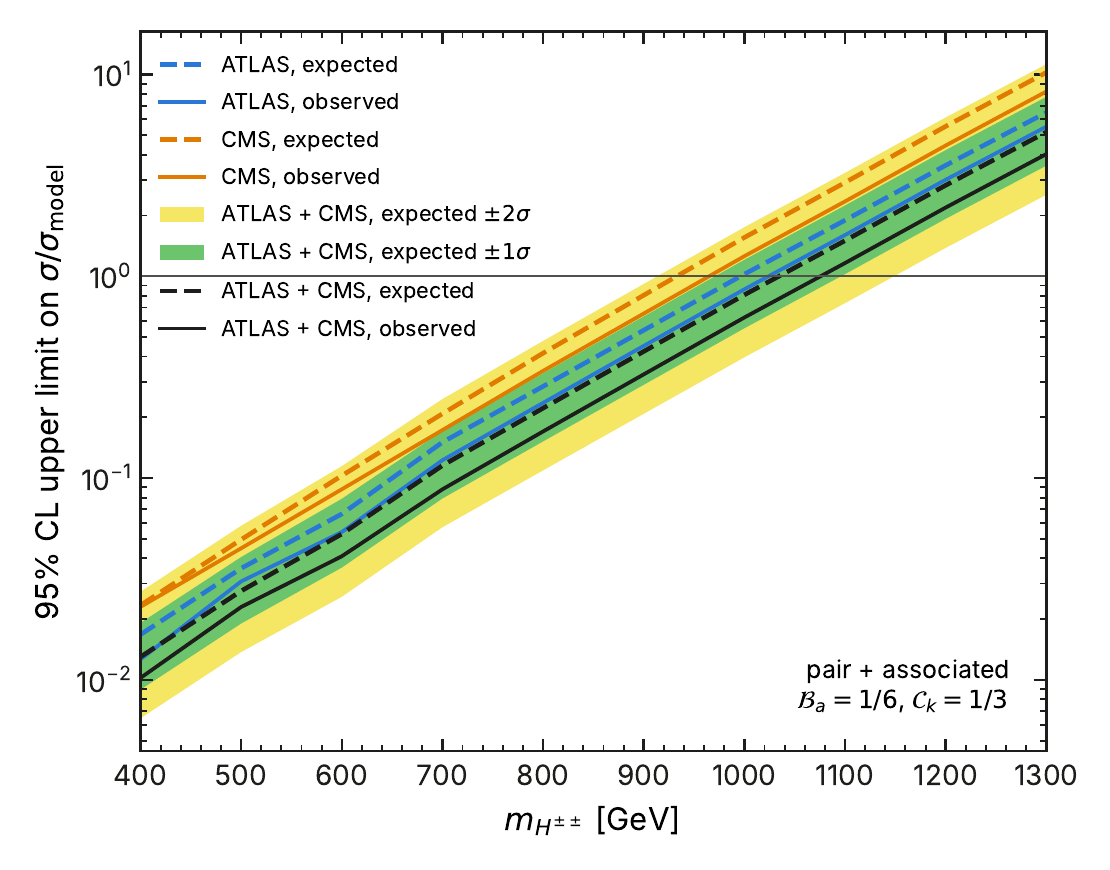}
\caption{Democratic benchmark, pair plus associated production: expected
(dashed) and observed (solid) $95\%$~CL upper limits on
$\sigma/\sigma_{\rm model}$ for ATLAS (blue), CMS (orange) and their
combination (black, with the $\pm1\sigma$ and $\pm2\sigma$ bands of the
expected limit).}
\label{fig:combbench}
\end{figure}

The two searches analyse data recorded by different experiments, so that
their observed counts are mutually exclusive and statistically independent, and we combine them
by taking the product of the two likelihoods of
Eq.~\eqref{eq:likelihood}, with a common signal strength in the $14$ ATLAS
and $156$ CMS bins.  The signal in both experiments is computed with the
same cross-sections and branching ratios.  Possible correlations between
the systematic uncertainties of the backgrounds of the two experiments
are neglected.  We discuss mainly the expected bounds for the benchmarks in Table~\ref{tab:bpall} and for the six spectra considered in Table~\ref{tab:summaryall}.

\subsection{Benchmarks}
\label{sec:comb-bench}

\begin{figure*}[tbp]
\centering
\includegraphics[width=0.95\textwidth]{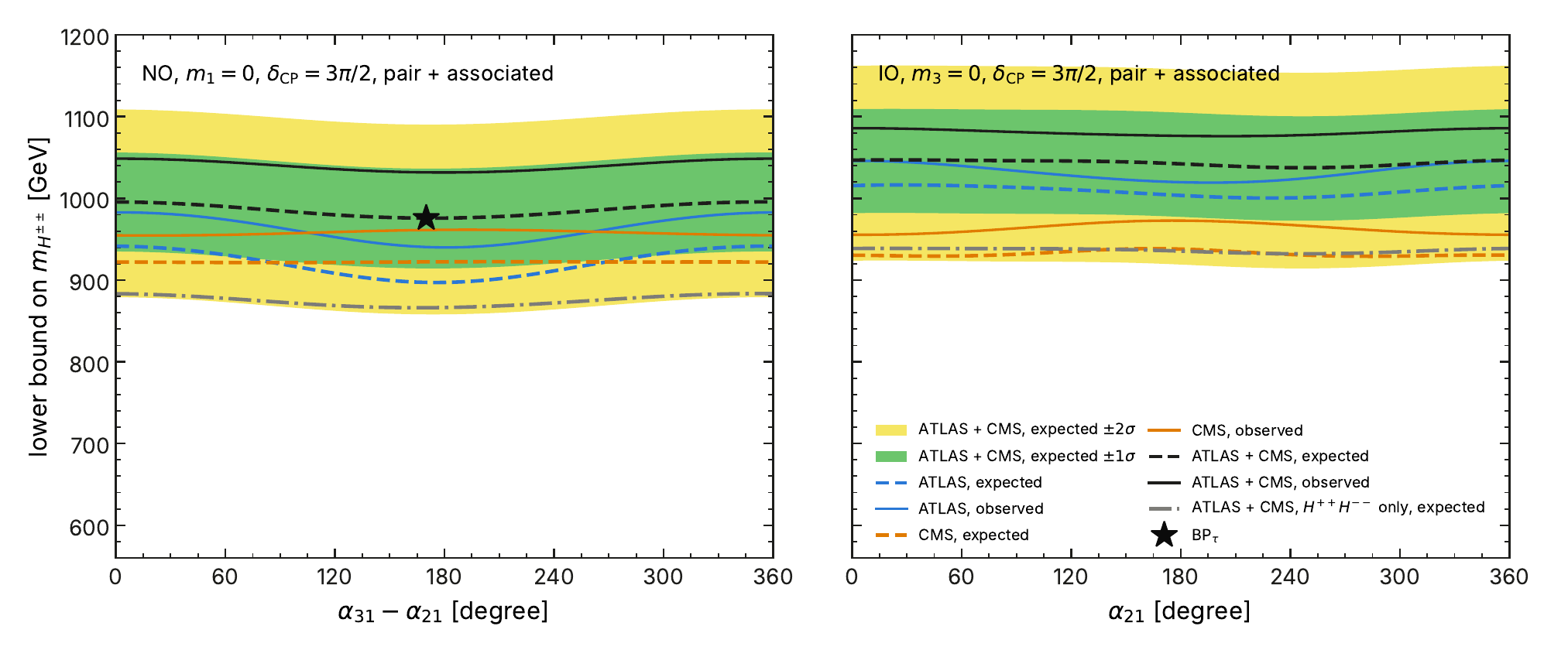}
\caption{Expected $95\%$~CL lower bound on $m_{H^{\pm\pm}}$ from pair plus
associated production for NO with $m_1=0$ (left) and IO with $m_3=0$
(right), $\delta_{\rm CP}=3\pi/2$, $\Delta m=0$: expected (dashed) and
observed (solid) bounds from ATLAS (blue), CMS (orange) and their
combination (black, with the $\pm1\sigma$ and $\pm2\sigma$ bands of the
expected bound).  Grey dash-dotted: expected combined bound for pair
production alone.  The star marks BP$_\tau$.}
\label{fig:comb1d}
\end{figure*}

\begin{table}[t]
\centering

\begin{tabular}{lccc}
mode & ATLAS & CMS & ATLAS + CMS\\
\hline
$ee$ & 990 (1030) & 865 (865) & 1010 (1055) \\
$e\mu$ & 995 (1035) & 910 (910) & 1025 (1065) \\
$\mu\mu$ & 995 (1040) & 940 (945) & 1040 (1080) \\
$e\tau$ & 725 (755) & 790 (845) & 825 (890) \\
$\mu\tau$ & 735 (775) & 840 (900) & 865 (940) \\
$\tau\tau$ & $<400$ ($<400$) & 695 (700) & 695 (705) \\
\end{tabular}
\caption{$H^{++}H^{--}$ pair production with $100\%$ branching ratio into
one flavour mode: expected (observed) $95\%$~CL lower bounds on
$m_{H^{\pm\pm}}$ (in GeV).}
\label{tab:single}
\end{table}

\begin{figure*}[tbp]
\centering
\includegraphics[width=\textwidth]{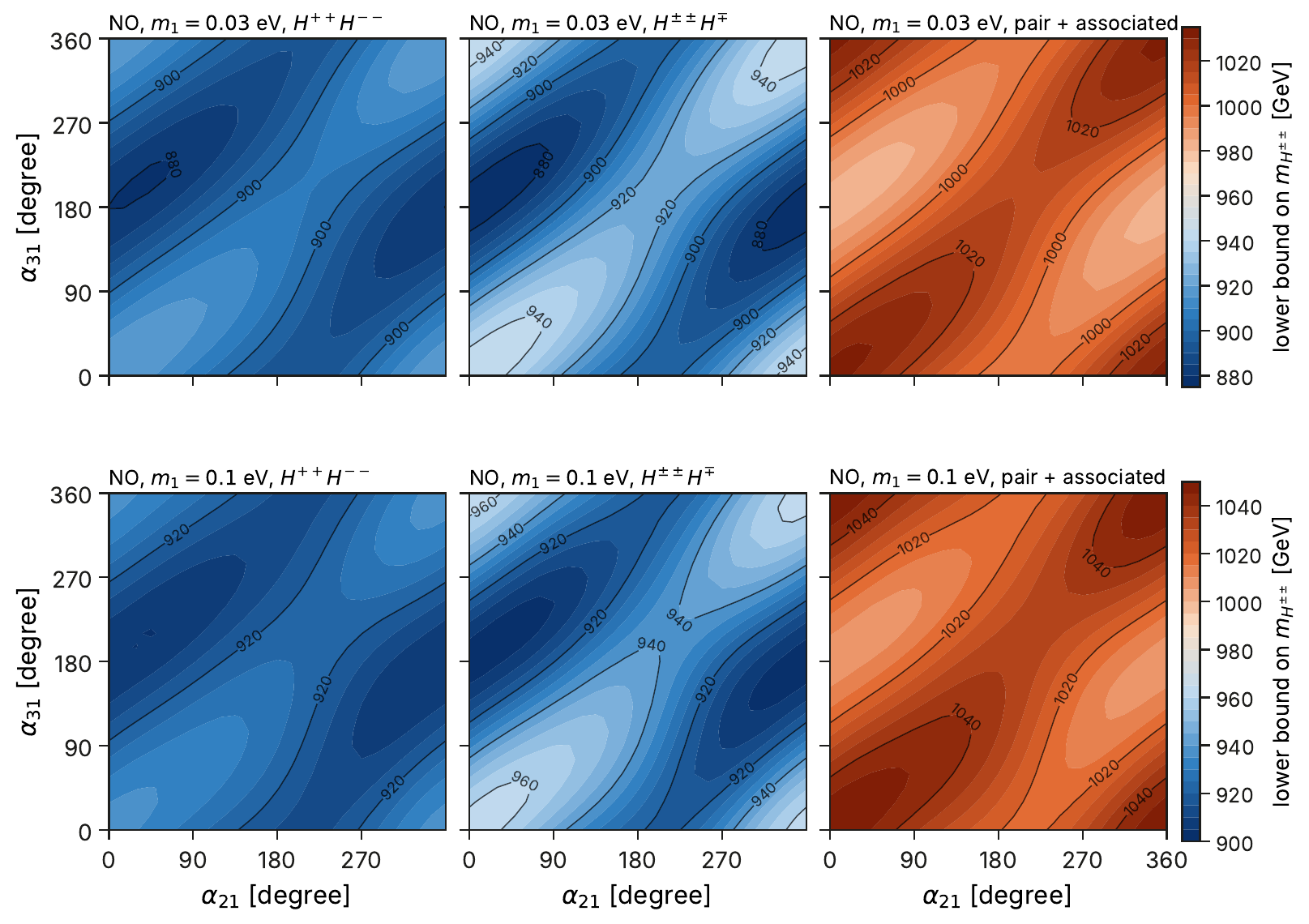}
\caption{Expected $95\%$~CL lower bound on $m_{H^{\pm\pm}}$ (in GeV)
from the combination of the ATLAS and CMS searches in the
$(\alpha_{21},\alpha_{31})$ plane for NO with $m_1=0.03$~eV (top) and
$m_1=0.1$~eV (bottom), $\delta_{\rm CP}=3\pi/2$, $\Delta m=0$: pair
production (left), associated production (middle) and their sum (right).
The colour scale is common to the three panels of a row; the contours are
spaced by $20$~GeV.}
\label{fig:combmapsNO}
\end{figure*}

For the democratic benchmark, the combination gives expected bounds of
925~GeV for pair production, 940~GeV for
associated production and 1035~GeV for their sum ($\pm1\sigma$
band 970--1095~GeV).  For pair plus
associated production, the combined bound is 40~GeV above the
ATLAS bound and 100~GeV above the CMS bound
(Fig.~\ref{fig:combbench}).  The observed combined bounds are
980, 960 and 1075~GeV.

The flavour dependence of the two searches is best seen for pair
production with a $100\%$ branching ratio into a single mode, and the results are given in 
Table~\ref{tab:single}.  ATLAS is more sensitive in the light-lepton
modes, but its sensitivity drops considerably for $e\tau$ and $\mu\tau$,
and it gives no bound above $400$~GeV for $\tau\tau$.  The CMS bound
depends much less on the flavour: its expected value is $865$--$940$~GeV for the light-lepton modes and
remains at $790$~GeV for $e\tau$, $840$~GeV for $\mu\tau$ and $695$~GeV for
$\tau\tau$, because the search also selects hadronically decaying $\tau$
leptons.  In the modes with one $\tau$ lepton the CMS bound is thus $65$--$105$~GeV
above the ATLAS one, and for $\tau\tau$ only CMS gives a bound.

\begin{table*}[tbp]
\centering
\scriptsize                          
\setlength{\tabcolsep}{4pt}

\begin{tabular}{llccc}
 & & $H^{++}H^{--}$ & $H^{\pm\pm}H^\mp$ & pair + associated\\
\hline
$\mathcal{B}_a=1/6$ & ATLAS & 900 [830--965] (935) & 895 [825--960] (900) & 995 [930--1060] (1025)\\
 & CMS & 805 [750--865] (850) & 855 [800--915] (875) & 935 [875--990] (965)\\
 & ATLAS + CMS & 925 [865--985] (980) & 940 [880--1000] (960) & 1035 [970--1095] (1075)\\
\hline
BP$_\tau$ & ATLAS & 800 [730--865] (845) & 780 [710--845] (815) & 895 [830--960] (940)\\
 & CMS & 805 [750--865] (860) & 835 [775--895] (855) & 920 [860--980] (960)\\
 & ATLAS + CMS & 865 [805--925] (935) & 880 [815--935] (915) & 975 [915--1035] (1030)\\
\hline
BP$_\ell$ & ATLAS & 920 [855--985] (960) & 930 [865--995] (940) & 1025 [955--1090] (1055)\\
 & CMS & 805 [750--865] (840) & 865 [805--920] (875) & 935 [875--990] (960)\\
 & ATLAS + CMS & 940 [880--1005] (990) & 965 [905--1025] (980) & 1055 [990--1115] (1090)\\
\end{tabular}
\caption{Expected $95\%$~CL lower bounds on $m_{H^{\pm\pm}}$ (in GeV)
for the democratic benchmark and the two benchmark points of
Table~\ref{tab:bp}, with the $\pm1\sigma$ band in brackets, and observed
bounds in parentheses.}
\label{tab:bpall}
\end{table*}

The bounds for the democratic benchmark and the other two benchmark points of Sec.~\ref{sec:bp} are collected in
Table~\ref{tab:bpall}, for ATLAS and CMS separately and also when both the searches are combined.  For the  BP$_\tau$ benchmark, CMS gives the stronger bound for all three signal models, and for the BP$_\ell$ benchmark ATLAS is stronger. Between
the two points, the ATLAS bound from pair production changes by $120$~GeV, the CMS bound remains almost the same, and the combined bound changes by $75$~GeV.

\subsection{Dependence on the neutrino parameters}
\label{sec:comb-real}

\begin{figure*}[tbp]
\centering
\includegraphics[width=\textwidth]{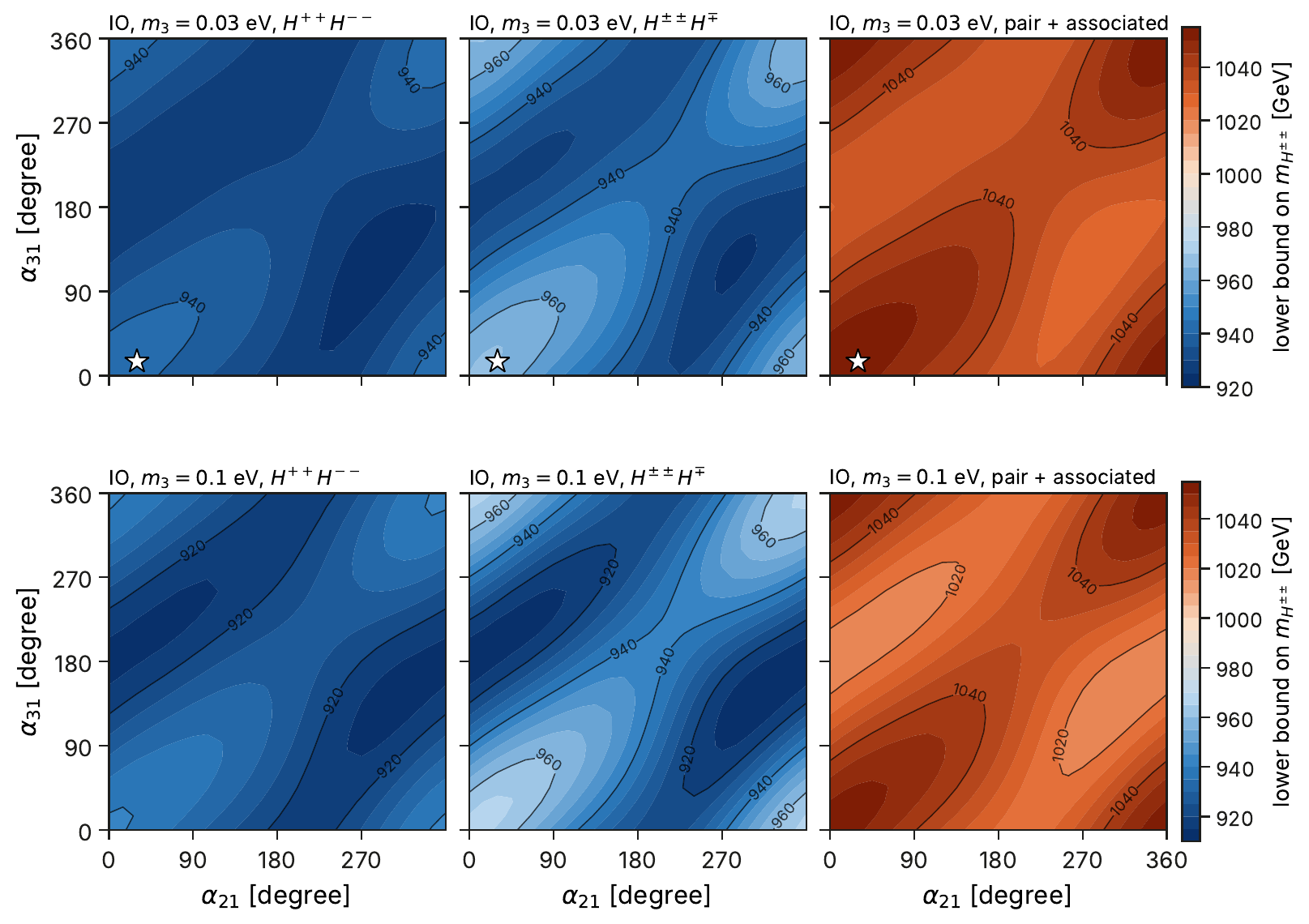}
\caption{Same as Fig.~\ref{fig:combmapsNO} for IO with $m_3=0.03$~eV (top)
and $m_3=0.1$~eV (bottom).  The star marks BP$_\ell$.}
\label{fig:combmapsIO}
\end{figure*}

\begin{figure*}[tbp]
\centering
\includegraphics[width=\textwidth]{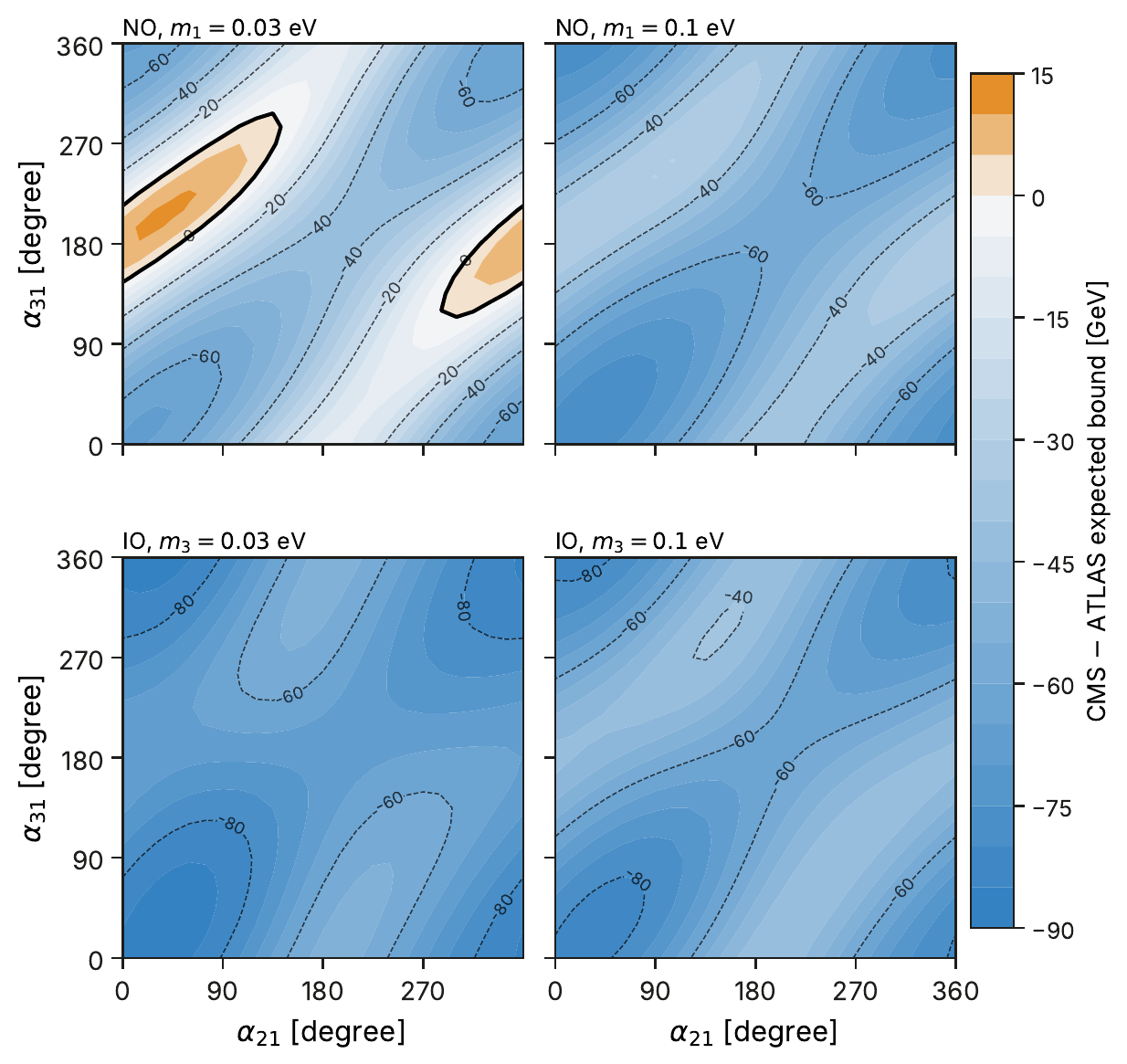}
\caption{Difference between the CMS and ATLAS expected bounds (in
GeV) from pair plus associated production in the
$(\alpha_{21},\alpha_{31})$ plane, for NO (top) and IO (bottom) with
lightest neutrino mass $0.03$~eV (left) and $0.1$~eV (right), $\delta_{\rm CP}=3\pi/2$.  The black
solid line shows equal bounds.}
\label{fig:combdiff}
\end{figure*}

Figure~\ref{fig:comb1d} compares the ATLAS, CMS and combined bounds from
pair plus associated production for $m_1=0$ and $m_3=0$.  For NO the
ATLAS bound is the stronger one where $\mathcal{B}_{\rm light}$ is
largest, near $\alpha_{31}-\alpha_{21}=0$, and the CMS bound is stronger
for $\alpha_{31}-\alpha_{21}$ between $90^\circ$ and $265^\circ$.  The
combined bound varies between roughly 975 and
$995$~GeV; its dependence on the phase is half that of the
ATLAS bound, and it exceeds the stronger of the two individual bounds by more than $50$~GeV.  For IO, ATLAS is stronger at every phase, and the
combination gives 1035--1045~GeV.  Without
associated production, the combined bounds would be lower by about $110$~GeV.  The observed combined bound is 1030--1050~GeV
for NO and 1075--1085~GeV for IO.

\begin{figure*}[tbp]
\centering
\includegraphics[width=0.95\textwidth]{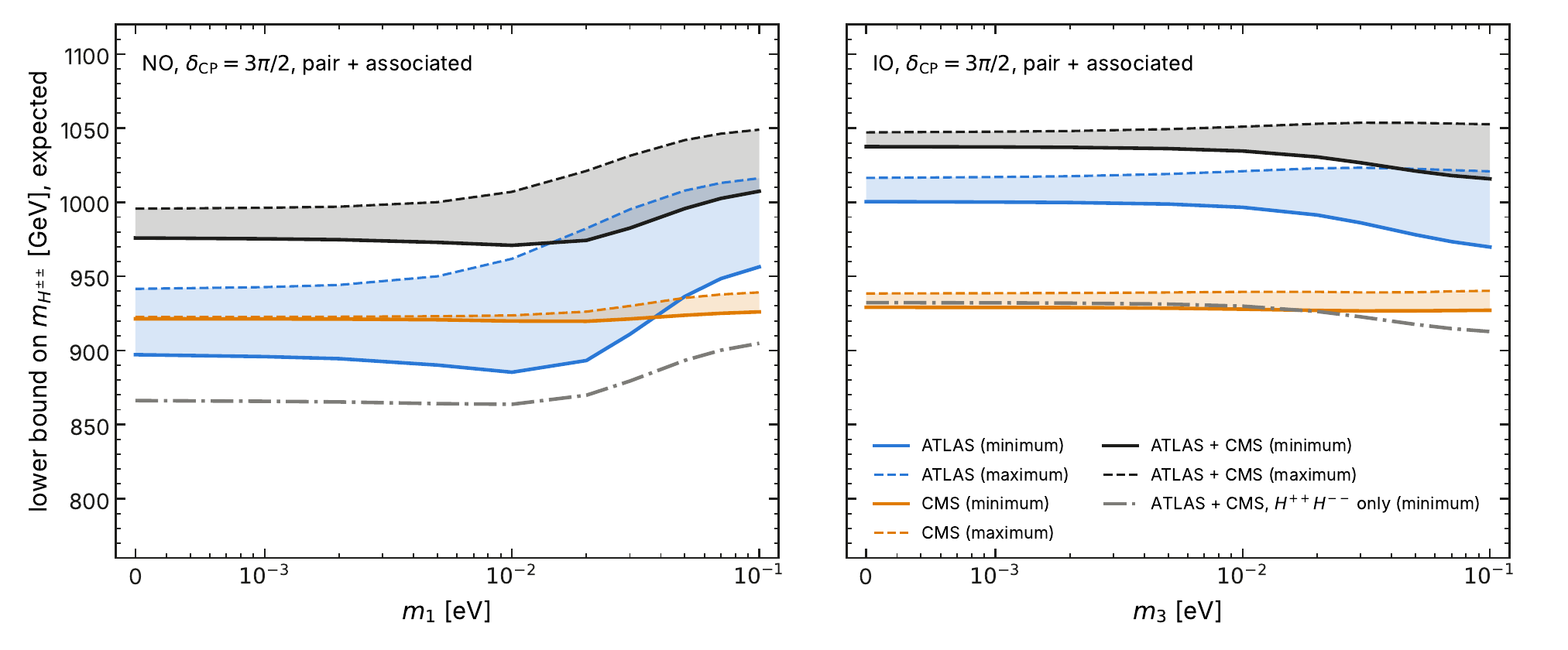}
\caption{Range of the expected $95\%$~CL lower bound on
$m_{H^{\pm\pm}}$ from pair plus associated production over the Majorana
phases as a function of the lightest neutrino mass, for NO (left) and IO
(right), $\delta_{\rm CP}=3\pi/2$: ATLAS (blue), CMS (orange) and ATLAS +
CMS (black).  Solid lines: minimum; dashed lines: maximum over the phases.
Grey dash-dotted: minimum of the combination for pair production alone.
The leftmost point corresponds to $m_{1(3)}=0$.}
\label{fig:envelope}
\end{figure*}

The combined bounds for $m_{1(3)}=0.03$ and $0.1$~eV are shown in
Figs.~\ref{fig:combmapsNO} and \ref{fig:combmapsIO}. The difference between the CMS and ATLAS bounds is shown in Fig.~\ref{fig:combdiff}.  ATLAS is
stronger almost everywhere; CMS is stronger only for NO with
$m_1=0.03$~eV, in the regions where $\mathcal{B}_{\rm light}$ is
smallest.  The combined bound therefore follows the pattern of the ATLAS bound, with a smaller range, and exceeds the stronger of the two individual bounds by roughly $30$--$65$~GeV everywhere on the grid.

\begin{figure*}[tbp]
\centering
\includegraphics[width=0.6\textwidth]{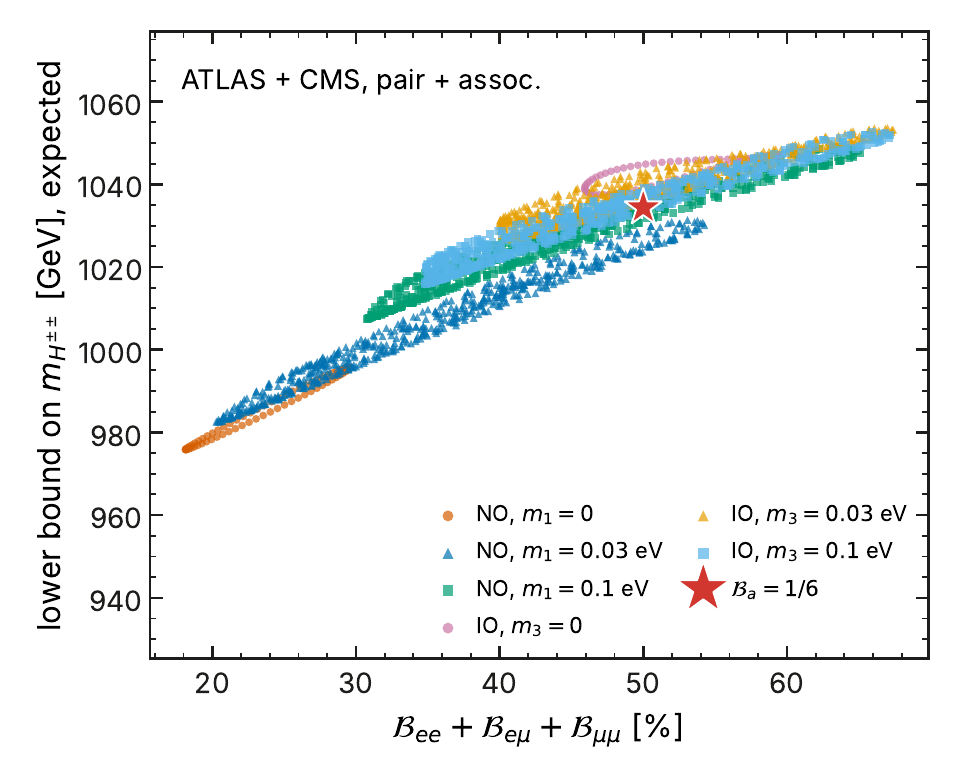}
\caption{Expected lower bound on $m_{H^{\pm\pm}}$ from pair plus
associated production versus
$\mathcal{B}_{ee}+\mathcal{B}_{e\mu}+\mathcal{B}_{\mu\mu}$ for all the phase
points of Figs.~\ref{fig:comb1d}--\ref{fig:combmapsIO}, for the combination of the ATLAS and CMS searches.  The star marks the democratic benchmark. The corresponding bounds of the two searches are shown in the right panels of
Figs.~\ref{fig:corr} and~\ref{fig:cmscorr}.}
\label{fig:combcorr}
\end{figure*}

Figure~\ref{fig:combcorr} shows the combined bound from pair plus associated
production against $\mathcal{B}_{\rm light}$ for all the phase points of
Figs.~\ref{fig:comb1d}--\ref{fig:combmapsIO}; the corresponding bounds of the
two searches are shown in the right panels of Figs.~\ref{fig:corr} and~\ref{fig:cmscorr}.  The ATLAS bound grows
steeply with $\mathcal{B}_{\rm light}$, while the CMS bound is almost
flat.  The gain of the combination with respect to ATLAS alone is
therefore largest where $\mathcal{B}_{\rm light}$ is small, $60$--$80$~GeV
for $\mathcal{B}_{\rm light}<25\%$, against $30$--$35$~GeV for
$\mathcal{B}_{\rm light}>60\%$; the combination raises mostly the weakest ATLAS bounds.

\begin{figure*}[tbp]
\centering
\includegraphics[width=0.85\textwidth]{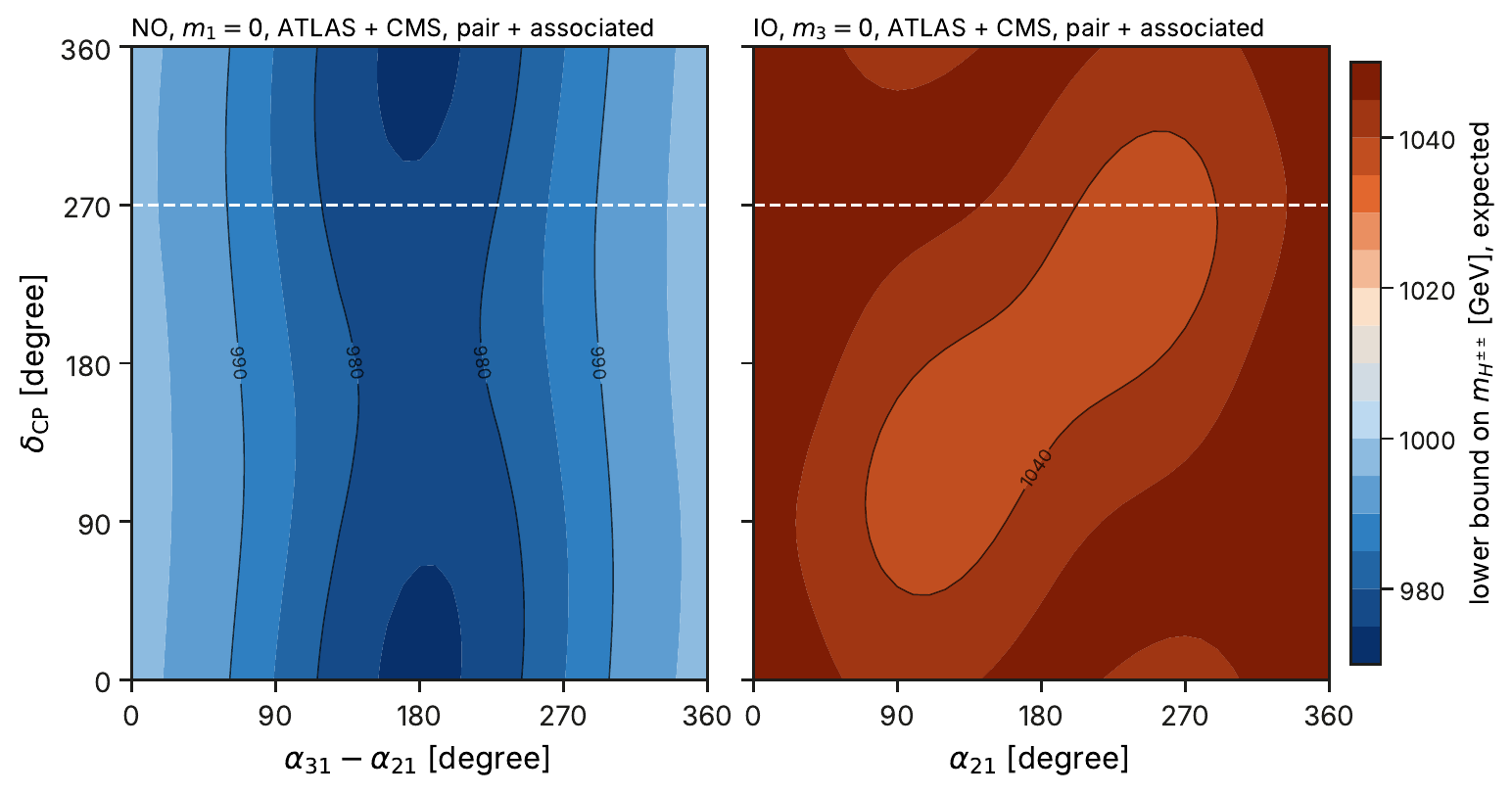}
\caption{ATLAS + CMS: expected $95\%$~CL lower bound on
$m_{H^{\pm\pm}}$ (in GeV) from pair plus associated production as a
function of $\delta_{\rm CP}$ and of the physical Majorana phase, for NO
with $m_1=0$ (left) and IO with $m_3=0$ (right).  Dashed line:
$\delta_{\rm CP}=3\pi/2$.}
\label{fig:deltacp}
\end{figure*}

So far the lightest neutrino mass has taken three values and
$\delta_{\rm CP}=3\pi/2$.  To obtain bounds that hold for all values of the
unknown neutrino parameters, we have computed the minimum and the maximum
of the bound over the Majorana phases, on a $15^\circ$ grid, for ten
values of the lightest neutrino mass between $0$ and $0.1$~eV, as shown in  Fig.~\ref{fig:envelope}.  For NO the combined bound from pair plus
associated production is lowest, about 970~GeV, at
$m_1=0.01$~eV, and its minimum increases for larger $m_1$,
where $\mathcal{B}_{\rm light}$ cannot be small.  For IO the combined
bound stays above 1015~GeV.  For ATLAS alone the minimum
is $885$~GeV, and for ATLAS with pair production alone it
falls to $790$~GeV.  Figure~\ref{fig:deltacp} shows the combined bound
for $m_{1(3)}=0$ as a function of $\delta_{\rm CP}$ and of the Majorana
phase, on a $10^\circ$ grid.  It depends only mildly on $\delta_{\rm CP}$,
and its minimum over the plane, $975$~GeV for NO, is
close to the minimum at $\delta_{\rm CP}=3\pi/2$.

Table~\ref{tab:summaryall} collects the expected bounds for
the six spectra considered.  Including the other values of the lightest
neutrino mass of Fig.~\ref{fig:envelope} and the dependence on
$\delta_{\rm CP}$ of Fig.~\ref{fig:deltacp}, for the minimal Type-II seesaw
with a degenerate triplet in the leptonic regime the combination of the
two searches, with pair and associated production, gives an expected lower bound of about 970~GeV
for both mass orderings, lightest neutrino mass between $0$ and $0.1$~eV
and all Majorana phases at $\delta_{\rm CP}=3\pi/2$, and for all
$\delta_{\rm CP}$ at $m_{1(3)}=0$.  This minimum is reached for NO with
$m_1=0.01$~eV.

\begin{table*}[tbp]
\centering
\scriptsize                          
\setlength{\tabcolsep}{3.5pt}

\begin{tabular}{lccccccccc}
 & \multicolumn{3}{c}{$H^{++}H^{--}$} & \multicolumn{3}{c}{$H^{\pm\pm}H^{\mp}$} & \multicolumn{3}{c}{pair + associated}\\
 & ATLAS & CMS & both & ATLAS & CMS & both & ATLAS & CMS & both\\
\hline
NO, $m_{1}=0$ & 800--840 & 800--805 & 865--885 & 780--840 & 835--840 & 880--905 & 895--940 & 920 & 975--995 \\
NO, $m_{1}=0.03$~eV & 820--895 & 800--810 & 880--920 & 775--905 & 835--855 & 875--945 & 910--995 & 920--930 & 985--1030 \\
NO, $m_{1}=0.1$~eV & 865--915 & 805--815 & 905--935 & 830--925 & 845--865 & 900--965 & 955--1015 & 925--940 & 1005--1050 \\
IO, $m_{3}=0$ & 905--915 & 805--815 & 930--940 & 890--915 & 850--860 & 940--955 & 1000--1015 & 930--940 & 1035--1045 \\
IO, $m_{3}=0.03$~eV & 890--920 & 805--820 & 925--945 & 870--930 & 845--865 & 925--965 & 985--1025 & 925--940 & 1025--1055 \\
IO, $m_{3}=0.1$~eV & 880--915 & 805--815 & 915--940 & 845--930 & 845--870 & 910--965 & 970--1020 & 925--940 & 1015--1055 \\

\end{tabular}
\caption{Ranges of the expected
$95\%$~CL lower bounds on $m_{H^{\pm\pm}}$ (in GeV) over the Majorana
phases from ATLAS, CMS and their combination, for $\delta_{\rm CP}=3\pi/2$
and $\Delta m=0$.
}
\label{tab:summaryall}
\end{table*}

\section{Summary and conclusions}
\label{sec:summary}

In the minimal Type-II seesaw model with a small triplet vacuum
expectation value, the doubly charged scalar decays into same-sign lepton
pairs, and the flavour composition of these decays is fixed by the
neutrino mass matrix.  The ATLAS multilepton search with the full Run-2
data set, on the other hand, is interpreted with equal branching ratios
into the six flavour combinations and with pair production only, and the
CMS multilepton search is not interpreted for doubly charged scalars at
all.  We have reinterpreted the
ATLAS ($139~{\rm fb}^{-1}$) and CMS ($138~{\rm fb}^{-1}$) multilepton
searches with branching ratios of $H^{\pm\pm}$ and $H^\pm$ computed from
the NuFIT~6.0 oscillation parameters as functions of the lightest neutrino
mass, the mass ordering and the CP phases, and with both pair and
associated production.  All bounds refer to a degenerate triplet in the
leptonic regime.

For the democratic branching ratios used by ATLAS, our
reinterpretation of the ATLAS search gives an expected bound of
900~GeV for $H^{++}H^{--}$ pair production, weaker than the
value of about $1010$~GeV obtained from the ATLAS multilepton search~\cite{ATLAS:2022pbd}; the
difference comes from the signal yields, in particular in the four-lepton
channel~\cite{Ghosh:2026vqx}.  With the realistic
branching ratios of the model the ATLAS bound becomes a function of the
neutrino parameters.  For pair production it ranges from
800 to 920~GeV over the spectra and phases
of Sec.~\ref{sec:results}, and it is weakest for normal ordering and a
small lightest neutrino mass, where the $\tau$-containing modes dominate.
It follows closely the light-lepton branching fraction
$\mathcal{B}_{ee}+\mathcal{B}_{e\mu}+\mathcal{B}_{\mu\mu}$, but also
depends on how the remaining decays are shared among $e\tau$, $\mu\tau$
and $\tau\tau$.  Associated production, which is absent from the
ATLAS interpretation, raises the ATLAS bound by
$90$--$105$~GeV for all the points considered.  For pair plus associated
production, the ATLAS bound ranges from 895 to
1025~GeV.

The CMS search is less sensitive than the ATLAS search for democratic
branching ratios, 805 against 900~GeV for pair
production, but it depends much less on the flavour structure: since it
uses hadronically decaying $\tau$ leptons, the events that leave the
light-lepton channels when the $\tau$ modes grow are recovered in other
channels.  Over all the phase points the CMS bound from pair plus
associated production stays within 920--940~GeV,
and CMS is the more sensitive search where $\mathcal{B}_{\rm light}$ is
smallest.  The two searches are therefore complementary, and their
combination raises mostly the weakest ATLAS bounds, by up to $80$~GeV.

Combining the two searches, with pair and associated production, we
obtain an expected lower bound of about 970~GeV on
$m_{H^{\pm\pm}}$ for both mass orderings, lightest neutrino mass between
$0$ and $0.1$~eV and all Majorana phases at $\delta_{\rm CP}=3\pi/2$, and
for all $\delta_{\rm CP}$ at vanishing lightest neutrino mass.  The bound
reaches 1055~GeV where the light-lepton modes dominate, as
at the benchmark point BP$_\ell$.  For pair production alone the
corresponding lower bound is $865$~GeV. Our results show that, for
$m_{H^{\pm\pm}}$ around $1$~TeV, a reliable statement on the minimal
Type-II seesaw requires the flavour structure predicted by neutrino data,
the associated production, and searches with $\tau$ leptons.

To summarise the overall findings, apart from the updated bounds on the mass
scale of the triplet scalars in the Type-II seesaw mechanism, the following two points emerge from our analysis for future searches for these scalars.  First, the reach of a search cannot be characterised by a single
flavour-democratic benchmark.  For the same data, the ATLAS bound moves by more
than $100$~GeV across the neutrino parameters allowed by the oscillation data,
and it is weakest where the decays are dominated by $\tau$ leptons, which is the
generic situation for normal ordering with a small lightest neutrino mass.  A
search that reconstructs only light leptons is thus least sensitive in the
region towards which the cosmological bounds on the sum of the neutrino masses
point.  The CMS search keeps its sensitivity there because it selects hadronically decaying $\tau$
leptons, but its event categorisation is designed for nonresonant signals,
such as the heavy fermions of the Type-III seesaw, and does not exploit the
resonance in the same-charge lepton pair.  A dedicated search that combines the
two elements, the invariant mass of the same-charge lepton pair as the
discriminating variable and final states with hadronically decaying $\tau$
leptons, would close this gap and cover the full parameter space consistent
with the oscillation data.  Second, the associated production $pp\to H^{\pm\pm}H^\mp$, whose cross-section is larger than
that of pair production for a degenerate triplet, raises the bounds by
$90$--$130$~GeV without any change to the event selection, and should be part of
the signal model.

\section*{Acknowledgement}
KG acknowledges support from the Department of Atomic Energy (DAE), Government of India, under Project Identification No. RIO 4004.

The authors acknowledge the use of Claude Opus 5.5 by Anthropic for assistance in generating the plots and correcting parts of the manuscript. The authors have thoroughly verified these contributions and take full responsibility for the content of this article.

\appendix
\section{The ATLAS search and its reinterpretation}
\label{app:atlas}

In this appendix we summarise the event selection of the ATLAS
search~\cite{ATLAS:2022pbd} as implemented in our analysis, and give the
backgrounds, the observed counts and our signal yields in the $14$ bins
used in the likelihood.

Electron (muon) candidates are required to have $p_T>40$~GeV and
$|\eta|<2.47$ ($|\eta|<2.5$); electrons in the transition region between
the barrel and endcap calorimeters, $1.37<|\eta|<1.52$, are rejected.
Jets are reconstructed with the anti-$k_t$ algorithm~\cite{Cacciari:2008gp}
with radius parameter $R=0.4$ and are required to have $p_T>20$~GeV and
$|\eta|<2.5$.  Events with at least one $b$-tagged jet are vetoed.  The
signal regions are defined by the number of light leptons and their
charges~\cite{ATLAS:2022pbd}:
\begin{itemize}
\item SR2L ($ee$, $e\mu$, $\mu\mu$): two same-charge leptons with
$m(\ell^\pm\ell'^\pm)_{\rm lead}>300$~GeV,
$\Delta R(\ell^\pm,\ell'^\pm)_{\rm lead}<3.5$ and
$p_T(\ell^\pm\ell'^\pm)_{\rm lead}>300$~GeV, where the last quantity is
the magnitude of the vector sum of the transverse momenta of the two
leptons;
\item SR3L: three leptons with $m(\ell^\pm\ell'^\pm)_{\rm lead}>300$~GeV
and $p_T(\ell^\pm\ell'^\pm)_{\rm lead}>300$~GeV for the leading
same-charge pair;
\item SR4L: four leptons forming two same-charge pairs with zero total
charge, with $m(\ell^\pm\ell'^\pm)_{\rm lead}>300$~GeV and
$\overline{m}=(m_{\ell^+\ell'^+}+m_{\ell^-\ell'^-})/2>300$~GeV.
\end{itemize}
In SR3L and SR4L, events containing a same-flavour lepton pair with
$71.2<m(\ell\ell)<111.2$~GeV are rejected.  In SR2L and SR3L the
distribution of $m(\ell^\pm\ell'^\pm)_{\rm lead}$ is used in the fit, with
three bins in each SR2L channel and four bins in SR3L; SR4L is a single
bin.

The signal events are generated as described in Sec.~\ref{sec:signal-model}
and passed through \textsc{Delphes}~3~\cite{deFavereau:2013fsa}, and the
selection above is applied to the reconstructed objects, as in our
reanalysis of this search~\cite{Ghosh:2026vqx}, where the four-lepton signal
efficiencies are compared with those of ATLAS.  As noted in
Sec.~\ref{sec:searches}, the ATLAS four-lepton signal is not consistent
with the branching ratios assumed in the search, and we use our own
simulated signal in all the signal regions.

Table~\ref{tab:atlasbins} lists, for the $14$ bins, the post-fit
background with its uncertainty and the observed number of
events~\cite{ATLAS:2022hepdata}, together with our pair and associated
signal at $m_{H^{\pm\pm}}=1$~TeV for the democratic benchmark and the two
benchmark points.  The signal is concentrated in the highest-mass bin of
each region and in SR4L.

\begin{table*}[tbp]
\scriptsize                          
\setlength{\tabcolsep}{2.5pt}

\begin{tabular}{llcccccccc}
 & & & & \multicolumn{2}{c}{$\mathcal{B}_a=1/6$} & \multicolumn{2}{c}{BP$_\tau$} & \multicolumn{2}{c}{BP$_\ell$}\\
region & bin & observed & background & $H^{++}H^{--}$ & $H^{\pm\pm}H^\mp$ & $H^{++}H^{--}$ & $H^{\pm\pm}H^\mp$ & $H^{++}H^{--}$ & $H^{\pm\pm}H^\mp$\\
\hline
SR2L $ee$ & 299--450 & 18 & 18.94 $\pm$ 2.37 & 0.01 & 0.01 & $<0.01$ & $<0.01$ & 0.01 & 0.01 \\
 & 450--650 & 13 & 11.25 $\pm$ 1.64 & 0.01 & 0.03 & $<0.01$ & 0.01 & 0.01 & 0.03 \\
 & 650--1050 & 10 & 8.86 $\pm$ 1.69 & 0.18 & 0.40 & 0.01 & 0.02 & 0.44 & 0.80 \\
SR2L $e\mu$ & 299--450 & 19 & 20.45 $\pm$ 1.95 & 0.01 & 0.02 & 0.02 & 0.04 & 0.01 & 0.01 \\
 & 450--650 & 15 & 11.18 $\pm$ 1.16 & 0.02 & 0.05 & 0.04 & 0.09 & 0.01 & 0.02 \\
 & 650--1050 & 7 & 4.89 $\pm$ 0.63 & 0.20 & 0.44 & 0.09 & 0.19 & 0.11 & 0.21 \\
SR2L $\mu\mu$ & 299--450 & 5 & 9.35 $\pm$ 0.93 & $<0.01$ & 0.01 & 0.02 & 0.04 & $<0.01$ & 0.01 \\
 & 450--650 & 2 & 4.26 $\pm$ 0.71 & 0.01 & 0.02 & 0.04 & 0.08 & 0.01 & 0.01 \\
 & 650--1050 & 1 & 1.90 $\pm$ 0.56 & 0.18 & 0.41 & 0.28 & 0.58 & 0.24 & 0.43 \\
SR3L & 299--380 & 2 & 4.69 $\pm$ 0.55 & 0.02 & 0.03 & 0.04 & 0.04 & 0.01 & 0.02 \\
 & 380--530 & 6 & 5.49 $\pm$ 0.82 & 0.07 & 0.10 & 0.12 & 0.12 & 0.03 & 0.06 \\
 & 530--680 & 2 & 2.21 $\pm$ 0.43 & 0.09 & 0.13 & 0.17 & 0.16 & 0.04 & 0.08 \\
 & 680--1150 & 2 & 2.27 $\pm$ 0.52 & 1.52 & 2.08 & 0.91 & 0.85 & 1.48 & 2.68 \\
SR4L & 300--2000 & 0 & 0.60 $\pm$ 0.22 & 0.86 & $<0.01$ & 0.34 & $<0.01$ & 1.15 & $<0.01$ \\
\end{tabular}
\caption{ATLAS search: bins of $m(\ell^\pm\ell'^\pm)_{\rm lead}$ (for SR4L,
of $\overline{m}$) in GeV, observed number of events and post-fit
background with its uncertainty~\cite{ATLAS:2022hepdata}, and our signal
at $m_{H^{\pm\pm}}=1$~TeV for pair ($H^{++}H^{--}$) and associated
($H^{\pm\pm}H^\mp$) production, for $L=139~{\rm fb}^{-1}$.}
\label{tab:atlasbins}
\end{table*}

\section{The CMS search and its reinterpretation}
\label{app:cms}

In this appendix we summarise the CMS search~\cite{CMS:2022multilep} as
used in our analysis, describe the validation of the statistical model
and of the signal simulation, and give the signal and $\mu_{95}$ for the
benchmark points.

Electrons and muons are required to have $p_T>10$~GeV and $|\eta|<2.4$,
and $\tau_h$ candidates $p_T>20$~GeV and $|\eta|<2.3$.  The events are
recorded with single-lepton triggers, and the leading light lepton must
pass an offline threshold of $26$--$29$~GeV (muons) or $30$--$35$~GeV
(electrons), depending on the data-taking year.  Jets are required to have
$p_T>30$~GeV and $|\eta|<2.4$, and are $b$-tagged with the medium working
point of the DeepCSV algorithm.  Events with a lepton pair of
invariant mass below $12$~GeV, or with two leptons closer than
$\Delta R=0.2$ ($0.5$ if one of them is a $\tau_h$), are
vetoed~\cite{CMS:2022multilep}.  The events are assigned to seven
orthogonal channels: 4L (at least four light leptons and any number of
$\tau_h$), 3L1T (three light leptons and at least one $\tau_h$), 3L,
2L2T (two light leptons and at least two $\tau_h$), 2L1T, 1L3T (one light
lepton and at least three $\tau_h$) and 1L2T.  In the fundamental scheme,
the channels are divided into $43$ categories, labelled A1--A12 (3L),
B1--B12 (2L1T), C1--C5 (1L2T), D1--D6 (4L), E1--E3 (3L1T), F1--F4 (2L2T)
and G1 (1L3T), mainly according to the number of opposite-sign
same-flavour pairs and to whether their invariant masses lie below,
within or above the $Z$-boson window of $76$--$106$~GeV.  Each category is binned in
$L_T+p_T^{\rm miss}$, and the control regions of the search are removed
from the signal regions~\cite{CMS:2022multilep}.  The $156$ bins of the
combined 2016--2018 data set and their observed counts, post-fit
backgrounds and uncertainties are taken from HEPData~\cite{CMS:2022hepdata}.

The HEPData record also gives, in each bin, the signal expected for the
Type-III seesaw benchmark of the search, with flavour-democratic decays and
$m_\Sigma=1$~TeV.
We use it in two ways.  First, as a test of the statistical model, we
compute with the likelihood of Eq.~\eqref{eq:likelihood} and all $156$
bins the upper limit on the cross-section of this signal, taking
$\sigma=2.006$~fb.  We obtain $2.469$~fb (observed) and $2.569$~fb
(expected), compared with $2.469$ and $2.543$~fb from the corresponding
CMS limit obtained with the $L_T+p_T^{\rm miss}$ table~\cite{CMS:2022hepdata}.
The two agree to within about $1\%$, although our likelihood neglects the
correlations of the background uncertainties between bins.  Second, as a
test of our signal simulation, we have generated the Type-III seesaw
signal at $m_\Sigma=1$~TeV and passed it through the same selection and
categorisation as the Type-II signal.  We obtain $12.35\pm0.12$ events in
total, compared to 11.42 events according to the CMS simulation, i.e.\ about $8\%$
more.  The difference lies mostly in bins of low sensitivity: weighted by
their sensitivity, the two signals agree to within $1\%$, and with our
signal we obtain upper limits of $2.463$~fb (observed) and $2.567$~fb
(expected), within about $1\%$ of the CMS limits.  Fig.~\ref{fig:typeIIIlimit}
shows our expected limit as a function of $m_\Sigma$ obtained with a $20\%$
signal uncertainty, which is not part of the likelihood of
Sec.~\ref{sec:stat} and raises the limit.

\begin{figure*}[tbp]
\centering
\includegraphics[width=\textwidth]{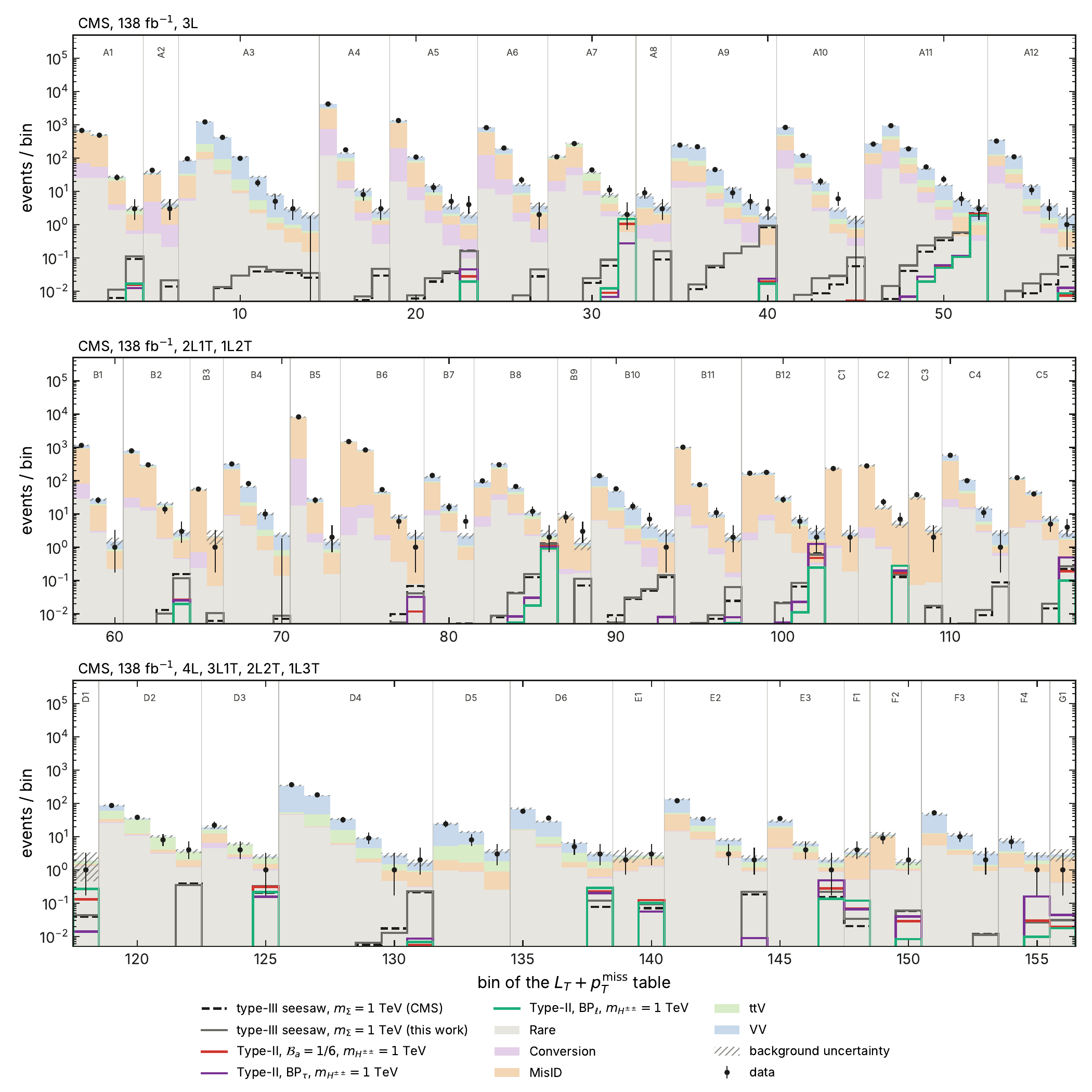}
\caption{Bins of the fundamental $L_T+p_T^{\rm miss}$ table of the CMS
search for the combined 2016--2018 data set: observed counts, post-fit
backgrounds (stacked) with their total uncertainty, and the Type-III seesaw
signal for $m_\Sigma=1$~TeV from CMS (black dashed)~\cite{CMS:2022hepdata} and from our simulation (grey),
together with our Type-II signal from pair plus associated production at
$m_{H^{\pm\pm}}=1$~TeV for the democratic benchmark (red), BP$_\tau$
(purple) and BP$_\ell$ (green).  The vertical lines separate the
categories A1--G1.}
\label{fig:cmsdist}
\end{figure*}

\begin{figure*}
    \centering
    \includegraphics[width=\textwidth]{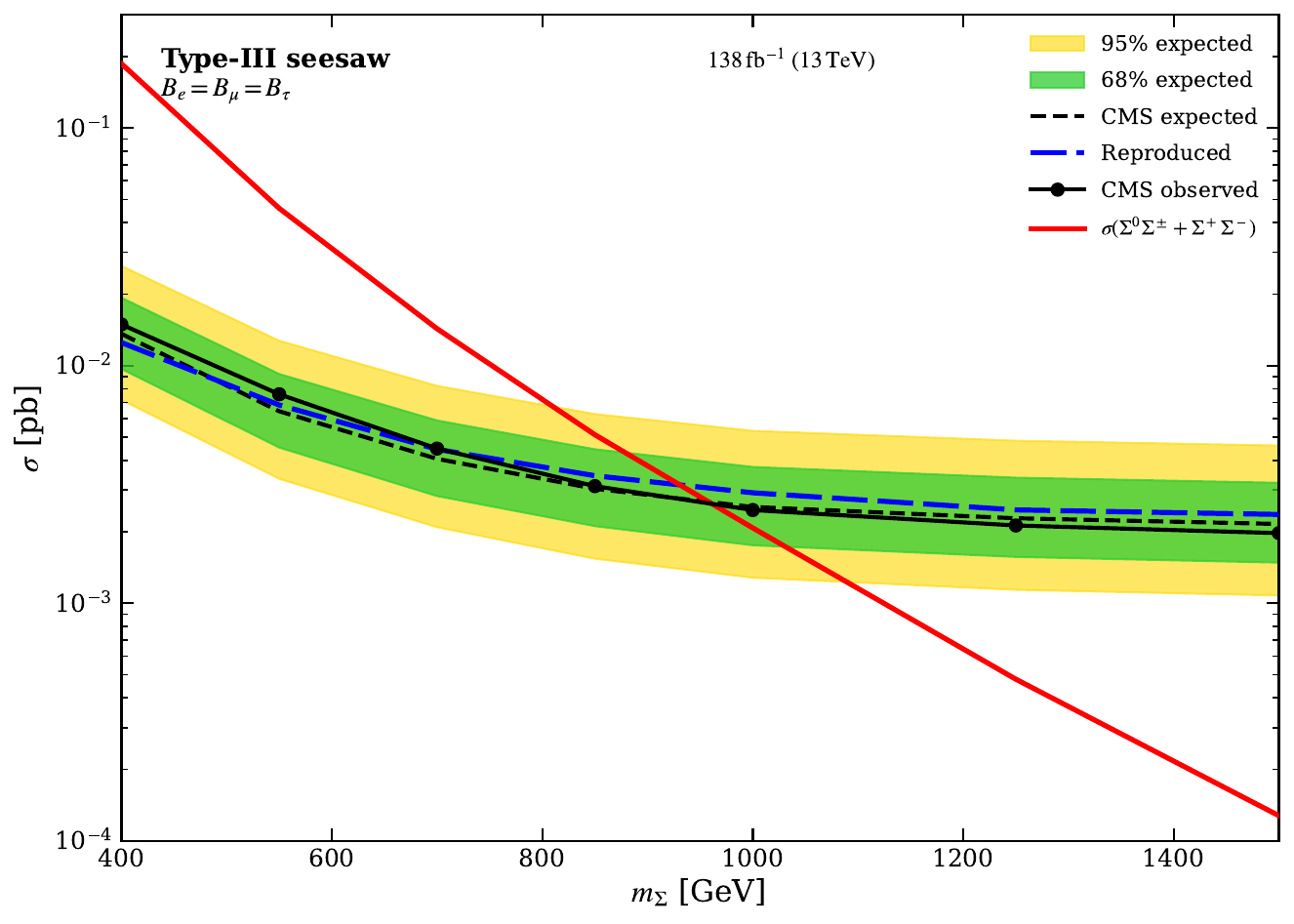}
    \caption{Observed and expected upper limit on production cross-section for Type-III Seesaw fermions at 95\% CL for the flavour democratic scenario~\cite{CMS:2022multilep}. The expected upper limit obtained with our simulated signal and a $20\%$ signal uncertainty is given by the dashed blue line.}
    \label{fig:typeIIIlimit}
\end{figure*}

Figure~\ref{fig:cmsdist} shows the observed counts, the post-fit
backgrounds and the Type-III seesaw signal of CMS and of our simulation in the $156$ bins, together
with the signal of pair plus associated production at
$m_{H^{\pm\pm}}=1$~TeV for the democratic benchmark and the two benchmark
points.  The Type-II signals are concentrated in the highest
$L_T+p_T^{\rm miss}$ bins of a few categories, where the background is a
few events.  The signal of BP$_\tau$ is larger than
that of BP$_\ell$ in the channels with $\tau_h$, and smaller in 3L and 4L.

\bibliographystyle{JHEP}
\bibliography{refs}

@article{Super-Kamiokande:1998kpq,
  author = "Fukuda, Y. and others", collaboration = "Super-Kamiokande",
  title = "{Evidence for oscillation of atmospheric neutrinos}",
  journal = "Phys. Rev. Lett.", volume = "81", pages = "1562--1567", year = "1998",
  doi = "10.1103/PhysRevLett.81.1562", eprint = "hep-ex/9807003"}

@article{SNO:2002tuh,
  author = "Ahmad, Q. R. and others", collaboration = "SNO",
  title = "{Direct evidence for neutrino flavor transformation from neutral current interactions in the Sudbury Neutrino Observatory}",
  journal = "Phys. Rev. Lett.", volume = "89", pages = "011301", year = "2002",
  doi = "10.1103/PhysRevLett.89.011301", eprint = "nucl-ex/0204008"}

@article{KamLAND:2002uet,
  author = "Eguchi, K. and others", collaboration = "KamLAND",
  title = "{First results from KamLAND: Evidence for reactor anti-neutrino disappearance}",
  journal = "Phys. Rev. Lett.", volume = "90", pages = "021802", year = "2003",
  doi = "10.1103/PhysRevLett.90.021802", eprint = "hep-ex/0212021"}

@article{Sjostrand:2014zea,
    author = {Sj{\"o}strand, Torbj{\"o}rn and Ask, Stefan and Christiansen, Jesper R. and Corke, Richard and Desai, Nishita and Ilten, Philip and Mrenna, Stephen and Prestel, Stefan and Rasmussen, Christine O. and Skands, Peter Z.},
    title = "{An introduction to PYTHIA 8.2}",
    eprint = "1410.3012",
    archivePrefix = "arXiv",
    primaryClass = "hep-ph",
    reportNumber = "LU-TP-14-36, MCNET-14-22, CERN-PH-TH-2014-190, FERMILAB-PUB-14-316-CD, DESY-14-178, SLAC-PUB-16122",
    doi = "10.1016/j.cpc.2015.01.024",
    journal = "Comput. Phys. Commun.",
    volume = "191",
    pages = "159--177",
    year = "2015"
}

@article{Ghosh:2026vqx,
    author = "Ghosh, Kirtiman and Nayak, Arun Kumar and Sahoo, Debabrata",
    title = "{Revised exclusion limits on doubly charged Higgs bosons from a reanalysis of the ATLAS multi-lepton search at $\sqrt{s} = 13$ TeV}",
    eprint = "2608.03988",
    archivePrefix = "arXiv",
    primaryClass = "hep-ph",
    month = "8",
    year = "2026"
}

@article{Chiang:2026wwx,
    author = "Chiang, Cheng-Wei",
    title = "{A window for the mixed same-sign signature in the type-II seesaw models}",
    eprint = "2608.20708",
    archivePrefix = "arXiv",
    primaryClass = "hep-ph",
    month = "8",
    year = "2026"
}

@article{Esteban:2024eli,
  author = "Esteban, Ivan and Gonzalez-Garcia, M. C. and Maltoni, Michele and Martinez-Soler, Ivan and Pinheiro, Jo\~ao Paulo and Schwetz, Thomas",
  title = "{NuFit-6.0: updated global analysis of three-flavor neutrino oscillations}",
  journal = "JHEP", volume = "12", pages = "216", year = "2024",
  doi = "10.1007/JHEP12(2024)216", eprint = "2410.05380", archivePrefix = "arXiv", primaryClass = "hep-ph"}

@article{ParticleDataGroup:2024cfk,
  author = "Navas, S. and others", collaboration = "Particle Data Group",
  title = "{Review of particle physics}",
  journal = "Phys. Rev. D", volume = "110", pages = "030001", year = "2024",
  doi = "10.1103/PhysRevD.110.030001"}

@article{KATRIN:2024cdt,
  author = "Aker, M. and others", collaboration = "KATRIN",
  title = "{Direct neutrino-mass measurement based on 259 days of KATRIN data}",
  journal = "Science", volume = "388", pages = "180--185", year = "2025",
  doi = "10.1126/science.adq9592",
  eprint = "2406.13516", archivePrefix = "arXiv", primaryClass = "nucl-ex"}

@article{Planck:2018vyg,
  author = "Aghanim, N. and others", collaboration = "Planck",
  title = "{Planck 2018 results. VI. Cosmological parameters}",
  journal = "Astron. Astrophys.", volume = "641", pages = "A6", year = "2020",
  note = "[Erratum: Astron. Astrophys. 652, C4 (2021)]",
  doi = "10.1051/0004-6361/201833910", eprint = "1807.06209", archivePrefix = "arXiv", primaryClass = "astro-ph.CO"}

@article{DESI:2025zgx,
  author = "Abdul-Karim, M. and others", collaboration = "DESI",
  title = "{DESI DR2 results. II. Measurements of baryon acoustic oscillations and cosmological constraints}",
  journal = "Phys. Rev. D", volume = "112", pages = "083515", year = "2025",
  doi = "10.1103/tr6y-kpc6", eprint = "2503.14738", archivePrefix = "arXiv", primaryClass = "astro-ph.CO"}

@article{Escudero:2020ped,
  author = "Escudero, Miguel and Lopez-Pavon, Jacobo and Rius, Nuria and Sandner, Stefan",
  title = "{Relaxing cosmological neutrino mass bounds with unstable neutrinos}",
  journal = "JHEP", volume = "12", pages = "119", year = "2020",
  doi = "10.1007/JHEP12(2020)119", eprint = "2007.04994", archivePrefix = "arXiv", primaryClass = "hep-ph"}

@article{Craig:2024tky,
  author = "Craig, Nathaniel and Green, Daniel and Meyers, Joel and Rajendran, Surjeet",
  title = "{No $\nu$s is good news}",
  journal = "JHEP", volume = "09", pages = "097", year = "2024",
  doi = "10.1007/JHEP09(2024)097", eprint = "2405.00836", archivePrefix = "arXiv"}

@article{Magg:1980ut,
  author = "Magg, M. and Wetterich, C.",
  title = "{Neutrino mass problem and gauge hierarchy}",
  journal = "Phys. Lett. B", volume = "94", pages = "61--64", year = "1980",
  doi = "10.1016/0370-2693(80)90825-4"}

@article{Cheng:1980qt,
  author = "Cheng, T. P. and Li, Ling-Fong",
  title = "{Neutrino masses, mixings and oscillations in SU(2) x U(1) models of electroweak interactions}",
  journal = "Phys. Rev. D", volume = "22", pages = "2860", year = "1980",
  doi = "10.1103/PhysRevD.22.2860"}

@article{Schechter:1980gr,
  author = "Schechter, J. and Valle, J. W. F.",
  title = "{Neutrino masses in SU(2) x U(1) theories}",
  journal = "Phys. Rev. D", volume = "22", pages = "2227", year = "1980",
  doi = "10.1103/PhysRevD.22.2227"}

@article{Lazarides:1980nt,
  author = "Lazarides, G. and Shafi, Q. and Wetterich, C.",
  title = "{Proton lifetime and fermion masses in an SO(10) model}",
  journal = "Nucl. Phys. B", volume = "181", pages = "287--300", year = "1981",
  doi = "10.1016/0550-3213(81)90354-0"}

@article{Mohapatra:1980yp,
  author = "Mohapatra, Rabindra N. and Senjanovi\'c, Goran",
  title = "{Neutrino masses and mixings in gauge models with spontaneous parity violation}",
  journal = "Phys. Rev. D", volume = "23", pages = "165", year = "1981",
  doi = "10.1103/PhysRevD.23.165"}

@article{Perez:2008ha,
  author = "Fileviez Perez, Pavel and Han, Tao and Huang, Gui-yu and Li, Tong and Wang, Kai",
  title = "{Testing a neutrino mass generation mechanism at the LHC}",
  journal = "Phys. Rev. D", volume = "78", pages = "071301", year = "2008",
  doi = "10.1103/PhysRevD.78.071301", eprint = "0803.3450", archivePrefix = "arXiv", primaryClass = "hep-ph"}

@article{FileviezPerez:2008jbu,
  author = "Fileviez Perez, Pavel and Han, Tao and Huang, Gui-Yu and Li, Tong and Wang, Kai",
  title = "{Neutrino masses and the CERN LHC: Testing type II seesaw}",
  journal = "Phys. Rev. D", volume = "78", pages = "015018", year = "2008",
  doi = "10.1103/PhysRevD.78.015018", eprint = "0805.3536", archivePrefix = "arXiv", primaryClass = "hep-ph"}

@article{Melfo:2011nx,
  author = "Melfo, Alejandra and Nemev\v{s}ek, Miha and Nesti, Fabrizio and Senjanovi\'c, Goran and Zhang, Yue",
  title = "{Type II seesaw at LHC: The roadmap}",
  journal = "Phys. Rev. D", volume = "85", pages = "055018", year = "2012",
  doi = "10.1103/PhysRevD.85.055018", eprint = "1108.4416", archivePrefix = "arXiv", primaryClass = "hep-ph"}

@article{Arhrib:2011uy,
  author = "Arhrib, A. and Benbrik, R. and Chabab, M. and Moultaka, G. and Peyranere, M. C. and Rahili, L. and Ramadan, J.",
  title = "{The Higgs potential in the type II seesaw model}",
  journal = "Phys. Rev. D", volume = "84", pages = "095005", year = "2011",
  doi = "10.1103/PhysRevD.84.095005", eprint = "1105.1925", archivePrefix = "arXiv", primaryClass = "hep-ph"}

@article{Aoki:2011pz,
  author = "Aoki, Mayumi and Kanemura, Shinya and Yagyu, Kei",
  title = "{Testing the Higgs triplet model with the mass difference at the LHC}",
  journal = "Phys. Rev. D", volume = "85", pages = "055007", year = "2012",
  doi = "10.1103/PhysRevD.85.055007", eprint = "1110.4625", archivePrefix = "arXiv", primaryClass = "hep-ph"}

@article{Dev:2013ff,
  author = "Dev, P. S. Bhupal and Ghosh, Dilip Kumar and Okada, Nobuchika and Saha, Ipsita",
  title = "{125 GeV Higgs boson and the type-II seesaw model}",
  journal = "JHEP", volume = "03", pages = "150", year = "2013",
  note = "[Erratum: JHEP 05, 049 (2013)]",
  doi = "10.1007/JHEP03(2013)150", eprint = "1301.3453", archivePrefix = "arXiv", primaryClass = "hep-ph"}

@article{Ashanujjaman:2021txz,
  author = "Ashanujjaman, Saiyad and Ghosh, Kirtiman",
  title = "{Revisiting type-II see-saw: present limits and future prospects at LHC}",
  journal = "JHEP", volume = "03", pages = "195", year = "2022",
  doi = "10.1007/JHEP03(2022)195", eprint = "2108.10952", archivePrefix = "arXiv", primaryClass = "hep-ph"}

@article{Garayoa:2007fw,
  author = "Garayoa, J. and Schwetz, T.",
  title = "{Neutrino mass hierarchy and Majorana CP phases within the Higgs triplet model at the LHC}",
  journal = "JHEP", volume = "03", pages = "009", year = "2008",
  doi = "10.1088/1126-6708/2008/03/009", eprint = "0712.1453", archivePrefix = "arXiv", primaryClass = "hep-ph"}

@article{Kadastik:2007yd,
  author = "Kadastik, Mario and Raidal, Martti and Rebane, Liis",
  title = "{Direct determination of neutrino mass parameters at future colliders}",
  journal = "Phys. Rev. D", volume = "77", pages = "115023", year = "2008",
  doi = "10.1103/PhysRevD.77.115023", eprint = "0712.3912", archivePrefix = "arXiv", primaryClass = "hep-ph"}

@article{Akeroyd:2007zv,
  author = "Akeroyd, A. G. and Aoki, Mayumi and Sugiyama, Hiroaki",
  title = "{Probing Majorana phases and neutrino mass spectrum in the Higgs triplet model at the LHC}",
  journal = "Phys. Rev. D", volume = "77", pages = "075010", year = "2008",
  doi = "10.1103/PhysRevD.77.075010", eprint = "0712.4019", archivePrefix = "arXiv", primaryClass = "hep-ph"}

@article{Chun:2012jw,
  title = "{Vacuum stability, perturbativity, EWPD and Higgs-to-diphoton rate in type II seesaw models}",
  author = "Chun, E. J. and Lee, H. M. and Sharma, P.",
  journal = "JHEP", volume = "11", pages = "106", year = "2012",
  doi = "10.1007/JHEP11(2012)106", eprint = "1209.1303", archivePrefix = "arXiv", primaryClass = "hep-ph"}

@article{Das:2016bir,
  title = "{Updated scalar sector constraints in Higgs triplet model}",
  author = "Das, D. and Santamaria, A.",
  journal = "Phys. Rev. D", volume = "94", pages = "015015", year = "2016",
  doi = "10.1103/PhysRevD.94.015015", eprint = "1604.08099", archivePrefix = "arXiv", primaryClass = "hep-ph"}

@article{Primulando:2019evu,
  title = "{Scalar phenomenology in type-II seesaw model}",
  author = "Primulando, R. and Julio, J. and Uttayarat, P.",
  journal = "JHEP", volume = "08", pages = "024", year = "2019",
  doi = "10.1007/JHEP08(2019)024", eprint = "1903.02493", archivePrefix = "arXiv", primaryClass = "hep-ph"}

@article{Aoki:2012jj,
  title = "{Radiative corrections to the Higgs boson couplings in the triplet model}",
  author = "Aoki, M. and Kanemura, S. and Kikuchi, M. and Yagyu, K.",
  journal = "Phys. Rev. D", volume = "87", pages = "015012", year = "2013",
  doi = "10.1103/PhysRevD.87.015012", eprint = "1211.6029", archivePrefix = "arXiv", primaryClass = "hep-ph"}

@article{Kakizaki:2003jk,
  title = "{Lepton flavor violation in the triplet Higgs model}",
  author = "Kakizaki, M. and Ogura, Y. and Shima, F.",
  journal = "Phys. Lett. B", volume = "566", pages = "210--216", year = "2003",
  eprint = "hep-ph/0304254"}

@article{Akeroyd:2009nu,
  author = "Akeroyd, A. G. and Aoki, Mayumi and Sugiyama, Hiroaki",
  title = "{Lepton flavour violating decays $\tau\to\bar{l}ll$ and $\mu\to e\gamma$ in the Higgs triplet model}",
  journal = "Phys. Rev. D", volume = "79", pages = "113010", year = "2009",
  doi = "10.1103/PhysRevD.79.113010", eprint = "0904.3640", archivePrefix = "arXiv", primaryClass = "hep-ph"}

@article{Dinh:2012bp,
    author = "Dinh, D. N. and Ibarra, A. and Molinaro, E. and Petcov, S. T.",
    title = "{The $\mu - e$ Conversion in Nuclei, $\mu \to e \gamma, \mu \to 3e$ Decays and TeV Scale See-Saw Scenarios of Neutrino Mass Generation}",
    eprint = "1205.4671",
    archivePrefix = "arXiv",
    primaryClass = "hep-ph",
    reportNumber = "FLAVOUR(267104)-ERC-15, SISSA-10-2012-EP, TUM-HEP-837-12, CFTP-12-007",
    doi = "10.1007/JHEP08(2012)125",
    journal = "JHEP",
    volume = "08",
    pages = "125",
    year = "2012",
    note = "[Erratum: JHEP 09, 023 (2013)]"
}

@article{MEGII:2025gzr,
    author = "Afanaciev, K. and others",
    collaboration = "MEG II",
    title = "{New limit on the ${\mu^+ \rightarrow e^+ \gamma }$ decay with the MEG II experiment}",
    eprint = "2504.15711",
    archivePrefix = "arXiv",
    primaryClass = "hep-ex",
    doi = "10.1140/epjc/s10052-025-14906-3",
    journal = "Eur. Phys. J. C",
    volume = "85",
    number = "10",
    pages = "1177",
    year = "2025",
    note = "[Erratum: Eur.Phys.J.C 85, 1317 (2025)]"
}

@article{SINDRUM:1987nra,
  title = "{Search for the decay $\mu^+\to e^+e^+e^-$}",
  author = "Bellgardt, U. and others", collaboration = "SINDRUM",
  journal = "Nucl. Phys. B", volume = "299", pages = "1--6", year = "1988",
  doi = "10.1016/0550-3213(88)90462-2"}

@article{Muhlleitner:2003me,
  author = "Muhlleitner, M. and Spira, M.",
  title = "{A note on doubly charged Higgs pair production at hadron colliders}",
  journal = "Phys. Rev. D", volume = "68", pages = "117701", year = "2003",
  doi = "10.1103/PhysRevD.68.117701", eprint = "hep-ph/0305288"}

@article{Akeroyd:2005gt,
  author = "Akeroyd, A. G. and Aoki, Mayumi",
  title = "{Single and pair production of doubly charged Higgs bosons at hadron colliders}",
  journal = "Phys. Rev. D", volume = "72", pages = "035011", year = "2005",
  doi = "10.1103/PhysRevD.72.035011", eprint = "hep-ph/0506176"}

@article{Han:2007bk,
  author = "Han, Tao and Mukhopadhyaya, Biswarup and Si, Zongguo and Wang, Kai",
  title = "{Pair production of doubly-charged scalars: Neutrino mass constraints and signals at the LHC}",
  journal = "Phys. Rev. D", volume = "76", pages = "075013", year = "2007",
  doi = "10.1103/PhysRevD.76.075013", eprint = "0706.0441", archivePrefix = "arXiv", primaryClass = "hep-ph"}

@article{Fuks:2019clu,
  author = "Fuks, Benjamin and Nemev\v{s}ek, Miha and Ruiz, Richard",
  title = "{Doubly charged Higgs boson production at hadron colliders}",
  journal = "Phys. Rev. D", volume = "101", pages = "075022", year = "2020",
  doi = "10.1103/PhysRevD.101.075022", eprint = "1912.08975", archivePrefix = "arXiv", primaryClass = "hep-ph"}

@article{ATLAS:2012yve,
  author = "Aad, Georges and others", collaboration = "ATLAS",
  title = "{Observation of a new particle in the search for the Standard Model Higgs boson with the ATLAS detector at the LHC}",
  journal = "Phys. Lett. B", volume = "716", pages = "1--29", year = "2012",
  eprint = "1207.7214", archivePrefix = "arXiv", primaryClass = "hep-ex"}

@article{CMS:2012qbp,
  author = "Chatrchyan, Serguei and others", collaboration = "CMS",
  title = "{Observation of a new boson at a mass of 125 GeV with the CMS experiment at the LHC}",
  journal = "Phys. Lett. B", volume = "716", pages = "30--61", year = "2012",
  eprint = "1207.7235", archivePrefix = "arXiv", primaryClass = "hep-ex"}

@article{ATLAS:2012hi,
  author = "Aad, Georges and others", collaboration = "ATLAS",
  title = "{Search for doubly-charged Higgs bosons in like-sign dilepton final states at $\sqrt{s}=7$ TeV with the ATLAS detector}",
  journal = "Eur. Phys. J. C", volume = "72", pages = "2244", year = "2012",
  eprint = "1210.5070", archivePrefix = "arXiv", primaryClass = "hep-ex"}

@article{CMS:2012fgz,
  author = "Chatrchyan, Serguei and others", collaboration = "CMS",
  title = "{A search for a doubly-charged Higgs boson in $pp$ collisions at $\sqrt{s}=7$ TeV}",
  journal = "Eur. Phys. J. C", volume = "72", pages = "2189", year = "2012",
  eprint = "1207.2666", archivePrefix = "arXiv", primaryClass = "hep-ex"}

@article{ATLAS:2014kca,
  author = "Aad, Georges and others", collaboration = "ATLAS",
  title = "{Search for anomalous production of prompt same-sign lepton pairs and pair-produced doubly charged Higgs bosons with $\sqrt{s}=8$ TeV $pp$ collisions using the ATLAS detector}",
  journal = "JHEP", volume = "03", pages = "041", year = "2015",
  doi = "10.1007/JHEP03(2015)041", eprint = "1412.0237", archivePrefix = "arXiv", primaryClass = "hep-ex"}

@article{ATLAS:2017xqs,
  author = "Aaboud, Morad and others", collaboration = "ATLAS",
  title = "{Search for doubly charged Higgs boson production in multi-lepton final states with the ATLAS detector using proton--proton collisions at $\sqrt{s}=13$ TeV}",
  journal = "Eur. Phys. J. C", volume = "78", pages = "199", year = "2018",
  eprint = "1710.09748", archivePrefix = "arXiv", primaryClass = "hep-ex"}

@article{CMS:2017pet,
    collaboration = "CMS",
    title = "{A search for doubly-charged Higgs boson production in three and four lepton final states at $\sqrt{s}=13~\mathrm{TeV}$}",
    reportNumber = "CMS-PAS-HIG-16-036",
    year = "2017"
}

@article{ATLAS:2022pbd,
  author = "Aad, Georges and others", collaboration = "ATLAS",
  title = "{Search for doubly charged Higgs boson production in multi-lepton final states using 139 fb$^{-1}$ of proton--proton collisions at $\sqrt{s}=13$ TeV with the ATLAS detector}",
  journal = "Eur. Phys. J. C", volume = "83", pages = "605", year = "2023",
  doi = "10.1140/epjc/s10052-023-11578-9", eprint = "2211.07505", archivePrefix = "arXiv", primaryClass = "hep-ex"}

@misc{ATLAS:2022hepdata,
  author = "{ATLAS Collaboration}",
  title = "{HEPData record for Ref.~[ATLAS, Eur. Phys. J. C 83, 605 (2023)]}",
  doi = "10.17182/hepdata.138987.v1",
  url = "https://www.hepdata.net/record/ins2181753", year = "2023",
  note = "\url{https://doi.org/10.17182/hepdata.138987.v1}"}

@misc{ATLAS:2022pbd_aux,
  author = "{ATLAS Collaboration}",
  title = "{Auxiliary material for ATLAS search EXOT-2018-34}",
  url = "https://atlas.web.cern.ch/Atlas/GROUPS/PHYSICS/PAPERS/EXOT-2018-34/", year = "2022",
  note = "\url{https://atlas.web.cern.ch/Atlas/GROUPS/PHYSICS/PAPERS/EXOT-2018-34/}"}

@article{ATLAS:2018ceg,
  author = "Aaboud, Morad and others", collaboration = "ATLAS",
  title = "{Search for doubly charged scalar bosons decaying into same-sign $W$ boson pairs with the ATLAS detector}",
  journal = "Eur. Phys. J. C", volume = "79", pages = "58", year = "2019",
  eprint = "1808.01899", archivePrefix = "arXiv", primaryClass = "hep-ex"}

@article{ATLAS:2021jol,
  author = "Aad, Georges and others", collaboration = "ATLAS",
  title = "{Search for doubly and singly charged Higgs bosons decaying into vector bosons in multi-lepton final states with the ATLAS detector using proton-proton collisions at $\sqrt{s}=13$ TeV}",
  journal = "JHEP", volume = "06", pages = "146", year = "2021",
  doi = "10.1007/JHEP06(2021)146", eprint = "2101.11961", archivePrefix = "arXiv", primaryClass = "hep-ex"}

@article{CMS:2022multilep,
  author = "Tumasyan, Armen and others", collaboration = "CMS",
  title = "{Inclusive nonresonant multilepton probes of new phenomena at $\sqrt{s}=13$ TeV}",
  journal = "Phys. Rev. D", volume = "105", pages = "112007", year = "2022",
  doi = "10.1103/PhysRevD.105.112007", eprint = "2202.08676", archivePrefix = "arXiv", primaryClass = "hep-ex"}

@misc{CMS:2022hepdata,
  author = "{CMS Collaboration}",
  title = "{HEPData record for Ref.~[CMS, Phys. Rev. D 105, 112007 (2022)]}",
  doi = "10.17182/hepdata.110691.v2",
  url = "https://www.hepdata.net/record/ins2034279", year = "2022",
  note = "\url{https://doi.org/10.17182/hepdata.110691.v2}"}

@article{Alwall:2014hca,
  author = "Alwall, J. and Frederix, R. and Frixione, S. and Hirschi, V. and Maltoni, F. and Mattelaer, O. and Shao, H. S. and Stelzer, T. and Torrielli, P. and Zaro, M.",
  title = "{The automated computation of tree-level and next-to-leading order differential cross sections, and their matching to parton shower simulations}",
  journal = "JHEP", volume = "07", pages = "079", year = "2014",
  doi = "10.1007/JHEP07(2014)079", eprint = "1405.0301", archivePrefix = "arXiv", primaryClass = "hep-ph"}

@article{deFavereau:2013fsa,
  author = "de Favereau, J. and Delaere, C. and Demin, P. and Giammanco, A. and Lema{\^\i}tre, V. and Mertens, A. and Selvaggi, M.",
  collaboration = "DELPHES 3",
  title = "{DELPHES 3, A modular framework for fast simulation of a generic collider experiment}",
  journal = "JHEP", volume = "02", pages = "057", year = "2014",
  doi = "10.1007/JHEP02(2014)057", eprint = "1307.6346", archivePrefix = "arXiv", primaryClass = "hep-ex"}

@article{Cacciari:2008gp,
  author = "Cacciari, Matteo and Salam, Gavin P. and Soyez, Gregory",
  title = "{The anti-$k_t$ jet clustering algorithm}",
  journal = "JHEP", volume = "04", pages = "063", year = "2008",
  doi = "10.1088/1126-6708/2008/04/063", eprint = "0802.1189", archivePrefix = "arXiv", primaryClass = "hep-ph"}

@article{Junk:1999kv,
  author = "Junk, Thomas",
  title = "{Confidence level computation for combining searches with small statistics}",
  journal = "Nucl. Instrum. Meth. A", volume = "434", pages = "435--443", year = "1999",
  eprint = "hep-ex/9902006"}

@article{Read:2002hq,
    author = "Read, Alexander L.",
    editor = "Whalley, M. R. and Lyons, L.",
    title = "{Presentation of search results: The $CL_s$ technique}",
    doi = "10.1088/0954-3899/28/10/313",
    journal = "J. Phys. G",
    volume = "28",
    pages = "2693--2704",
    year = "2002"
}

@article{Cowan:2010js,
  author = "Cowan, Glen and Cranmer, Kyle and Gross, Eilam and Vitells, Ofer",
  title = "{Asymptotic formulae for likelihood-based tests of new physics}",
  journal = "Eur. Phys. J. C", volume = "71", pages = "1554", year = "2011",
  note = "[Erratum: Eur. Phys. J. C 73, 2501 (2013)]",
  eprint = "1007.1727", archivePrefix = "arXiv", primaryClass = "physics.data-an"}

@misc{pyhf,
  author = "Heinrich, Lukas and Feickert, Matthew and Stark, Giordon",
  title = "{pyhf: v0.7.6}", doi = "10.5281/zenodo.1169739", year = "2024",
  url = "https://github.com/scikit-hep/pyhf",
  note = "\url{https://doi.org/10.5281/zenodo.1169739}"}

@article{Feickert:2022lzh,
    author = "Feickert, Matthew and Heinrich, Lukas and Stark, Giordon",
    title = "{pyhf: a pure-Python statistical fitting library with tensors and automatic differentiation}",
    eprint = "2211.15838",
    archivePrefix = "arXiv",
    primaryClass = "hep-ex",
    doi = "10.22323/1.414.0245",
    journal = "PoS",
    volume = "ICHEP2022",
    pages = "245",
    month = "11",
    year = "2022"
}

@article{Heinrich:2021gyp,
    author = "Heinrich, Lukas and Feickert, Matthew and Stark, Giordon and Cranmer, Kyle",
    title = "{pyhf: pure-Python implementation of HistFactory statistical models}",
    doi = "10.21105/joss.02823",
    journal = "J. Open Source Softw.",
    volume = "6",
    number = "58",
    pages = "2823",
    year = "2021"
}

\end{document}